\documentclass[11pt,letterpaper]{article}
\usepackage[margin=1in]{geometry}
\usepackage[utf8]{inputenc}
\usepackage{libertine}
\usepackage{amsmath,amssymb,amsthm}
\usepackage{booktabs}
\usepackage{enumitem}
\usepackage{algorithm}
\usepackage[noend]{algpseudocode}
\usepackage{xcolor}
\newcommand{\grayzero}{\ensuremath{\textcolor{gray}{0}}}
\usepackage{cancel}
\usepackage[authoryear,round]{natbib}
\usepackage{microtype}
\usepackage[colorlinks=true,citecolor=blue!50!black,linkcolor=blue!50!black,urlcolor=blue!50!black]{hyperref}
\hypersetup{pdftitle={Two Birds with One Market: Improved Approximations of Groupwise and Pairwise Maximin Shares},
  pdfauthor={Georgios Amanatidis, Anna Korfiati, Christodoulos Santorinaios}}

\newtheorem{theorem}{Theorem}[section]
\newtheorem{lemma}[theorem]{Lemma}
\newtheorem{corollary}[theorem]{Corollary}
\newtheorem{proposition}[theorem]{Proposition}
\theoremstyle{definition}
\newtheorem{definition}[theorem]{Definition}
\newtheorem{example}[theorem]{Example}

\usepackage{tikz}
\usetikzlibrary{arrows.meta,fit,positioning,patterns,calc,decorations.pathreplacing,backgrounds,shapes.geometric}
\colorlet{matchedfill}{gray!25}
\colorlet{smallfill}{blue!15}
\colorlet{setfill}{blue!8}
\tikzset{
  matched/.style={draw,thick,minimum size=7mm,inner sep=0pt,fill=matchedfill},
  good/.style={draw,circle,minimum size=7mm,inner sep=0pt},
  aux/.style={draw,thick,diamond,minimum size=9mm,inner sep=0pt,fill=smallfill},
  agent/.style={draw,rounded corners=2pt,minimum height=6mm,inner sep=2.5pt},
  bundle/.style={draw,rounded corners=3pt,inner sep=4pt,gray!70},
  poolbox/.style={draw,dashed,rounded corners=3pt,inner sep=4pt,gray!70},
  match/.style={very thick},
  arc/.style={-{Stealth},densely dashed},
}

\title{Two Birds with One Market: Improved Approximations \\ of Groupwise and Pairwise Maximin Shares}
\author{Georgios Amanatidis\textsuperscript{1,2} \and Anna Korfiati\textsuperscript{1,2} \and Christodoulos Santorinaios\textsuperscript{1,2}}
\date{\small
\textsuperscript{1}Athens University of Economics and Business, Greece\\
\textsuperscript{2}Archimedes, Athena Research Center, Greece\\[1ex]
December 2026}

\begin{document}
\maketitle

\begin{abstract}
We study the fair allocation of indivisible goods to agents with additive valuation functions, focusing on two notions based on maximin shares: groupwise maximin share fairness (GMMS) and pairwise maximin share fairness (PMMS). We show that a complete allocation that is both $2/3$-GMMS and envy-free up to one good (EF1) always exists and can be computed in polynomial time, improving on the best previously known guarantee of $\varphi-1\approx0.618$ for GMMS, due to Amanatidis, Korfiati, Markakis and Santorinaios.
We also show that a complete $4/5$-PMMS allocation always exists and can be computed in polynomial time, improving on the long-standing guarantee of $(\sqrt{17}-1)/4\approx0.781$ due to Kurokawa. Both results are obtained within a common framework, the main ingredient of which is a matching of agents to goods together with prices.
The prices bound the values of the matched goods for all agents at once, and they determine which agents pick further goods and in which order, before a variant of envy-cycle elimination allocates the remaining goods.
\end{abstract}

\section{Introduction}\label{sec:intro}

In the fair allocation of indivisible goods, a set of goods that cannot be split or shared is divided among agents with different preferences so that every agent considers her bundle ``fair''. Since a single good that every agent wants cannot be shared, the classic notions of envy-freeness \citep{Foley67,Varian74} and proportionality \citep{Steinhaus49} cannot be guaranteed, even approximately, and much of the recent work studies relaxations that can.
One of the most prominent relaxations is \textit{maximin share fairness} (MMS), introduced by \citet{Budish11}: the maximin share of an agent is the largest value she can guarantee for herself if she partitions the goods into $n$ parts, where $n$ is the number of agents, and receives the least valuable among them; for two agents, this is what the cutter can guarantee during the well-known \textit{cut and choose} procedure.
Although allocations that give every agent her maximin share need not exist \citep{KurokawaPW18}, it is possible to achieve a constant-factor approximation for all agents. The best known approximation factors are $10/13$ \citep{HeidariKSS26} and, in a recent preprint, $7/9$ \citep{HuangZ26}, whereas no factor above $20/21$ can be guaranteed \citep{EzraG26}.

The maximin share of an agent depends only on her own valuation function and on the number of agents, and not on how the goods are distributed among the other agents. As a consequence, an allocation may give every agent her maximin share and still treat some agents poorly relative to each other. Consider, for instance, three agents and five goods, where the first two agents value each of the first four goods at $1$ and the fifth good at $0$, and the third agent values only the fifth good. The maximin share of each of the first two agents is $1$, since four goods of value $1$ cannot be divided into three parts that are all worth more than $1$, and the maximin share of the third agent is $0$. Hence every agent receives her maximin share in the allocation that gives one of the first four goods to the first agent, the other three to the second agent and the fifth good to the third agent. Yet the first two agents receive the first four goods between them, and if they were to divide these goods by cut and choose, the first agent, as the cutter, could guarantee herself two of them.

Two stronger notions rule out such allocations by applying the maximin share within subgroups of agents. Groupwise maximin share fairness (GMMS), introduced by \citet{BarmanBKN18}, requires that every agent receives at least her maximin share within \textit{every group} of agents that contains her, i.e., with respect to the goods allocated to the group and the number of its agents.
Pairwise maximin share fairness (PMMS), introduced by \citet{CaragiannisKMPSW19}, requires this for \textit{every pair} of agents: if two agents put their bundles together and one of them divides the union into two parts, she should not be able to make both parts more valuable than her own bundle.
In the example above, the first agent receives only half of her maximin share within the pair of the first two agents. GMMS implies PMMS and, for complete allocations, also MMS; the converse fails, since an agent may receive at least her maximin share within every pair of agents that contains her and still receive less than her maximin share within a larger group. PMMS is closely related to envy-freeness up to any good (EFX); for instance, every EFX allocation is $2/3$-PMMS \citep{AmanatidisBM18}, and (exact) PMMS implies EFX with respect to positively valued goods \citep{CaragiannisKMPSW19}.

Exact guarantees fail for both notions. Complete GMMS allocations need not exist, since every such allocation gives every agent her maximin share, and complete PMMS allocations need not exist either \citep{Aziz26,Golz26,BeiLLLT26}; \citet{FeldmanN26} recently gave an instance in which no complete allocation is better than $(\sqrt{79}-5)/4\approx0.972$-PMMS.
We therefore study approximations: an allocation is $\alpha$-GMMS (resp.\ $\alpha$-PMMS) if every agent receives at least an $\alpha$ fraction of each of these shares.

Approximate GMMS and PMMS allocations pose difficulties that do not arise for MMS. Since the maximin share of an agent depends only on her own valuation function, an algorithm for MMS can treat it as a fixed target for this agent. In contrast, the share of an agent within a group depends on the goods that the group receives, and hence on the allocation that the algorithm constructs. Thus, as in the case of envy-based notions such as envy-freeness up to one good (EF1) and EFX, an algorithm must control how every agent values the bundles of all other agents, and it must do so for all agents at once.

For GMMS, \citet{BarmanBKN18} showed that $1/2$-GMMS allocations always exist and can be computed in polynomial time, and the factor was improved to $4/7$ independently by \citet{ChaudhuryKMS21} and \citet{AmanatidisMN20}. Recently, \citet{AmanatidisKMS26} showed how to compute allocations that are $(\varphi-1)$-GMMS and EF1 in polynomial time, where $\varphi=(1+\sqrt5)/2$ is the golden ratio and $\varphi-1\approx0.618$, and obtained larger factors for small numbers of agents. For PMMS, allocations that maximize the Nash social welfare are $(\varphi-1)$-PMMS \citep{CaragiannisKMPSW19},
the algorithm of \citet{AmanatidisMN20} is simultaneously $2/3$-PMMS and EF1, and the best known guarantee, $(\sqrt{17}-1)/4\approx0.781$, is due to \citet[Section~6.6]{Kurokawa17}. When all agents rank the goods in the same order, $4/5$-PMMS allocations are known to exist \citep{FeldmanFNP26}, and the factor was recently improved to $(16-2\sqrt{19})/9\approx0.809$ \citep{FeldmanN26}; for general additive valuations, to the best of our knowledge, the guarantee of Kurokawa has not been improved since 2017.

\subsection{Contribution and technical overview}\label{sec:intro-results}

We improve both guarantees for any number of agents with additive valuation functions.
\begin{itemize}
\item Every instance admits a complete allocation that is $2/3$-GMMS and envy-free up to one good (EF1), and such an allocation can be computed in strongly polynomial time (Theorem~\ref{thm:gmms}). This improves on the guarantee of $\varphi-1\approx0.618$ of \citet{AmanatidisKMS26} for general $n$, and on their guarantee for every fixed $n\ge5$; for $n=4$ it matches their factor $2/3$, and for $n=3$ a variant of their algorithm guarantees $(\sqrt{10}-1)/3\approx0.72$.

\item Every instance admits a complete $4/5$-PMMS allocation, and such an allocation can be computed in strongly polynomial time (Theorem~\ref{thm:pmms}). This improves on the guarantee of $(\sqrt{17}-1)/4\approx0.781$ of \citet{Kurokawa17}. 

\item The analyses of both algorithms are tight, under the natural assumption that all ties are broken lexicographically (see Appendix~\ref{app:tight}).
\end{itemize}
Like several algorithms for approximate EFX \citep{AmanatidisMN20,FarhadiHLSY21,HV26}, envy-freeness up to any $k$ goods (EFkX) \citep{FilosRatsikasKW26,AmanatidisKMV26}, GMMS \citep{AmanatidisKMS26} and PMMS \citep{Kurokawa17}, our algorithms first give every agent one good (in our case, some agents receive two), then let some agents pick additional goods in partial rounds of Round-Robin, i.e., choose their favorite available goods one after another, and finally allocate the remaining goods with a variant of envy-cycle elimination \citep{LiptonMMS04}. Envy-cycle elimination adds the goods one at a time, each to a bundle that no agent envies, and if every bundle is envied, it first exchanges bundles along a cycle in which every agent envies the bundle of the next one. Hence every bundle that grows in the last phase is worth to every agent at most her own bundle plus one of the remaining goods. The first two phases must therefore leave only goods that are small compared with the bundles of all agents, while the bundles formed in these phases must not be too valuable to the other agents.

Both of our algorithms are instances of one framework. Its main ingredient is a first phase that places all agents on a common scale through prices and is inspired by the \emph{assignment game} of \citet{ShapleyS71}.
As in \citet{FarhadiHLSY21} and \citet{HV26}, this phase starts from a matching of the agents to goods that maximizes the product of their values. Together with this matching, we compute prices for all goods, chosen so that every agent holds a good that maximizes the ratio of her value to its price and every unmatched good has price $1$.
This matching with prices allows us to rescale the valuation functions so that no agent values a matched good more than its price, the agent who holds it values it at exactly its price, and every unmatched good is worth at most $1$ to every agent. Thus \textit{the prices bound the values of the matched goods for all agents at once}, although the agents disagree on these values. This still does not suffice, since an agent whose matched good has a small price may value two unmatched goods together at up to twice as much as her matched good.
We let such an agent take these two goods instead of her matched good, and we keep her in the matching through an \textit{auxiliary good}, a new good that only she values; in this way, the prices keep bounding her values when the matching is recomputed. Theorem~\ref{thm:framework} states the guarantees of the first phase, and our analyses of the two algorithms use the first phase only through these guarantees.

In the second phase, the agents whose matched goods have small prices pick additional goods, in an order determined by the prices. Since the prices bound everyone's values, this order controls how much an agent values the bundles formed before her turn, and every good left after her turn is worth to her at most as much as the good she picked. For GMMS, each such agent picks one good, in nondecreasing order of price. Bundles formed earlier may each be worth up to twice her own bundle to her, so we cannot simply bound their total value. Instead, we assign weights to the goods so that every bundle weighs at most a common bound, whereas, in a partition that violates the $2/3$-GMMS condition, every part weighs at least this bound and some part weighs more.
For PMMS, an agent compares her bundle with only one other bundle at a time, which allows a finer sequence: the agents of the smallest prices pick twice, the second time in the reverse order, and this settles every comparison except those between some agents who pick early and the agents who pick last.
Before the last round, an agent who picked early may therefore exchange her pick for a still-available good that would otherwise break such a comparison, after which the earlier rounds are run again.

Finally, the GMMS algorithm completes the allocation with envy-cycle elimination, which preserves EF1, whereas the PMMS algorithm uses envy-cycle elimination with receiving thresholds, which generalizes the variant of \citet{Kurokawa17}: an agent prevents goods from being added to another bundle only if she values that bundle more than both her own bundle and her threshold.
The thresholds and the picking phase ensure that every bundle that grows in the last phase is worth to every agent at most $3/2$ times her own bundle; then the two bundles together cannot be divided into two parts that are both worth more to her than $5/4$ times her own bundle, which is what $4/5$-PMMS requires. Moreover, an agent who gives away her bundle in a cycle elimination receives a bundle worth more than her threshold, which settles her comparisons with the bundles that do not grow in the last phase.

Section~\ref{sec:framework} presents the framework and gives a more detailed overview of both algorithms, Sections~\ref{sec:gmms} and~\ref{sec:pmms} present and analyze them, Section~\ref{sec:market} proves Theorem~\ref{thm:framework}, Section~\ref{sec:discussion} discusses open questions, Appendix~\ref{app:reduction} contains the proof of the reduction to instances that admit a positive matching (Lemma~\ref{lem:reduction}), and Appendix~\ref{app:tight} shows that our analyses of both algorithms are tight.

\subsection{Further discussion of related work}\label{sec:intro-related}

We refer to the survey of \citet{AmanatidisABFLMVW23} for an overview of fair division of indivisible goods and discuss only the work closest to ours.

\citet{AmanatidisMN20} introduced the Draft-and-Eliminate algorithm, which gives every agent one good in a round of Round-Robin, lets some agents pick a second good, and completes the allocation with envy-cycle elimination; its allocations are simultaneously $(\varphi-1)$-EFX, EF1 and $2/3$-PMMS, and a variant is $4/7$-GMMS. \citet{FarhadiHLSY21} obtained the same EFX guarantee with a first phase that matches the agents to goods so as to maximize the Nash social welfare. Their analysis implicitly contains the normalization that our prices extend, which \citet{HV26} stated explicitly.
\citet{AmanatidisKMS26} combined the two algorithms and obtained their GMMS guarantees through a new analysis, which bounds the maximin share within every group after repeatedly deleting pairs of goods. For a fixed number $n$ of agents, their algorithm guarantees $\min\bigl\{\frac23,\frac{\sqrt{5n^2-4n}-n}{2n-2}\bigr\}$, which equals $2/3$ for $n\in\{3,4\}$ and tends to $\varphi-1$ as $n$ grows, and a variant guarantees $(\sqrt{10}-1)/3\approx0.72$ for three agents.

The same structure was recently used for EFkX by \citet{FilosRatsikasKW26}, whose algorithms are $k/(k+1)$-EFkX and, building on the 3PA algorithm of \citet{AmanatidisFS24}, $(k+1)/(k+2)$-EFkX. \citet{AmanatidisKMV26} improved these guarantees with two algorithms of this form, which also give PMMS and GMMS guarantees, although significantly smaller than ours.

The algorithm of \citet{HV26} gives a guarantee of about $0.648$ for EFX; it forms bundles of three goods in which the two unmatched goods alone give their owner enough value, so that her matched good can be given to another agent. In a later version of the work of \citet{HV26}, \citet{AfshinmehrAAHST26} obtain $\sqrt{2}/2$-EFX, which supersedes this guarantee and the earlier improvements over $\varphi-1$ for special cases, such as $2/3$-EFX for at most eight agents \citep{FilosRatsikasKW26}, for top-$n$ instances \citep{MarkakisS23} and for $3$-value instances \citep{AmanatidisFS24}.
Like ours, their first phase gives some agents pairs of goods and rescales the valuation functions. Its guarantee \citep[Lemma~4.14]{AfshinmehrAAHST26} does not give our Theorem~\ref{thm:framework}, since their phase also forms light pairs, which their holders may value, after rescaling, at less than the parameter that plays the role of $c$, so that property~(3) fails. Although we believe that their analysis, restricted to the formation of heavy pairs, should give Theorem~\ref{thm:framework}, our proof is different: instead of moving matched goods along paths of agents, we keep every agent who receives a pair in the matching through an auxiliary good, recompute a matching that maximizes the product of the values after every change, and use least prices and a comparison lemma to show that the factor by which we divide the valuation function of an agent never decreases. We also use the reduction of \citet{HV26} to instances that admit a positive matching (Lemma~\ref{lem:reduction}).

The PMMS algorithm of \citet{Kurokawa17} also has three phases: the agents pick a first good one after another, where an agent may take the good of an earlier agent, who then picks again; some agents pick a second good in reverse order; and envy-cycle elimination with receiving thresholds allocates the remaining goods. 
\citet{FeldmanFNP26} introduced an epistemic relaxation of PMMS and showed that $4/5$-ap\-prox\-i\-mate allocations exist for it, through a reduction to instances with identical rankings; \citet{FeldmanN26} improved this factor to $2(\sqrt2-1)\approx0.828$, with a different argument that does not give a polynomial-time algorithm, and to $(16-2\sqrt{19})/9\approx0.809$ in polynomial time, through the same reduction.
Upper bounds on the best achievable PMMS factor were obtained by \citet{Golz26} and \citet{BeiLLLT26} before the bound of \citet{FeldmanN26} mentioned above; since every $\alpha$-GMMS allocation is $\alpha$-PMMS and every complete one is $\alpha$-MMS, all these bounds and the bounds for MMS \citep{FeigeST22,EzraG26} also apply to GMMS. \citet{BeiLLLT26} also showed that $4/3$-PMMS allocations exist for additive chores.

\section{Preliminaries}\label{sec:prelims}

Let $N=\{1,\dots,n\}$ be a set of $n$ agents and $M$ a set of $m$ indivisible goods. Every agent $i$ has a nonnegative additive valuation function $v_i$, i.e., $v_i(S)=\sum_{g\in S}v_i(\{g\})$ for every $S\subseteq M$; we write $v_i(g)$ instead of $v_i(\{g\})$. An \emph{allocation} $\mathcal{A}=(A_1,\dots,A_n)$ is a tuple of pairwise disjoint subsets of $M$, where $A_i$ is the \emph{bundle} of agent $i$. Goods that belong to no bundle are \emph{unallocated}, and an allocation is \emph{complete} if every good is allocated; we call an allocation \emph{partial} when we do not require it to be complete. For a partial allocation $\mathcal{A}$, we call the set $\mathcal{P}(\mathcal{A})=M\setminus\bigcup_{i\in N}A_i$ of its unallocated goods its \emph{pool}. For a set of agents $J\subseteq N$, we write $A_J=\bigcup_{j\in J}A_j$.

\begin{definition}\label{def:mms}
Let $i$ be an agent, $S\subseteq M$ and $k$ a positive integer. The \emph{$k$-maximin share} of agent $i$ with respect to $S$ is
\[
\mu_i(k,S)=\max_{(Y_1,\dots,Y_k)}\,\min_{1\le j\le k}v_i(Y_j)\,,
\]
where the maximum is over all partitions $(Y_1,\dots,Y_k)$ of $S$ into $k$ possibly empty parts.
\end{definition}

That is, $\mu_i(k,S)$ is the largest value agent $i$ can guarantee for herself if she partitions $S$ into $k$ parts and then receives the least valuable among them. Since there are finitely many partitions, the maximum is attained; hence $\mu_i(k,S)>\beta$ holds exactly when $S$ can be partitioned into $k$ parts, each worth more than $\beta$ to agent $i$. The maximin share of agent $i$ in the sense of \citet{Budish11} is $\mu_i(n,M)$. Groupwise maximin share fairness \citep{BarmanBKN18} asks for this guarantee within every group of agents, with respect to the goods allocated to the group, and pairwise maximin share fairness \citep{CaragiannisKMPSW19} asks for it within every pair of agents.

\begin{definition}\label{def:gmms-pmms}
Let $\alpha\in(0,1]$. An allocation $\mathcal{A}$ is \emph{$\alpha$-GMMS} if
\[
v_i(A_i)\ge\alpha\,\mu_i(|J|,A_J)\qquad\text{for every } J\subseteq N \text{ and every } i\in J\,.
\]
It is \emph{$\alpha$-PMMS} if $v_i(A_i)\ge\alpha\,\mu_i(2,A_i\cup A_j)$ for every pair of distinct agents $i,j$.
\end{definition}

We write GMMS and PMMS for $1$-GMMS and $1$-PMMS. Taking $J=\{i,j\}$ shows that every $\alpha$-GMMS allocation is $\alpha$-PMMS, and taking $J=N$ shows that every complete $\alpha$-GMMS allocation gives every agent at least an $\alpha$ fraction of her maximin share. Our GMMS algorithm also guarantees envy-freeness up to one good \citep{LiptonMMS04,Budish11}.

\begin{definition}\label{def:ef1}
An allocation $\mathcal{A}$ is \emph{EF1} if for every pair of distinct agents $i,j$ with $A_j\neq\emptyset$ there is a good $g\in A_j$ such that $v_i(A_i)\ge v_i(A_j\setminus\{g\})$.
\end{definition}

Each of the conditions in Definitions~\ref{def:gmms-pmms} and~\ref{def:ef1} involves the valuation function of a single agent $i$, who compares her own bundle with bundles of other agents. Therefore, replacing $v_i$ by $\lambda v_i$ for some $\lambda>0$ does not affect any of them. We will use this freedom to rescale the valuation functions independently throughout this work. Accordingly, when we verify such a condition for an agent $i$, all values, including the values of other agents' bundles, are with respect to $v_i$.

We repeatedly use the following elementary facts about maximin shares, which we prove for completeness; part (b) is a monotonicity lemma of \citet{BouveretL16}.

\begin{lemma}\label{lem:partition}
Let $i$ be an agent, $S\subseteq M$, $k$ a positive integer and $\beta\ge0$.
\begin{enumerate}[label=(\alph*)]
\item If $v_i(S)\le k\beta$, then $\mu_i(k,S)\le\beta$.
\item If $k\ge2$ and $X\subseteq S$ contains at most one good, then $\mu_i(k-1,S\setminus X)\ge\mu_i(k,S)$.
\item For every $Z\subseteq M\setminus S$, we have $\mu_i(k,S\cup Z)\le\mu_i(k,S)+v_i(Z)$.
\end{enumerate}
\end{lemma}

\begin{proof}
For (a), the least valuable part of any partition of $S$ into $k$ parts is worth at most $v_i(S)/k\le\beta$ to agent $i$. For (b), let $(Y_1,\dots,Y_k)$ be a partition of $S$ attaining $\mu_i(k,S)$; since $|X|\le1$, some part, say $Y_k$, contains $X$. Moving the goods of $Y_k\setminus X$ to $Y_1$ gives a partition of $S\setminus X$ into $k-1$ parts, none of which has lost value, since values are nonnegative. For (c), let $(Y_1,\dots,Y_k)$ be a partition of $S\cup Z$ attaining $\mu_i(k,S\cup Z)$. Then $(Y_1\setminus Z,\dots,Y_k\setminus Z)$ is a partition of $S$ in which every part has lost value at most $v_i(Z)$. Hence $\mu_i(k,S)\ge\min_j v_i(Y_j\setminus Z)\ge\mu_i(k,S\cup Z)-v_i(Z)$.
\end{proof}

We refer to arguments that bound a maximin share by part (a), i.e., by $\mu_i(k,S)\le v_i(S)/k$, as \emph{averaging}.
Applying part (b) once for every removed agent gives the following.

\begin{corollary}\label{cor:remove-small}
Let $\mathcal{A}$ be an allocation, $J\subseteq N$ and $i\in J$. Let $J'$ be obtained from $J$ by removing any agents other than $i$ whose bundles contain at most one good. Then $\mu_i(|J|,A_J)\le\mu_i(|J'|,A_{J'})$.
\end{corollary}

In particular, every agent $i$ satisfies $\mu_i(2,A_i\cup A_j)\le\mu_i(1,A_i)=v_i(A_i)$ whenever $|A_j|\le1$, and when we verify the $\alpha$-GMMS condition for agent $i$, it suffices to consider sets $J$ in which every agent other than $i$ holds at least two goods.

\paragraph{Instances with a positive matching.}
We say that an instance \emph{admits a positive matching} if there is an assignment of distinct goods to all agents such that every agent values her assigned good positively. The following reduction allows us to restrict attention to such instances. 

\begin{lemma}\label{lem:reduction}
Let $\alpha\in(0,1]$ and consider any of the following properties of complete allocations: $\alpha$-\textup{GMMS}; $\alpha$-\textup{GMMS} and \textup{EF1}; $\alpha$-\textup{PMMS}. If every instance that admits a positive matching has a complete allocation with this property, then so does every instance. If, in addition, such an allocation can be computed in strongly polynomial time for every instance with rational values that admits a positive matching, then the same holds for every instance with rational values.
\end{lemma}

The reduction rests on a standard alternating-path argument, which \citet{HV26} uses for EFX; we include its short proof in Appendix~\ref{app:reduction}, since here the fairness notions are different. In short, a maximum matching of the agents to goods that they value positively identifies a set $N_0$ of agents and a set $M_0$ of goods such that every agent of $N_0$ values positively only goods of $M_0$, the matching gives every good of $M_0$ to a different agent of $N_0$, and the remaining agents and goods form an instance that admits a positive matching.

\section{The framework}\label{sec:framework}

As explained in Section~\ref{sec:intro-results}, both of our algorithms follow a three-phase approach: first every agent receives one good, then some agents receive additional goods, and finally a variant of envy-cycle elimination \citep{LiptonMMS04} allocates the remaining goods. The analysis of the last phase needs the remaining goods to be small compared with the bundles that the agents already hold. The difficulty is that the first phase may give an agent a good of small value while many goods that she values highly remain unallocated, and that the agents may disagree on which goods are valuable.

Our first phase addresses this difficulty. It provides a common scale for all agents: after a suitable rescaling of every valuation function, prices bound the values of the matched goods for all agents simultaneously, and every other good, allocated in the first phase or not, is worth at most $1$ to every agent. Moreover, some agents receive two goods instead of one, which ensures that no agent values two unallocated goods more than $c$ in total, where $c$ is a parameter of the first phase.
Section~\ref{sec:framework-scale} states the guarantees of the first phase, which we prove in Section~\ref{sec:market}, and Section~\ref{sec:framework-completion} describes the variant of envy-cycle elimination that we use in the last phase. Section~\ref{sec:framework-template} gives an overview of how the two algorithms combine these ingredients. By Lemma~\ref{lem:reduction}, in Sections~\ref{sec:framework}--\ref{sec:market} we assume that the instance admits a positive matching.

\subsection{A common scale for all agents}\label{sec:framework-scale}

The following theorem is the outcome of the first phase of both algorithms. The parameter $c$ will be $3/2$ for GMMS and $9/5$ for PMMS.

\begin{theorem}\label{thm:framework}
Let $c\ge1$ and consider an instance that admits a positive matching. There exist a partial allocation $\mathcal{D}=(D_1,\dots,D_n)$ in which every bundle consists of one or two goods, a positive scaling factor for the valuation function of every agent, and a number $p_g\ge1$ for every good $g$ that forms a bundle of $\mathcal{D}$ on its own, such that, with respect to the rescaled valuation functions and with $\mathcal{P}(\mathcal{D})$ denoting its pool:
\begin{enumerate}[label=(\arabic*)]
\item every agent values every good $g$ that forms a bundle of $\mathcal{D}$ on its own at most $p_g$, and the agent holding $g$ values it at exactly $p_g$;
\item every agent values every good of $\mathcal{P}(\mathcal{D})$, and every good that belongs to a bundle of $\mathcal{D}$ with two goods, at most $1$;
\item every agent whose bundle in $\mathcal{D}$ consists of two goods values this bundle at exactly $c$;
\item every agent values every two distinct goods of $\mathcal{P}(\mathcal{D})$ at most $c$ in total.
\end{enumerate}
If $c$ and all values are rational, such an allocation, scaling factors and numbers $p_g$ can be computed in strongly polynomial time.
\end{theorem}

We call a good that forms a bundle of $\mathcal{D}$ on its own a \emph{matched good} and $p_g$ its \emph{price}; the \emph{price of an agent} who holds a matched good is the price of her matched good, and we call her an \emph{agent of price}~$p_g$. An agent whose bundle in $\mathcal{D}$ consists of two goods is a \emph{pair holder}. The first phase gives a price to every good that is not in a pair, but every good of the pool has price $1$, so Theorem~\ref{thm:framework} states only the prices of the matched goods; property (2) is what remains of the other prices. Since rescaling does not affect the fairness notions that we consider, after applying Theorem~\ref{thm:framework} we replace every valuation function by its rescaled version, and we keep writing $v_i$ for it.

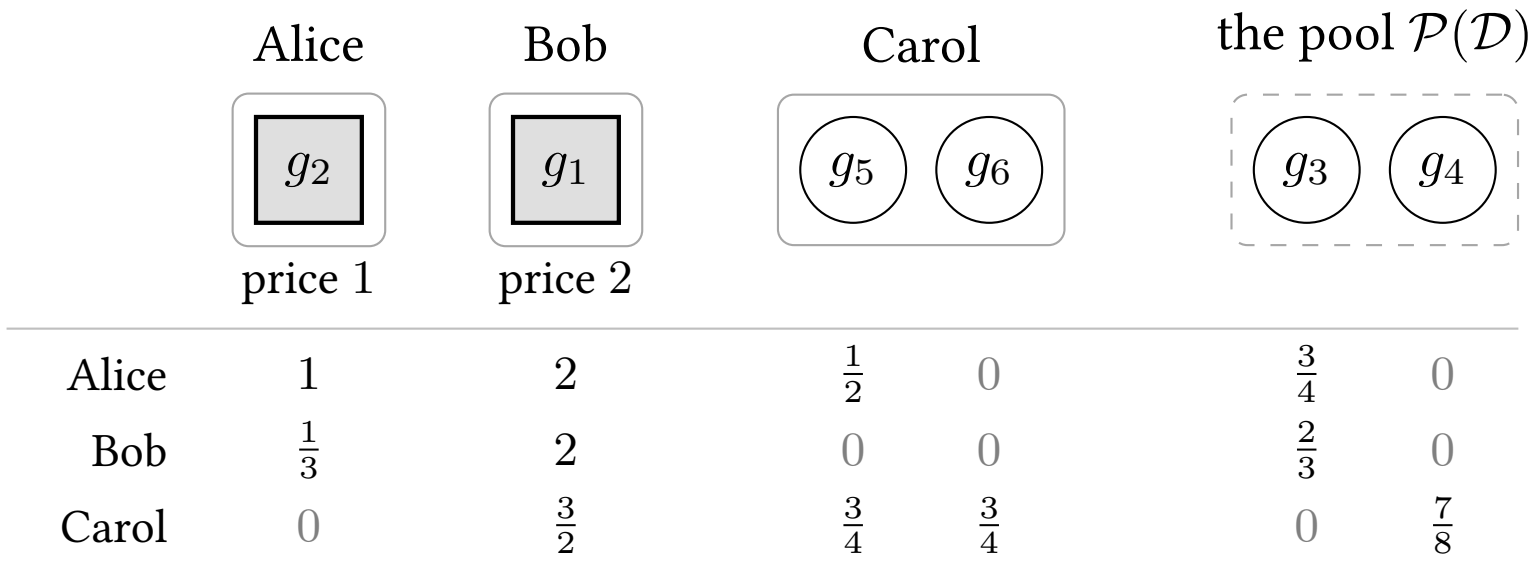
\begin{figure}[t]
\centering
\begin{tikzpicture}[font=\small]
  \node[matched] (m2) at (0,0) {$g_2$};
  \node[matched] (m1) at (1.7,0) {$g_1$};
  \node[good] (q5) at (3.6,0) {$g_5$};
  \node[good] (q6) at (4.5,0) {$g_6$};
  \node[good] (p3) at (6.6,0) {$g_3$};
  \node[good] (p4) at (7.5,0) {$g_4$};
  \node[bundle,fit=(m2)] (B1) {};
  \node[bundle,fit=(m1)] (B2) {};
  \node[bundle,fit=(q5)(q6)] (B3) {};
  \node[poolbox,fit=(p3)(p4)] (P) {};
  \node[above=2pt of B1.north] {Alice};
  \node[above=2pt of B2.north] {Bob};
  \node[above=2pt of B3.north] {Carol};
  \node[above=2pt of P.north] {the pool $\mathcal{P}(\mathcal{D})$};
  \node[font=\footnotesize] at (0,-0.75) {price $1$};
  \node[font=\footnotesize] at (1.7,-0.75) {price $2$};
  \foreach \y/\name in {-1.35/Alice,-1.85/Bob,-2.35/Carol}
    \node[anchor=east,font=\footnotesize] at (-0.8,\y) {\name};
  \foreach \x/\a/\b/\c in {0/1/\frac13/\grayzero, 1.7/2/2/\frac32, 3.6/\frac12/\grayzero/\frac34, 4.5/\grayzero/\grayzero/\frac34, 6.6/\frac34/\frac23/\grayzero, 7.5/\grayzero/\grayzero/\frac78}{
    \node[font=\footnotesize] at (\x,-1.35) {$\a$};
    \node[font=\footnotesize] at (\x,-1.85) {$\b$};
    \node[font=\footnotesize] at (\x,-2.35) {$\c$};
  }
  \draw[gray!50] (-2.0,-1.05) -- (8.0,-1.05);
\end{tikzpicture}
\caption{The outcome of the first phase in Example~\ref{ex:scale}, for $c=3/2$ and with respect to the rescaled valuation functions. Matched goods are drawn as squares, a solid box shows the bundle of each agent in $\mathcal{D}$, and the dashed box shows the pool; below every good are its values for Alice, Bob and Carol. Every agent values each matched good at most its price, and its holder values it at exactly its price (property~(1)); every good of Carol's pair and of the pool is worth at most $1$ to every agent (property~(2)); Carol values her pair at exactly $c$ (property~(3)); and no agent values the two goods of the pool at more than $c$ in total (property~(4)). Since the prices bound the values of the matched goods for all agents at the same time, they place all agents on a common scale.}
\label{fig:framework}
\end{figure}

Property (1) is what makes prices useful: comparing the prices of two matched goods compares upper bounds on their values that hold for every agent at the same time. In particular, an agent whose price is $p$ values every matched good of price at most $p$ no more than her own good. Property (2) says that the unallocated goods, which are the goods used in the second and third phases, are small for every agent, and property (4) says that they are also small in pairs: for every agent, at most one good of $\mathcal{P}(\mathcal{D})$ is worth more than $c/2$ to her. Finally, by properties (2) and (3), a pair holder values each good of her pair at most $1$ and her whole pair at $c$, which places her in a position similar to that of an agent whose matched good has price $c$. Figure~\ref{fig:framework} illustrates these properties.

\begin{example}\label{ex:scale}
Let $c=3/2$ and consider three agents, Alice, Bob and Carol, and six goods $g_1,\dots,g_6$ with the following values.
\begin{center}
\begin{tabular}{lcccccc@{\qquad}cccccc}
\toprule
& \multicolumn{6}{c}{original values} & \multicolumn{6}{c}{rescaled values}\\
& $g_1$ & $g_2$ & $g_3$ & $g_4$ & $g_5$ & $g_6$ & $g_1$ & $g_2$ & $g_3$ & $g_4$ & $g_5$ & $g_6$\\
\midrule
Alice & $8$ & $4$ & $3$ & \grayzero & $2$ & \grayzero & $2$ & $1$ & $3/4$ & \grayzero & $1/2$ & \grayzero\\
Bob & $6$ & $1$ & $2$ & \grayzero & \grayzero & \grayzero & $2$ & $1/3$ & $2/3$ & \grayzero & \grayzero & \grayzero\\
Carol & $12$ & \grayzero & \grayzero & $7$ & $6$ & $6$ & $3/2$ & \grayzero & \grayzero & $7/8$ & $3/4$ & $3/4$\\
\bottomrule
\end{tabular}
\end{center}
Let Alice hold $g_2$ and Bob hold $g_1$, with prices $p_{g_2}=1$ and $p_{g_1}=2$, let Carol hold the pair $\{g_5,g_6\}$, and divide the values of Alice, Bob and Carol by $4$, $3$ and $8$, respectively. Then $\mathcal{P}(\mathcal{D})=\{g_3,g_4\}$, Carol is a pair holder, and properties (1)--(4) hold; Figure~\ref{fig:framework} shows this outcome. Alice values $g_1$ more than her own good, but its price certifies that $g_1$ is worth at most $2$ to every agent, while Bob, who holds it, values it at exactly $2$. The fact that the original values of Alice are larger than those of Bob plays no role. Carol values her pair at exactly $c$, and every good of her pair and of the pool is worth at most $7/8$ to every agent.
\end{example}

\paragraph{How Theorem~\ref{thm:framework} is obtained.}
Without pairs, properties (1) and (2) are provided by a matching of the agents to goods that maximizes the product of their values, together with prices under which every agent holds a good that maximizes the ratio of her value to its price and every unmatched good has price~$1$ (Definition~\ref{def:supporting} and Lemma~\ref{lem:existence}); this is the normalization of \citet{FarhadiHLSY21} and \citet{HV26} mentioned in Section~\ref{sec:intro-related}. In Example~\ref{ex:scale}, the unique matching that maximizes the product of the values gives $g_2$ to Alice, $g_1$ to Bob and $g_4$ to Carol, and its least prices (Section~\ref{sec:market-prices}) are $2$ for $g_1$ and $1$ for all other goods. We think of the goods that take part in the matching as a \emph{market}: after taking logarithms of values and prices, a matching with such prices resembles a competitive equilibrium of an assignment market in the sense of \citet{ShapleyS71}, in which every agent is assigned a good that maximizes her utility at the given prices (Section~\ref{sec:market-prices}).

Property (4), however, may fail for such a matching, since an agent of small price may value two unmatched goods at up to $2$. Whenever two goods of the pool are together worth more than $c$ to some agent, we give her these two goods instead of her matched good. To keep the prices meaningful for her, she stays in the market: the two goods leave it, and an auxiliary good enters it, a new good that she values at $1/c$ times her value for the pair and every other agent values at $0$. If a recomputed matching that maximizes the product of the values does not assign this good to her, she returns her pair.
In Example~\ref{ex:scale}, Carol values her matched good $g_4$ at $7$ and the two goods $g_5$ and $g_6$ of the pool at $12>\frac32\cdot7$ in total; she receives them, her auxiliary good is worth $8$ to her, and the next matching that maximizes the product of the values matches her to it, so that $g_4$ joins the pool. Using the least prices that support a matching, we show that the factor by which we divide the valuation function of any agent never decreases; hence a bound that holds for a good when it enters a pair remains valid after the final rescaling, and the procedure terminates. Section~\ref{sec:market} gives the details. Figure~\ref{fig:market} shows an example.

\subsection{Completing a partial allocation}\label{sec:framework-completion}

Let $\mathcal{B}=(B_1,\dots,B_n)$ be a partial allocation and fix a number $\tau_i\ge0$ for every agent $i$, which we call her \emph{receiving threshold}. Given an allocation $\mathcal{A}$, consider the directed graph on $N$ with an edge from $i$ to $j\neq i$ whenever
\[
v_i(A_j)>\max\{v_i(A_i),\tau_i\}\,.
\]
When all thresholds are $0$, this is the usual envy graph. Algorithm~\ref{alg:ece} starts from $\mathcal{B}$ and repeats two operations until every good is allocated: if the graph has a directed cycle, every agent on the cycle receives the bundle of her successor; otherwise, a good is added to the bundle of a \emph{source}, i.e., an agent with no incoming edges. We call the first operation a \emph{cycle elimination} and the second an \emph{insertion}. With zero thresholds, this is the envy-cycle elimination algorithm of \citet{LiptonMMS04}. Thresholds of this kind appear in the PMMS algorithm of \citet{Kurokawa17}, where some agents have threshold equal to $\sqrt2$ times their value for the first good they receive. With a positive threshold, agent $i$ blocks insertions into the bundle of agent $j$ only if she values that bundle more than both her own bundle and her threshold. This lets the bundle of agent $j$ grow, in the eyes of agent $i$, beyond the value of her own bundle, up to her threshold.
The cost is that EF1 is no longer guaranteed, and that a bundle that grows may be worth to agent $i$ up to her threshold plus one good, rather than her own bundle plus one good. In return, an agent who gives away her bundle in a cycle elimination receives a bundle worth more than her threshold, by part (b) of Lemma~\ref{lem:ece} below.

\begin{algorithm}[htb]
\caption{Envy-cycle elimination with receiving thresholds}\label{alg:ece}
\begin{algorithmic}[1]
\Require a partial allocation $\mathcal{B}$, thresholds $\tau_1,\dots,\tau_n\ge0$
\State $\mathcal{A}\gets\mathcal{B}$
\While{$\mathcal{P}(\mathcal{A})\neq\emptyset$}
  \State Let $G$ be the graph on $N$ with an edge $i\to j$ whenever $i\neq j$ and $v_i(A_j)>\max\{v_i(A_i),\tau_i\}$
  \If{$G$ has a directed cycle $i_1\to i_2\to\dots\to i_k\to i_1$}
    \State $(A_{i_1},\dots,A_{i_{k-1}},A_{i_k})\gets(A_{i_2},\dots,A_{i_k},A_{i_1})$ \Comment{rotate the bundles along the cycle}
  \Else
    \State Choose a source $j$ of $G$ and a good $g\in\mathcal{P}(\mathcal{A})$
    \State $A_j\gets A_j\cup\{g\}$
  \EndIf
\EndWhile
\State \Return $\mathcal{A}$
\end{algorithmic}
\end{algorithm}

In the analysis it is convenient to view bundles as sets of goods that move between agents: a cycle elimination changes the owners of some bundles but not their contents, whereas an insertion adds a good to a single bundle. Part (d) of the following lemma bounds the bundles that grow, and part (b) is the reason behind using thresholds.
For $\tau_i=0$, part (d) is the classical property of envy-cycle elimination.

\begin{lemma}\label{lem:ece}
Let $\mathcal{B}$ be a partial allocation and let $\tau_1,\dots,\tau_n\ge0$. Algorithm~\ref{alg:ece} terminates after $|\mathcal{P}(\mathcal{B})|$ insertions and at most $|\mathcal{P}(\mathcal{B})|\,n(n-1)/2$ cycle eliminations, and returns a complete allocation $\mathcal{A}$ with the following properties.
\begin{enumerate}[label=(\alph*)]
\item During the execution, the value of every agent for her own bundle never decreases; in particular, $v_i(A_i)\ge v_i(B_i)$ for every agent $i$.
\item Every agent who receives a bundle in some cycle elimination satisfies $v_i(A_i)>\tau_i$.
\item Every bundle of $\mathcal{A}$ that received no good during the execution is equal to a bundle of $\mathcal{B}$.
\item Let $X$ be a bundle of $\mathcal{A}$ that received at least one good during the execution, and let $g$ be the last good it received. Then $v_i(X)\le\max\{v_i(A_i),\tau_i\}+v_i(g)$ for every agent $i$.
\item If $\tau_i=0$ for every agent $i$ and $\mathcal{B}$ is \textup{EF1}, then $\mathcal{A}$ is \textup{EF1}.
\end{enumerate}
\end{lemma}

\begin{proof}
An insertion only adds a good to a bundle, which does not decrease any value. In a cycle elimination, every agent on the cycle receives a bundle that she values more than $\max\{v_i(A_i),\tau_i\}\ge v_i(A_i)$, and all other agents keep their bundles. This proves (a), and also shows that every agent receiving a bundle in a cycle elimination values it more than $\tau_i$; by (a), this remains true until the end, which proves (b). Part (c) holds because cycle eliminations do not change the contents of bundles.

For (d), consider the step in which $g$ was added to $X$, and let $\mathcal{A}'$ be the allocation right before that step. Since $g$ is the last good that $X$ received and cycle eliminations do not change the contents of bundles, at that time $X\setminus\{g\}$ was the bundle of a source $j$. If $i\neq j$, there was no edge from $i$ to $j$, so $v_i(X\setminus\{g\})\le\max\{v_i(A'_i),\tau_i\}$; if $i=j$, then $v_i(X\setminus\{g\})=v_i(A'_i)$. By (a), $v_i(A'_i)\le v_i(A_i)$.
Hence $v_i(X)=v_i(X\setminus\{g\})+v_i(g)\le\max\{v_i(A_i),\tau_i\}+v_i(g)$.

For (e), we show that every step preserves EF1. A cycle elimination does not change the collection of bundles and, by (a), does not decrease the value of any agent for her own bundle; thus every EF1 condition that held before the cycle elimination still holds, while the condition of an agent toward her previous bundle holds trivially. When a good $g$ is added to the bundle of a source $j$, every other agent $i$ satisfies $v_i(A_j)\le v_i(A_i)$ before the insertion, since $\tau_i=0$; so removing $g$ from the enlarged bundle satisfies her EF1 condition toward $j$. No other bundle changes, and the value of agent $j$ for her own bundle does not decrease.

Finally, there are exactly $|\mathcal{P}(\mathcal{B})|$ insertions, since each of them allocates one good. Between two consecutive insertions, the contents of the $n$ bundles do not change, and every cycle elimination strictly improves the value of each agent on its cycle for her own bundle. Hence each agent takes part in at most $n-1$ cycle eliminations between two consecutive insertions, since she holds each of the $n$ bundles at most once.
Since a cycle contains at least two agents, there are at most $n(n-1)/2$ cycle eliminations before each insertion, and none after the last one. A graph without directed cycles has a source, so the algorithm makes progress in every iteration.
\end{proof}

\subsection{Overview of the two algorithms}\label{sec:framework-template}

Both algorithms first apply Theorem~\ref{thm:framework}, then let some agents pick additional goods from $\mathcal{P}(\mathcal{D})$, and finally complete the allocation with Algorithm~\ref{alg:ece}. In both algorithms, the picking phase consists of partial rounds of Round-Robin: the agents choose their favorite available good, i.e., an available good that they value most (ties are broken arbitrarily in the GMMS algorithm and by a fixed order of the goods in the PMMS algorithm), and the order of turns is determined by prices. From the perspective of an agent $i$ of price $p$, this gives two kinds of control. 
First, if the agents who pick before agent $i$ have price at most $p$, as is the case when the agents pick in nondecreasing order of price, then their matched goods are worth at most $p$ to her, by property (1) of Theorem~\ref{thm:framework}. Second, every good picked after a turn of agent $i$, or left unallocated after that turn, is worth to her at most as much as the good she picked at that turn. Table~\ref{tab:template} summarizes how the two algorithms instantiate the three phases.

\begin{table}[ht]
\centering
\small
\begin{tabular}{@{}p{2.6cm}p{4.8cm}p{7.3cm}@{}}
\toprule
& $2/3$-GMMS and EF1 (Section~\ref{sec:gmms}) & $4/5$-PMMS (Section~\ref{sec:pmms})\\
\midrule
$c$ in Theorem~\ref{thm:framework} & $3/2$ & $9/5$\\[1ex]
Picking phase & every agent of price at most $3/2$ picks one good if one is available; nondecreasing order of price & agents of price at most $9/5$ pick one or two goods in rounds 1--5, with the round and the order of turns determined by price; then agents of price in $(9/5,2]$ and pair holders pick one good each in a final round\\[1ex]
 Retained goods & none & after rounds 1--5, an agent of round~1 may retain an available good worth more than a quarter of her bundle to her, if her price is at most $6/5$ and her pick is worth at most $3/5$ to her, and later a second one; rounds 1--5 are then run again, and she keeps her retained goods unless a good that she values more than her original pick is available at her turn\\[1ex]
Thresholds $\tau_i$ & $0$ & $\frac32v_i(C_i)-q_i$, where $\mathcal{C}$ is the allocation after the picking phase and $q_i$ the largest value of agent $i$ for a remaining good, or $0$ if no good remains\\
\bottomrule
\end{tabular}
\caption{The two instantiations of the framework.}\label{tab:template}
\end{table}

\paragraph{The GMMS algorithm.}
With $c=3/2$, every agent of price at most $3/2$ picks one good if one is available, in nondecreasing order of price. The agents of price more than $3/2$ and the pair holders take no part in the picking phase: by Theorem~\ref{thm:framework} they already hold bundles worth at least $3/2$, and, by property (4), at most one good of $\mathcal{P}(\mathcal{D})$ is worth more than half of that to each of them; Section~\ref{sec:gmms-algorithm} explains why this suffices.
For a picking agent, the bundles of two goods formed no later than her turn may be worth up to twice her own bundle.
Averaging over the bundles of a group may then fail, and Section~\ref{sec:gmms-analysis} replaces values by weights for which an averaging argument works. The completion is envy-cycle elimination without thresholds, which preserves EF1. Appendix~\ref{app:tight} shows that the factor $2/3$ is tight for this algorithm, under the natural assumption that all ties are broken lexicographically.

\begin{figure}[t]
\centering
\begin{tikzpicture}[font=\small,
  rnd/.style={-{Stealth[length=2.2mm]},very thick,blue!55!black},
  guide/.style={gray!35}]
  \node[anchor=west] at (-0.3,1.75) {Algorithm~\ref{alg:gmms} ($c=3/2$)};
  \draw[rnd] (0,1.0) -- (6,1.0) node[midway,above,black] {one pick each};
  \node at (9.6,1.0) {no pick; the pair holders do not pick either};
  \draw[->] (-0.3,0) -- (13.3,0) node[right] {price};
  \foreach \x/\l in {0/1,2/\frac{27}{25},4/\frac54,6/\frac32,8/\frac53,10/\frac95,12/2}
    \draw (\x,0.08) -- (\x,-0.08) node[below] {$\l$};
  \node[anchor=west] at (-0.3,-1.0) {Algorithm~\ref{alg:pmms} ($c=9/5$); time runs downward};
  \foreach \x in {0,2,4,8,10} \draw[guide] (\x,-1.3) -- (\x,-5.15);
  \draw[guide] (12,-4.45) -- (12,-5.15); \draw[guide] (12,-1.3) -- (12,-1.95);
  \draw[rnd] (2,-1.7) -- (4,-1.7) node[midway,above,black] {round 1};
  \draw[rnd] (0,-2.3) -- (2,-2.3) node[midway,above,black] {round 2};
  \draw[rnd] (4,-2.9) -- (8,-2.9) node[midway,above,black] {round 3};
  \draw[rnd] (2,-3.5) -- (0,-3.5) node[midway,above,black] {round 4};
  \draw[rnd] (8,-4.1) -- (10,-4.1) node[midway,above,black] {round 5};
  \draw[decorate,decoration={brace,amplitude=5pt}] (10.35,-1.45) -- (10.35,-4.25)
    node[midway,right=6pt,align=left] {one pass; a new pass\\ starts after a release\\ or a retention};
  \draw[rnd] (10,-4.85) -- (12,-4.85) node[midway,above,black] {final round};
  \node[anchor=west,align=left] at (12.1,-5.0) {then the\\ pair holders};
  \node at (12.75,-1.7) {no pick};
\end{tikzpicture}
\caption{The picking phases on an axis of prices (not to scale). Top: in Algorithm~\ref{alg:gmms}, every agent of price at most $3/2$ picks one good, in nondecreasing order of price. Bottom: in Algorithm~\ref{alg:pmms}, every arrow is a round, drawn in the direction of its order of turns, and later rounds are drawn lower. The agents of price at most $27/25$ pick twice, in rounds~2 and~4, where round~4 reverses round~2, and every other agent of price at most $9/5$ picks once, in round~1, 3 or~5. Rounds 1--5 form a pass, and a new pass starts if the pass releases goods or if an agent of round~1 retains a good after it. The final round, for the agents of price in $(9/5,2]$ and then for the pair holders, takes place once, after the last pass, and agents of price more than $2$ never pick.}
\label{fig:rounds}
\end{figure}
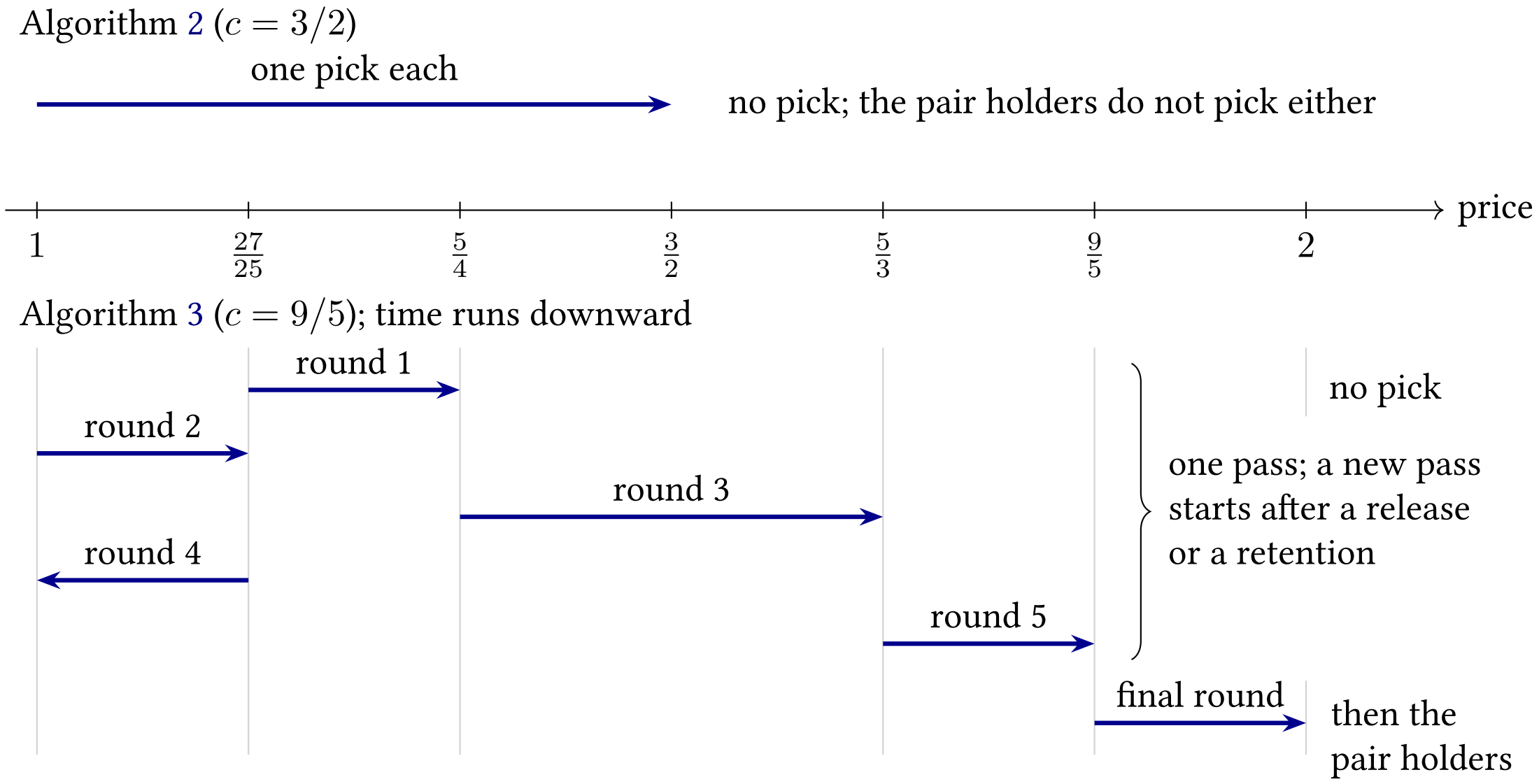

\paragraph{The PMMS picking phase.}
For PMMS, every comparison involves only two bundles, which allows a much finer picking sequence, analyzed by explicit arguments about partitions into two parts.
With $c=9/5$, agents of price in $(27/25,9/5]$ pick once, in round 1, 3 or 5, according to their price. Agents of price at most $27/25$ pick twice, in rounds 2 and 4, where round 4 reverses round 2. Finally, agents of price in $(9/5,2]$ and pair holders pick one good each, in a \textit{final round}. Agents of price more than $2$ do not need to pick, since every remaining good is worth less than half of their matched good to them. Section~\ref{sec:pmms-algorithm} explains these choices. Figure~\ref{fig:rounds} shows the order of the picks in both algorithms.

\paragraph{Retained goods and passes.}
We call an execution of rounds 1--5 a \textit{pass}. After a pass, an agent of round 1 whose price and pick are small enough may \textit{retain} a good that is still available and worth more than a quarter of her bundle to her, i.e., keep it together with her matched good in place of her pick, since an agent of the final round could otherwise pick it and make her comparison fail, and a new pass starts, in which the agents pick anew. 
In later passes, she skips her turn unless a good that she values more than her original pick is available at her turn. In the latter case she \textit{releases} her retained goods and picks her favorite available good; the released goods become available again only in the next pass.
She may retain a second good in the same way. These rules ensure that the value of every agent for her pick at each turn of rounds 1--5, or for her original pick if she skips the turn, never decreases from one pass to the next, and that there are at most $3n(m+1)+1$ passes. We run the final round only once, after the last pass.

\paragraph{Completion with thresholds.}
For PMMS, Algorithm~\ref{alg:ece} uses the thresholds $\tau_i=\frac32v_i(C_i)-q_i$ of Table~\ref{tab:template}. As long as $q_i\le\frac12v_i(C_i)$, every bundle that grows in the completion is worth to agent $i$ at most $\frac32$ times her final bundle, by Lemma~\ref{lem:ece}(d), and if she gives away her bundle in a cycle elimination, she receives a bundle worth more than her threshold, by Lemma~\ref{lem:ece}(b). The picking phase provides the bounds that this argument needs (Section~\ref{sec:pmms-proof} gives the argument and these bounds in detail).

\section{A \texorpdfstring{$2/3$}{2/3}-GMMS and EF1 allocation}\label{sec:gmms}

In this section, we prove our first main result.

\begin{theorem}\label{thm:gmms}
Every instance with nonnegative additive valuation functions admits a complete allocation that is $2/3$-\textup{GMMS} and \textup{EF1}. If all values are rational, such an allocation can be computed in strongly polynomial time.
\end{theorem}

The rest of this section is dedicated to setting up the proof of Theorem~\ref{thm:gmms}, which is concluded in Section~\ref{sec:gmms-proof}.
By Lemma~\ref{lem:reduction}, it suffices to prove Theorem~\ref{thm:gmms} for instances that admit a positive matching. Until the proof of the theorem at the end of this section, we only consider such instances.

\subsection{The algorithm and its basic properties}\label{sec:gmms-algorithm}

To verify the $2/3$-GMMS condition for an agent $i$ and a group $J$ containing her, we may ignore the agents of $J$ other than $i$ who hold a single good, by Corollary~\ref{cor:remove-small}.
Further, it suffices, by Lemma~\ref{lem:partition}(a), to show that the bundles of the agents of $J$ are worth at most $\frac32v_i(A_i)$ to her on average.

The bundles that receive goods in the last phase are, in some sense, under control: by Lemma~\ref{lem:ece}(d) with zero thresholds, which the GMMS algorithm uses, such a bundle is worth at most $v_i(A_i)$ plus the value of the last good it received, which is a good of the pool $\mathcal{P}(\mathcal{D})$.
Thus agent $i$ is in danger only if some goods of $\mathcal{P}(\mathcal{D})$ are worth more than half of her bundle to her, or if some bundles of two goods that were formed before the last phase are worth more than $3/2$ times her bundle. 

For a pair holder or an agent of price more than $3/2$ it is not hard to argue about this never happening, despite the fact that (at most) one good of $\mathcal{P}(\mathcal{D})$ might be worth more than half of her bundle to her. For an agent $i$ of price $p\le3/2$, on the other hand, this is not the case, since her bundle in $\mathcal{D}$ is her matched good alone, which may be worth only $1$ to her.
Such an agent therefore picks her favorite available good, and the picks take place in nondecreasing order of price. This directly covers the comparison with most agents. 
The only bundles with at least two goods that may still be worth to agent $i$ more than $3/2$ times her bundle are those formed no later than her turn, which may be worth up to $2p$. Lemma~\ref{lem:gmms-picking} provides a novel way of dealing with these.

\begin{algorithm}[t]
\caption{A $2/3$-GMMS and EF1 allocation}\label{alg:gmms}
\begin{algorithmic}[1]
\Require an instance that admits a positive matching
\State Apply Theorem~\ref{thm:framework} with $c=3/2$ (Algorithm~\ref{alg:market}), rescale the valuation functions, and let $\mathcal{D}$ be as in the theorem
\State $\mathcal{C}\gets\mathcal{D}$
\For{every agent $i$ of price at most $3/2$, in nondecreasing order of price}\label{line:gmms_for} \Comment{the picking phase}
  \If{$\mathcal{P}(\mathcal{C})\neq\emptyset$}
    \State Choose a good $g\in\mathcal{P}(\mathcal{C})$ that maximizes $v_i(g)$
    \State $C_i\gets C_i\cup\{g\}$ \label{line:gmms_endfor}
  \EndIf
\EndFor
\State \Return the allocation computed by Algorithm~\ref{alg:ece} with input $\mathcal{C}$ and $\tau_i=0$ for every agent $i$
\end{algorithmic}
\end{algorithm}

Algorithm~\ref{alg:gmms} breaks ties between agents of equal price and between goods of equal value arbitrarily, and the choices of Algorithms~\ref{alg:market} and~\ref{alg:ece} are arbitrary as well; our arguments hold for any tie-breaking.
We call the agents of price at most $3/2$ \emph{picking agents}; pair holders and agents of price more than $3/2$ do not pick an additional good in lines~\ref{line:gmms_for}--\ref{line:gmms_endfor}. The position of a picking agent in the order of the picks is her \emph{turn}. If some good is still unallocated at her turn, she \emph{picks} an available good of maximum value to her, and her bundle in $\mathcal{C}$, which consists of her matched good and her picked good, is a \emph{pick pair}. Thus every bundle of $\mathcal{C}$ is a single matched good, the pair of a pair holder, or a pick pair. Throughout this section, $\mathcal{A}$ denotes the allocation returned by Algorithm~\ref{alg:gmms}, and $\mathcal{C}$ the allocation at the end of the picking phase, so that $\mathcal{P}(\mathcal{C})$ is the set of goods that envy-cycle elimination (Algorithm~\ref{alg:ece}) allocates. The following lemma states what the order of the picks gives. Note that part~(a) also covers the pick pair of agent $i$ herself, which another agent may hold after a cycle elimination.

\begin{lemma}\label{lem:pick}
Let $i$ be a picking agent of price $p$, and let $x$ be her value for the good she picked (or $x=0$ if no good was available at her turn). Then $1\le p\le3/2$, $0\le x\le1$ and $v_i(C_i)=p+x$. Moreover, the following hold.
\begin{enumerate}[label=(\alph*)]
\item Every good of the pair of a pair holder, and every good of the bundle in $\mathcal{C}$ of a picking agent whose turn is not later than that of agent $i$, is worth at most $p$ to agent $i$.
\item The matched good of every picking agent is worth at most $3/2$ to agent $i$.
\item Every good picked after the turn of agent $i$, and every good of $\mathcal{P}(\mathcal{C})$, is worth at most $x$ to agent $i$.
\end{enumerate}
\end{lemma}

\begin{proof}
By Theorem~\ref{thm:framework}, every price is at least $1$, and $p\le3/2$ since agent $i$ is a picking agent. Her picked good, if any, belongs to $\mathcal{P}(\mathcal{D})$, so $x\le1$ by property~(2) of Theorem~\ref{thm:framework}, and she values her matched good at exactly $p$ by property~(1) of the theorem; hence $v_i(C_i)=p+x$. For (a), the goods of the pair of a pair holder are worth at most $1\le p$ to agent $i$, by property~(2). A picking agent whose turn is not later than that of agent $i$ has price at most $p$, since the picking phase follows nondecreasing prices, so her matched good is worth at most $p$ to agent $i$, by property~(1); her picked good, if any, belongs to $\mathcal{P}(\mathcal{D})$ and is worth at most $1\le p$ to agent $i$. Part (b) follows from property~(1), since picking agents have price at most $3/2$. 
Finally, for (c), the set of available goods only shrinks during the picking phase, so every good picked after the turn of agent $i$ (if any), and every good of $\mathcal{P}(\mathcal{C})$ (if any), was available at her turn.
So, if some good was available at her turn, agent $i$ picked one of maximum value to her and, hence, each of these goods is worth at most $x$ to her.
\end{proof}

We call a bundle of $\mathcal{A}$ \emph{grown} if it received at least one good during the execution of Algorithm~\ref{alg:ece}, and \emph{intact} otherwise. By Lemma~\ref{lem:ece}(c), every intact bundle is a bundle of $\mathcal{C}$; in particular, every intact bundle with at least two goods is the pair of a pair holder or a pick pair. Since cycle eliminations move bundles between agents, we refer to an intact bundle by the way it was formed, independently of its owner in $\mathcal{A}$. For example, the pick pair of a picking agent $j$ is the bundle that $j$ held in $\mathcal{C}$, even if another agent holds it in $\mathcal{A}$. 
Every grown bundle $X$ received at least one good from $\mathcal{P}(\mathcal{C})$, and Lemma~\ref{lem:ece}(d) with zero thresholds gives
\begin{equation}\label{eq:grown}
v_i(X)\le v_i(A_i)+v_i(g)\qquad\text{for every agent } i\,,\tag{$\star$}
\end{equation}
where $g\in\mathcal{P}(\mathcal{C})$ is the last good that $X$ received. Finally, $v_i(A_i)\ge v_i(C_i)$ for every agent $i$, by Lemma~\ref{lem:ece}(a).

\medskip

We conclude this subsection with the EF1 guarantee of Algorithm~\ref{alg:gmms}.

\begin{lemma}\label{lem:gmms-ef1}
	The allocation $\mathcal{C}$ is \textup{EF1}, and so is $\mathcal{A}$.
\end{lemma}

\begin{proof}
	By Lemma~\ref{lem:ece}(e), it suffices to show that $\mathcal{C}$ is EF1. Let $i$ and $j$ be distinct agents. Every bundle of $\mathcal{C}$ consists of one or two goods. If $C_j$ consists of one good, removing it leaves the empty bundle. Otherwise, it suffices to show that one of the two goods of $C_j$ is worth at most $v_i(C_i)$ to agent $i$.
	
	If agent $i$ is a pair holder or has price more than $3/2$, then $v_i(C_i)=v_i(D_i)\ge3/2$, by properties (1) and (3) of Theorem~\ref{thm:framework}. If the bundle $C_j$ is the pair of a pair holder, then its goods are worth at most $1$ each to agent $i$ by property~(2) of Theorem~\ref{thm:framework}. On the other hand, if $C_j$ is a pick pair, then its matched good is worth at most $3/2$ to agent $i$ by property~(1). In either case, there is a good $g\in C_j$ such that $v_i(C_i)\ge v_i(g)$.
	
	If agent $i$ is a picking agent of price $p$, let $x$ be as in Lemma~\ref{lem:pick}, so that $v_i(C_i)=p+x$. If $C_j$ is the pair of a pair holder or the pick pair of an agent whose turn is earlier than that of agent $i$, then both of its goods are worth at most $p$ to agent $i$, by Lemma~\ref{lem:pick}(a). Otherwise, $C_j$ is the pick pair of an agent whose turn is later than that of agent $i$, and its picked good is worth at most $x$ to agent $i$, by Lemma~\ref{lem:pick}(c). Again, in either case, there is a good $g\in C_j$ such that $v_i(C_i)\ge v_i(g)$.
\end{proof}

\subsection{The GMMS guarantee}\label{sec:gmms-analysis}

We fix an agent $i$ and a group $J$ containing her; we need to show that $\mu_i(|J|,A_J)\le\frac32v_i(A_i)$. By Corollary~\ref{cor:remove-small}, we may assume that every agent of $J$ other than $i$ holds at least two goods, so that her bundle is grown, the intact pair of a pair holder, or an intact pick pair. By Lemma~\ref{lem:partition}(a), it would then suffice to show that $A_J$ is worth at most $\frac32|J|\,v_i(A_i)$ to agent $i$. We consider two main cases.

If agent $i$ is a pair holder or has price more than $3/2$, every bundle of an agent of $J$ is worth at most $\frac32v_i(A_i)$ to her, 
except possibly one bundle that contains a good of $\mathcal{P}(\mathcal{D})$ worth more than $3/4$ to her. This bundle and her own are together worth at most $3v_i(A_i)$, so on average they are still worth at most $\frac32v_i(A_i)$. This case is handled in Lemma~\ref{lem:gmms-nonpicking} below.

If agent $i$ is a picking agent, the intact pick pairs formed after her turn and the grown bundles are worth at most $\frac32v_i(A_i)$ to her. However, a bundle of two goods formed no later than her turn may be worth up to twice her own bundle, so averaging alone may fail. 
To deal with this, we treat separately the goods that may be valuable to agent $i$ because they were allocated no later than her turn. Instead of deleting pairs of these goods together with agents, however, as is commonly done in previous work \citep{AmanatidisBM18,ChaudhuryKMS21,AmanatidisMN20,AmanatidisKMS26}, we give them weights.
The weights are chosen so that the total weight of $A_J$ is too small for a partition of $A_J$ into $|J|$ parts, each worth more than $\frac32v_i(A_i)$, to exist. This is done in Lemma~\ref{lem:gmms-picking} below, and Figure~\ref{fig:weights} illustrates its main argument.

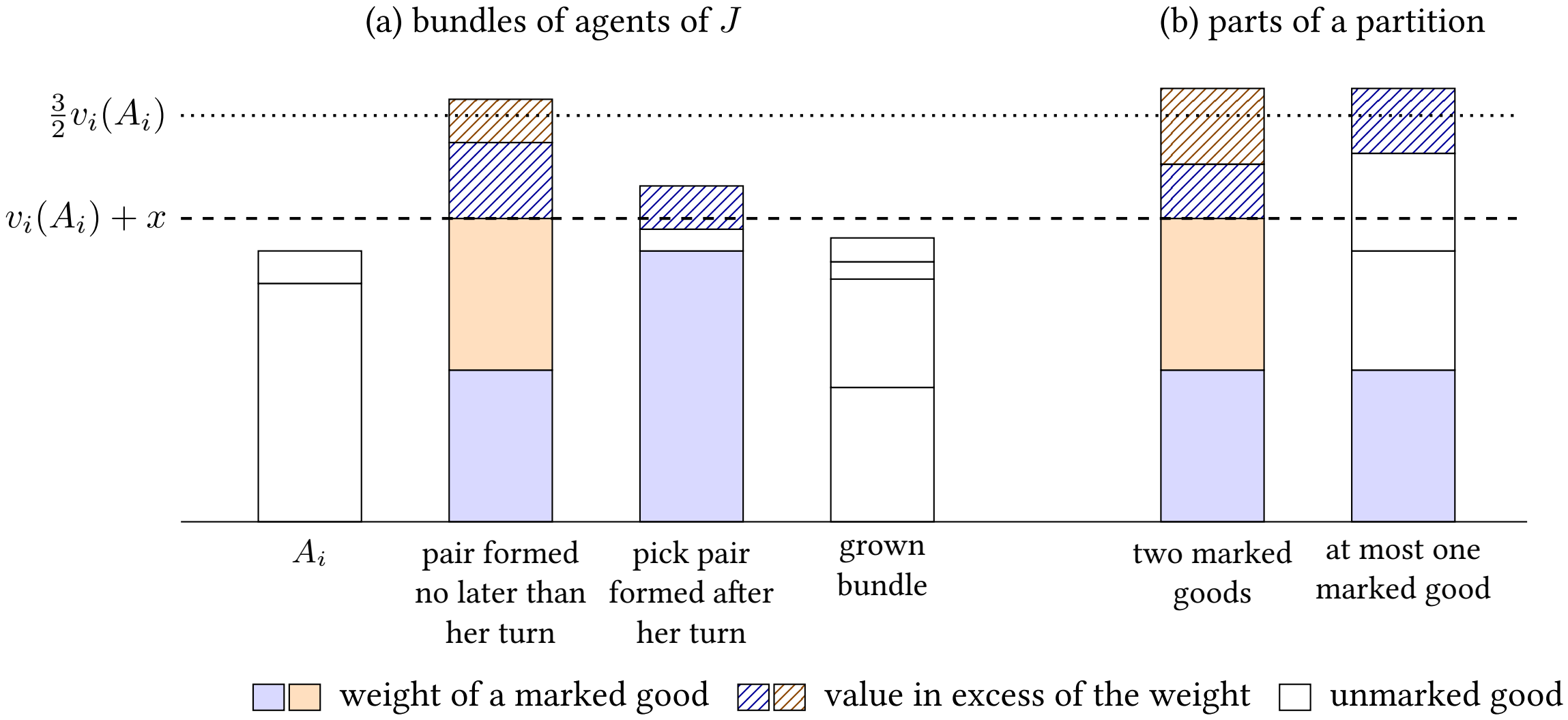
\begin{figure}[t]
\centering
\begin{tikzpicture}[font=\small,yscale=2.1,
  wt/.style={draw,fill=smallfill},
  un/.style={draw,fill=white},
  ex/.style={draw,pattern=north east lines,pattern color=blue!60!black},
  wtb/.style={draw,fill=orange!25},
  exb/.style={draw,pattern=north east lines,pattern color=orange!55!black}]
  \def\w{0.5}
  \node[anchor=west] at (0.4,2.3) {(a) bundles of agents of $J$};
  \draw[un] (-\w,0) rectangle (\w,1.1);
  \draw[un] (-\w,1.1) rectangle (\w,1.25);
  \node[below,align=center,font=\footnotesize] at (0,-0.02) {$A_i$};
  \begin{scope}[xshift=1.85cm]
    \draw[wt] (-\w,0) rectangle (\w,0.7);
    \draw[wtb] (-\w,0.7) rectangle (\w,1.4);
    \draw[ex] (-\w,1.4) rectangle (\w,1.75);
    \draw[exb] (-\w,1.75) rectangle (\w,1.95);
    \node[below,align=center,font=\footnotesize] at (0,-0.02) {pair formed\\ no later than\\ her turn};
  \end{scope}
  \begin{scope}[xshift=3.7cm]
    \draw[wt] (-\w,0) rectangle (\w,1.25);
    \draw[un] (-\w,1.25) rectangle (\w,1.35);
    \draw[ex] (-\w,1.35) rectangle (\w,1.55);
    \node[below,align=center,font=\footnotesize] at (0,-0.02) {pick pair\\ formed after\\ her turn};
  \end{scope}
  \begin{scope}[xshift=5.55cm]
    \draw[un] (-\w,0) rectangle (\w,0.62);
    \draw[un] (-\w,0.62) rectangle (\w,1.12);
    \draw[un] (-\w,1.12) rectangle (\w,1.20);
    \draw[un] (-\w,1.20) rectangle (\w,1.31);
    \node[below,align=center,font=\footnotesize] at (0,-0.02) {grown\\ bundle};
  \end{scope}
  \node[anchor=west] at (8.1,2.3) {(b) parts of a partition};
  \begin{scope}[xshift=8.75cm]
    \draw[wt] (-\w,0) rectangle (\w,0.7);
    \draw[wtb] (-\w,0.7) rectangle (\w,1.4);
    \draw[ex] (-\w,1.4) rectangle (\w,1.65);
    \draw[exb] (-\w,1.65) rectangle (\w,2.0);
    \node[below,align=center,font=\footnotesize] at (0,-0.02) {two marked\\ goods};
  \end{scope}
  \begin{scope}[xshift=10.6cm]
    \draw[wt] (-\w,0) rectangle (\w,0.7);
    \draw[un] (-\w,0.7) rectangle (\w,1.25);
    \draw[un] (-\w,1.25) rectangle (\w,1.7);
    \draw[ex] (-\w,1.7) rectangle (\w,2.0);
    \node[below,align=center,font=\footnotesize] at (0,-0.02) {at most one\\ marked good};
  \end{scope}
  \draw (-1.25,0) -- (11.8,0);
  \draw[thick,dashed] (-1.25,1.4) -- (11.7,1.4);
  \draw[thick,dotted] (-1.25,1.875) -- (11.7,1.875);
  \node[anchor=east] at (-1.25,1.4) {$v_i(A_i)+x$};
  \node[anchor=east] at (-1.25,1.875) {$\frac32v_i(A_i)$};
  \begin{scope}[yshift=-0.75cm]
    \draw[wt] (-0.55,-0.12) rectangle (-0.25,0.0); \draw[wtb] (-0.2,-0.12) rectangle (0.1,0.0); \node[anchor=west] at (0.15,-0.06) {weight of a marked good};
    \draw[ex] (4.15,-0.12) rectangle (4.45,0.0); \draw[exb] (4.5,-0.12) rectangle (4.8,0.0); \node[anchor=west] at (4.85,-0.06) {value in excess of the weight};
    \draw[un] (9.4,-0.12) rectangle (9.7,0.0); \node[anchor=west] at (9.75,-0.06) {unmarked good};
  \end{scope}
\end{tikzpicture}
\caption{The weights in the proof of Lemma~\ref{lem:gmms-picking}, for a picking agent $i$ of price $11/10$ who picked a good worth $x=3/20$ to her and holds the bundle $A_i=C_i$, worth $5/4$ to her. Every bundle in (a) and every part in (b) is drawn as a column. Unmarked goods weigh their value to agent~$i$ (white), every marked good is drawn as its weight (shaded), and the amount by which its value exceeds its weight is drawn on top of the column (hatched, in the color of the good); thus the shaded and white boxes give the weight of a column, and the whole column its value to agent~$i$. (a) Every bundle of an agent of $J$ weighs at most $v_i(A_i)+x$ (dashed line), although a bundle of two goods formed no later than her turn may be worth more than $\frac32v_i(A_i)$ (dotted line). Every marked good weighs at least half of $v_i(A_i)+x$, and its value exceeds its weight by at most the distance between the two lines. (b) Hence, in a hypothetical partition of $A_J$ into $|J|$ parts, each worth more than $\frac32v_i(A_i)$ to agent $i$, a part with two marked goods weighs at least $v_i(A_i)+x$, and a part with at most one marked good weighs strictly more. Since there are at most $2(|J|-1)$ marked goods, some part has at most one, and the parts together would weigh more than the bundles.}
\label{fig:weights}
\end{figure}

\begin{lemma}\label{lem:gmms-nonpicking}
Let $i$ be a pair holder or an agent of price more than $3/2$, and let $J\subseteq N$ with $i\in J$. Then $\mu_i(|J|,A_J)\le\frac32v_i(A_i)$.
\end{lemma}

\begin{proof}
By Corollary~\ref{cor:remove-small}, we may assume that every agent of $J$ other than $i$ holds at least two goods.
Since agent $i$ is a pair holder or has price more than $3/2$, she does not pick, and we have $v_i(A_i)\ge v_i(C_i)=v_i(D_i)\ge3/2$ by properties (1) and (3) of Theorem~\ref{thm:framework} and Lemma~\ref{lem:ece}(a).

An intact pair of a pair holder is worth at most $2\le\frac32v_i(A_i)$ to agent $i$, by property (2) of Theorem~\ref{thm:framework}. Every other bundle of an agent of $J\setminus\{i\}$ is worth at most $v_i(A_i)+v_i(g)$ for some good $g$ of $\mathcal{P}(\mathcal{D})$ in this bundle. Indeed, for an intact pick pair, let $g$ be the picked good; the bound holds since the matched good is worth at most its price to agent $i$, by property (1) of the theorem, and this price is at most $3/2\le v_i(A_i)$. For a grown bundle, let $g$ be the last good added to it; the bound directly follows by~\eqref{eq:grown}.

By properties (2) and (4) of Theorem~\ref{thm:framework}, every such good is worth at most $1$ to agent $i$, and at most one such good is worth more than $3/4\le v_i(A_i)/2$. Thus every other bundle is worth at most $\frac32v_i(A_i)$ to agent $i$, with at most one exception. Even in this case, the exceptional bundle and her own are together worth at most $2v_i(A_i)+1\le3v_i(A_i)$. Hence $v_i(A_J)\le\frac32|J|v_i(A_i)$, and the statement follows from Lemma~\ref{lem:partition}(a).
\end{proof}

\begin{lemma}\label{lem:gmms-picking}
Let $i$ be a picking agent, and let $J\subseteq N$ with $i\in J$. Then $\mu_i(|J|,A_J)\le\frac32v_i(A_i)$.
\end{lemma}

\begin{proof}
By Corollary~\ref{cor:remove-small}, we may assume that every agent of $J$ other than $i$ holds at least two goods.
Let $p$ and $x$ be as in Lemma~\ref{lem:pick}. By Lemmata~\ref{lem:pick} and~\ref{lem:ece}(a), $v_i(A_i)\ge p+x\ge1+x\ge2x$, since $x\le1$; hence $v_i(A_i)+x\le\frac32v_i(A_i)$.

We give each good of $A_J$ \textit{weight} equal to its value to agent $i$, except for the following goods, which we call \emph{marked}; no good of $A_i$ is marked, irrespective of how this bundle was formed.
\begin{itemize}
\item In every bundle of an agent of $J\setminus\{i\}$ that is the intact pair of a pair holder or an intact pick pair formed no later than the turn of agent $i$ (this includes the pick pair of agent $i$, which another agent may hold after cycle eliminations), we give each of the two goods weight $(v_i(A_i)+x)/2$.
\item In every bundle of an agent of $J\setminus\{i\}$ that is an intact pick pair formed after the turn of agent $i$, we give the matched good weight $v_i(A_i)$.
\end{itemize}
Every bundle of the agents of $J$ has weight at most $v_i(A_i)+x$. Indeed, this is immediate for $A_i$ and for a bundle with two marked goods. In an intact pick pair formed after the turn of agent $i$, the matched good weighs $v_i(A_i)$ and the picked good is worth at most $x$ to her, by Lemma~\ref{lem:pick}(c). A grown bundle contains no marked good, and the last good it received belongs to $\mathcal{P}(\mathcal{C})$ and is worth at most $x$ to her, by Lemma~\ref{lem:pick}(c), so its weight is at most $v_i(A_i)+x$, by~\eqref{eq:grown}. By our assumption on $J$, these cases cover every bundle of the agents of $J$.

On the other hand, every marked good has weight at least $(v_i(A_i)+x)/2$, since $x\le v_i(A_i)$, and its value exceeds its weight by at most $\frac32v_i(A_i)-(v_i(A_i)+x)=\frac12v_i(A_i)-x$. To see the latter, by Lemma~\ref{lem:pick}(a) and (b), it suffices to observe that, for the marked goods of the first and of the second bullet above, respectively,
\[
 p-\frac{v_i(A_i)+x}2\le\frac{v_i(A_i)}2-x
 \qquad\text{and}\qquad
 \frac32-v_i(A_i)\le\frac{v_i(A_i)}2-x\,,
\]
both of which follow from $v_i(A_i)\ge p+x$ and $p\ge1$.

Suppose, for a contradiction, that $\mu_i(|J|,A_J)>\frac32v_i(A_i)$, i.e., that $A_J$ admits a partition into $|J|$ parts, each worth more than $\frac32v_i(A_i)$ to agent $i$.
A part with at least two marked goods has weight at least $v_i(A_i)+x$. A part with at most one marked good has weight strictly more than $\frac32v_i(A_i)-(\frac32v_i(A_i)-(v_i(A_i)+x))=v_i(A_i)+x$. Since there are at most $2(|J|-1)$ marked goods, at least one part is of the latter kind. Thus the weight of $A_J$ is strictly more than $|J|(v_i(A_i)+x)$, which contradicts the bound on the weight of every bundle of the agents of $J$.
We conclude that $\mu_i(|J|,A_J)\le\frac32v_i(A_i)$.
\end{proof}

\subsection{Putting the proof of Theorem~\ref{thm:gmms} together}\label{sec:gmms-proof}

\begin{proof}[Proof of Theorem~\ref{thm:gmms}]
By Lemma~\ref{lem:reduction}, it suffices to show that every instance that admits a positive matching has a complete allocation that is $2/3$-GMMS and EF1, and that such an allocation can be computed in strongly polynomial time when all values are rational. 

Consider an instance that admits a positive matching.
Then Theorem~\ref{thm:framework} applies, and we use it with $c=3/2$. Let $\mathcal{A}$ be the allocation returned by Algorithm~\ref{alg:gmms} (note that, given $\mathcal{C}$, Algorithm~\ref{alg:ece} terminates with a complete allocation, by Lemma~\ref{lem:ece}). Every agent is a pair holder, an agent of price more than $3/2$, or a picking agent. Hence, by Lemmata~\ref{lem:gmms-nonpicking} and~\ref{lem:gmms-picking}, $v_i(A_i)\ge\frac23\mu_i(|J|,A_J)$ for every $J\subseteq N$ and every $i\in J$, with respect to the rescaled valuation functions. Since rescaling does not affect the fairness notions, $\mathcal{A}$ is $2/3$-GMMS. By Lemma~\ref{lem:gmms-ef1}, $\mathcal{A}$ is also EF1.

It remains to bound the running time when all values are rational. By Theorem~\ref{thm:framework} and Section~\ref{sec:market-time}, the first line of Algorithm~\ref{alg:gmms} takes strongly polynomial time, and it produces prices whose bit lengths are polynomial in the input size. Apart from the order of the turns, which is determined by the prices, the choices of the picking phase and of Algorithm~\ref{alg:ece} with zero thresholds depend only on comparisons between values of a single agent, so they can be the same for the rescaled and the original valuation functions, and we may run them with the original values.

Sorting the picking agents by price and the picking phase take $O(n\log n+nm)$ comparisons. By Lemma~\ref{lem:ece}, Algorithm~\ref{alg:ece} performs at most $m$ insertions and at most $m\,n(n-1)/2$ cycle eliminations. In each iteration, the graph is computed with $O(n^2m)$ additions and comparisons of input values, and a directed cycle or a source is found in $O(n^2)$ time by depth-first search. Thus the number of operations is polynomial in $n$ and $m$, and all numbers involved are prices or sums of at most $m$ input values.
\end{proof}

\section{A \texorpdfstring{$4/5$}{4/5}-PMMS allocation}\label{sec:pmms}

In this section, we prove our second main result.

\begin{theorem}\label{thm:pmms}
Every instance with nonnegative additive valuation functions admits a complete $4/5$-\textup{PMMS} allocation. If all values are rational, such an allocation can be computed in strongly polynomial time.
\end{theorem}

By Lemma~\ref{lem:reduction}, it suffices to prove Theorem~\ref{thm:pmms} for instances that admit a positive matching. Until the proof of the theorem at the end of this section, we only consider such instances.

We verify the $4/5$-PMMS condition one pair of bundles at a time. For an agent $i$ and disjoint sets of goods $B$ and $S$, we say that the \emph{comparison} of agent $i$ between $B$ and $S$ \emph{holds} if $\mu_i(2,B\cup S)\le\frac54v_i(B)$, and that it \emph{fails} otherwise; thus it fails exactly when $B\cup S$ can be partitioned into two parts, each worth more than $\frac54v_i(B)$ to agent $i$. For an allocation $\mathcal{A}$, the comparison of agent $i$ with agent $j$ is her comparison between $A_i$ and $A_j$, so $\mathcal{A}$ is $4/5$-PMMS exactly when all these comparisons hold. Three facts from Section~\ref{sec:prelims} establish a comparison without inspecting partitions. By Lemma~\ref{lem:partition}(a) with $k=2$ and $\beta=\frac54v_i(B)$, the comparison of agent $i$ between $B$ and $S$ holds if $v_i(S)\le\frac32v_i(B)$, since then $v_i(B\cup S)\le\frac52v_i(B)$; this is an instance of averaging. By Corollary~\ref{cor:remove-small}, the comparison of an agent with an agent whose bundle contains at most one good always holds. Finally, if the comparison of agent $i$ between $B$ and $S$ holds, then so does her comparison between $B\cup Z$ and $S$, for every set $Z$ disjoint from $B\cup S$, since, by Lemma~\ref{lem:partition}(c),
\[
\mu_i(2,B\cup Z\cup S)\le\mu_i(2,B\cup S)+v_i(Z)\le\tfrac54v_i(B)+v_i(Z)\le\tfrac54v_i(B\cup Z)\,.
\]

\subsection{The algorithm}\label{sec:pmms-algorithm}

The algorithm follows the template of Section~\ref{sec:framework-template}: it applies Theorem~\ref{thm:framework} with $c=9/5$, lets the agents of small price and the pair holders pick goods of $\mathcal{P}(\mathcal{D})$ in an order determined by prices, and allocates the remaining goods with Algorithm~\ref{alg:ece}. Since a comparison involves only two bundles, we can afford a much finer picking sequence than in Section~\ref{sec:gmms}. Consider an agent $i$ of price $p$ who picks a good worth $x$ to her. Every good picked after her turn, and every good that remains for the completion, is worth at most $x$ to her. A bundle of two goods, each worth at most $5p/4$ to her, cannot make her comparison fail, even if we ignore the good she picked: in every partition of these two goods and her matched good, some part contains at most one good and is worth at most $5p/4$ to her. Neither can a bundle that consists of one good worth up to $5p/3$ and one good worth at most $x$. If the first good shares a part with another good, the other part contains at most two of the three remaining goods and is worth at most $p+x$. If the first good forms a part on its own, the other part consists of her two goods and a good worth at most $x$, and it is worth more than $\frac54(p+x)$ only if $x>p/3$, in which case the single good is worth less than $\frac54(p+x)$. 
The picking phase is designed so that every agent meets essentially only such bundles.

Agents of price in $(27/25,9/5]$ pick one good each, in rounds 1, 3 and 5, in nondecreasing order of price; since $\frac53\cdot\frac{27}{25}=\frac95$, every agent of these rounds who picks after an agent of price $p$ has price less than $5p/3$. Agents of price at most $27/25$ need two goods. For instance, an agent of price $1$ who picked a single good worth $2/5$ to her would fail her comparison with an agent of price $9/5$, if she valued the matched good of that agent at $9/5$ and the good that agent picked after her at $2/5$: the matched good of the other agent on its own and the three other goods are both worth $9/5>\frac54\cdot\frac75$ to her. These agents pick twice, in rounds 2 and 4, and round 4 is the exact reverse of round 2, so that, of two agents of round 2, the one who picks first in round 2 picks last in round 4. Agents of price in $(27/25,5/4]$ pick in round 1, before the agents of round 2: if they picked in round 3, the matched good and the first picked good of an agent of round 2 could be worth up to $\frac{27}{25}+1=\frac{52}{25}$ to them together, which is more than $5/3$ times their price if this price is less than $156/125$.
On the other hand, an agent of round 2 may value the matched good of an agent of round 1 at its price, which is why round 1 ends at $5/4$ (see Proposition~\ref{prop:pmms-tight}).
The agents of round 3 pick between the two turns of the agents of round 2, and since
\[
  \frac{27}{25}+1=\frac{52}{25}<\frac{25}{12}=\frac53\cdot\frac54\,,
\]
the matched good and the first picked good of an agent of round 2 are together worth to them less than $5/3$ times their price. The same inequality explains why agents of price more than $5/3$ can wait until after round 4: they value any two goods of the bundle of an agent of round 2 at most $5/4$ times their price. Agents of price in $(9/5,2]$ and pair holders pick in a final round, and agents of price more than $2$ go directly to the completion, since every remaining good is worth at most half of their matched good to them.

The order of the picks does not settle all comparisons of the agents of round 1 with the agents of the final round. Consider an agent of round 1 who holds her matched good and a picked good, worth $p$ and $x$ to her, respectively. If an agent of the final round picks a good $h$, the former may be able to put the latter's matched good, if she has one, in one part and the other three goods in the other, making both parts worth more than $\frac54(p+x)$ to her. For this to happen, she must value $h$ more than $\frac14(p+x)$.   
Since the matched good of the agent of the final round is worth at most $2$ to her, and $x$ is at least her value for $h$, this requires $\frac54(p+x)<2$ and $x>p/3$, so $p<6/5$ and $x<3/5$. By Lemma~\ref{lem:pmms-first}, the same conclusions hold if the agent of the final round is a pair holder.

This suggests checking, before the final round, whether such a good $h$ is still available. If so, we let the agent of round 1 \emph{retain} $h$, i.e., keep it together with her matched good in place of her pick, and start a new pass of rounds 1--5, so that the good she picked is offered again to the agents who pick after her (Example~\ref{ex:pmms}). We may have to do this once more for the same agent, since a good still available after round 5 may be worth more than a quarter of her new bundle; after the second retention, her bundle is worth more than $9/5$ to her (Lemma~\ref{lem:pmms-retaining}), and averaging settles her comparisons with the agents of the final round.

\begin{algorithm}[t]
\caption{A $4/5$-PMMS allocation}\label{alg:pmms}
\begin{algorithmic}[1]
\Require an instance that admits a positive matching
\State Apply Theorem~\ref{thm:framework} with $c=9/5$ (Algorithm~\ref{alg:market}), rescale the valuation functions, and let $\mathcal{D}$ be as in the theorem
\State Add $4n$ dummy goods to $M$; no agent holds retained goods
\State $\mathit{done}\gets\textbf{false}$
\While{\textbf{not} $\mathit{done}$} \Comment{one pass of rounds 1--5}
  \State $C_i\gets D_i$ together with her retained goods, for every agent $i$
  \For{every turn of rounds 1--5, in order}
    \State Let $i$ be the agent of the turn and $g$ her favorite available good
    \If{$i$ holds retained goods and $v_i(g)$ is at most her record}
      \State Skip the turn
    \Else
      \State Release any retained goods of $i$, erase her record if defined, remove these goods from $C_i$ and set them aside until the end of the pass
      \State $C_i\gets C_i\cup\{g\}$
    \EndIf
  \EndFor
  \If{no goods were released in this pass}
    \State Let $I$ consist of all agents of round 1 who either hold exactly one retained good or have price at most $6/5$ and picked a good worth at most $3/5$ to them in this pass
    \If{there are $i\in I$ and an available good $h$ with $v_i(h)>\frac14v_i(C_i)$}
      \State Choose one such pair $(i,h)$
      \If{$i$ holds no retained good}
        \State Set the record of $i$ to her value for the good she picked in this pass
      \EndIf
      \State Agent $i$ retains $h$, which joins $C_i$ at the start of the next pass
    \Else
      \State $\mathit{done}\gets\textbf{true}$
    \EndIf
  \EndIf
\EndWhile
\For{every agent $j$ of the final round, in order}
  \State $C_j\gets C_j\cup\{g\}$, where $g$ is the favorite good of $j$ in $\mathcal{P}(\mathcal{C})$
\EndFor
\State Delete the dummy goods from $M$ and from $\mathcal{C}$, and let $q_i=\max(\{0\}\cup\{v_i(g):g\in\mathcal{P}(\mathcal{C})\})$ for every agent $i$
\State \Return the allocation computed by Algorithm~\ref{alg:ece} with input $\mathcal{C}$ and $\tau_i=\frac32v_i(C_i)-q_i$
\end{algorithmic}
\end{algorithm}

We now describe the algorithm in detail. Algorithm~\ref{alg:pmms} applies Theorem~\ref{thm:framework} with $c=9/5$, rescales the valuation functions, and lets $\mathcal{D}$ be as in the theorem; recall that every price is at least $1$. The agents of price at most $2$ and the pair holders pick goods in the following rounds.
\begin{center}
\small
\begin{tabular}{lll}
\toprule
Round & Agents & Order\\
\midrule
1 & price in $(27/25,5/4]$ & nondecreasing price\\
2 & price in $[1,27/25]$ & nondecreasing price\\
3 & price in $(5/4,5/3]$ & nondecreasing price\\
4 & the agents of round 2 & exact reverse of round 2\\
5 & price in $(5/3,9/5]$ & nondecreasing price\\
final & price in $(9/5,2]$, then the pair holders & nondecreasing price, then a fixed order\\
\bottomrule
\end{tabular}
\end{center}
In each of rounds 1, 2, 3 and 5, ties between agents of equal price are broken by a fixed order of the agents, and round 4 consists of the agents of round 2 in the exact reverse of their order in round 2, ties included. In the final round, any fixed order would do; the table fixes one. An agent of round 1, 3 or 5 has one turn, an agent of round 2 has two turns, one in round 2 and one in round 4, an agent of the final round has one turn, and an agent of price more than $2$ has none; we call the agents of price at most $9/5$ the agents of rounds 1--5. Since the price intervals of rounds 1, 3 and 5 are consecutive, the agents of these rounds take their turns in nondecreasing order of price, and their prices lie in $(27/25,9/5]$. At each turn that she does not skip, the agent picks her favorite available good (Section~\ref{sec:framework-template}), with ties broken by a fixed order of all goods. Figure~\ref{fig:rounds} shows these rounds on an axis of prices.

To avoid special cases when few goods are available, we add $4n$ \emph{dummy goods} to $M$, each worth $0$ to every agent ($m$ still denotes the number of goods of the instance); since they are unallocated, they belong to $\mathcal{P}(\mathcal{D})$, and properties (2) and (4) of Theorem~\ref{thm:framework} remain true. Adding goods of value $0$ to a set, or deleting them from it, changes no value and, by Lemma~\ref{lem:partition}(c) and since values are nonnegative, no maximin share; the dummy goods are deleted from $M$ and from the allocation at the end of the picking phase.

We call one execution of the turns of rounds 1--5 a \emph{pass}. At the start of a pass, all picks of the preceding pass are undone: every agent $i$ holds the bundle $C_i$ that consists of her bundle of $\mathcal{D}$ together with the goods that she has retained and not released; initially, no agent holds retained goods. During a pass, the \emph{available goods} are the goods of $\mathcal{P}(\mathcal{C})$ that are not set aside; goods are set aside only when they are released, as described next.

In a pass, an agent of round 1 who holds retained goods \emph{skips} her turn if her favorite available good is worth at most her record to her. Otherwise, she \emph{resumes} her turn: she \emph{releases} her retained goods, which are no longer retained, and picks her favorite available good. Released goods are removed from her bundle and set aside until the end of the pass, so they are not available for the rest of the pass. If a pass releases goods, we start a new pass, in which these goods are available again.

Suppose now that no good was released during the pass; then no good is set aside, and the available goods after round 5 are the goods of $\mathcal{P}(\mathcal{C})$. We check whether some agent $i$ of round 1 and some available good $h$ satisfy one of the following two conditions, where $p$ is the price of agent $i$.
\begin{enumerate}[label=(\roman*)]
\item Agent $i$ picked a good worth $x$ to her in this pass, $p\le6/5$, $x\le3/5$, and $v_i(h)>\frac14(p+x)$.
\item Agent $i$ holds exactly one retained good, worth $y$ to her, and $v_i(h)>\frac14(p+y)$.
\end{enumerate}
If so, we choose one such pair $(i,h)$, let agent $i$ retain $h$ and start a new pass. In case (i), we set the \emph{record} of agent $i$ to $x$, and in case (ii) her record does not change. Thus the record of an agent who holds retained goods is her value for the good that she picked in the pass after which she retained a good while holding none, and she skips her turn as long as no good available at her turn is worth more to her. Notice that we check (ii) for \emph{every} available good, including goods that would remain unallocated even after the final round.

If neither condition holds for any $i$ and $h$, we execute the final round once, in which every agent of this round picks her favorite good of $\mathcal{P}(\mathcal{C})$ (no good is set aside, since the pass released no goods), and delete the dummy goods. Let $\mathcal{C}$ be the resulting allocation and $q_i$ the largest value of agent $i$ for a remaining good, or $0$ if no good remains. We complete $\mathcal{C}$ with Algorithm~\ref{alg:ece} and receiving thresholds $\tau_i=\frac32v_i(C_i)-q_i$. We show in Section~\ref{sec:pmms-proof} that these thresholds are nonnegative.

Any fixed orders for the agents of equal price and for the goods of equal value will do, and so will any choice among the pairs $(i,h)$ satisfying (i) or (ii). Only an agent of round 1 can retain goods, at most two at a time, and the goods set aside during a pass were retained by the agent who released them. Hence at most $2n$ goods are retained or set aside at any time. Since a pass and the final round together have at most $2n$ turns and $\mathcal{P}(\mathcal{D})$ contains at least $4n$ goods, at least $4n-2n-(2n-1)=1$ good is available at every turn.

We call the pass after which we proceed to the final round the \emph{last pass}; it exists by Lemma~\ref{lem:pmms-termination}, and it releases no goods. Hence, in the last pass, an agent of round 1 who holds retained goods skips her turn, and an agent of round 1 who holds no retained goods picks at her turn.
Thus, after the final round and before we delete the dummy goods, the bundle of every agent has one of the following forms:
\begin{itemize}
\item an agent of round 1, 3 or 5 who picks at her turn holds her matched good and the good she picked;
\item an agent of round 1 who skips her turn holds her matched good and one or two retained goods;
\item an agent of round 2 holds her matched good and the goods she picked in rounds 2 and 4;
\item an agent of the final round holds her matched good or her pair, and the good she picked;
\item an agent of price more than $2$ holds her matched good.
\end{itemize}

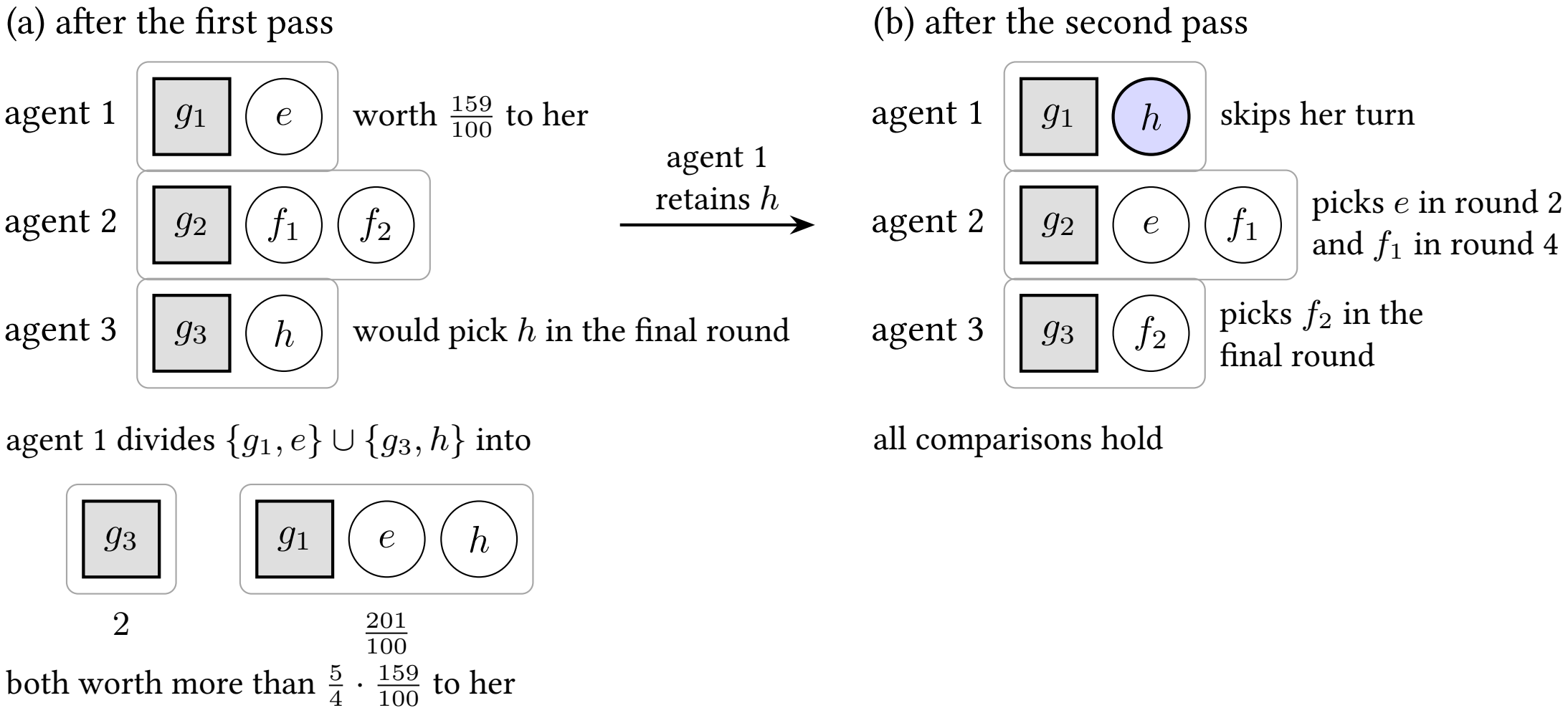
\begin{figure}[t]
\centering
\begin{tikzpicture}[font=\small,
  ret/.style={good,fill=smallfill,thick}]
  \node[anchor=west] at (-0.2,0.85) {(a) after the first pass};
  \node[anchor=east] at (1.1,0) {agent 1};
  \node[matched] (a1) at (1.65,0) {$g_1$}; \node[good] (a2) at (2.5,0) {$e$};
  \node[bundle,fit=(a1)(a2)] {};
  \node[anchor=west,font=\footnotesize] at (3.0,0) {worth $\frac{159}{100}$ to her};
  \node[anchor=east] at (1.1,-1.0) {agent 2};
  \node[matched] (b1) at (1.65,-1.0) {$g_2$}; \node[good] (b2) at (2.5,-1.0) {$f_1$}; \node[good] (b3) at (3.35,-1.0) {$f_2$};
  \node[bundle,fit=(b1)(b3)] {};
  \node[anchor=east] at (1.1,-2.0) {agent 3};
  \node[matched] (c1) at (1.65,-2.0) {$g_3$}; \node[good] (c2) at (2.5,-2.0) {$h$};
  \node[bundle,fit=(c1)(c2)] {};
  \node[anchor=west,font=\footnotesize] at (3.0,-2.0) {would pick $h$ in the final round};
  \node[anchor=west,font=\footnotesize] at (-0.2,-3.0) {agent 1 divides $\{g_1,e\}\cup\{g_3,h\}$ into};
  \node[matched] (d1) at (1.0,-3.9) {$g_3$};
  \node[bundle,fit=(d1)] (D1) {};
  \node[matched] (d2) at (2.6,-3.9) {$g_1$}; \node[good] (d3) at (3.45,-3.9) {$e$}; \node[good] (d4) at (4.3,-3.9) {$h$};
  \node[bundle,fit=(d2)(d4)] (D2) {};
  \node[below=1pt of D1.south,font=\footnotesize] {$2$};
  \node[below=1pt of D2.south,font=\footnotesize] {$\frac{201}{100}$};
  \node[anchor=west,font=\footnotesize] at (-0.2,-5.25) {both worth more than $\frac54\cdot\frac{159}{100}$ to her};
  \draw[-{Stealth},thick] (5.6,-1.0) -- (7.4,-1.0) node[midway,above,font=\footnotesize,align=center] {agent~1\\ retains $h$};
  \begin{scope}[xshift=8.0cm]
    \node[anchor=west] at (-0.2,0.85) {(b) after the second pass};
    \node[anchor=east] at (1.1,0) {agent 1};
    \node[matched] (a1) at (1.65,0) {$g_1$}; \node[ret] (a2) at (2.5,0) {$h$};
    \node[bundle,fit=(a1)(a2)] {};
    \node[anchor=west,font=\footnotesize,align=left] at (3.0,0) {skips her turn};
    \node[anchor=east] at (1.1,-1.0) {agent 2};
    \node[matched] (b1) at (1.65,-1.0) {$g_2$}; \node[good] (b2) at (2.5,-1.0) {$e$}; \node[good] (b3) at (3.35,-1.0) {$f_1$};
    \node[bundle,fit=(b1)(b3)] {};
    \node[anchor=west,font=\footnotesize,align=left] at (3.85,-1.0) {picks $e$ in round~2\\ and $f_1$ in round~4};
    \node[anchor=east] at (1.1,-2.0) {agent 3};
    \node[matched] (c1) at (1.65,-2.0) {$g_3$}; \node[good] (c2) at (2.5,-2.0) {$f_2$};
    \node[bundle,fit=(c1)(c2)] {};
    \node[anchor=west,font=\footnotesize,align=left] at (3.0,-2.0) {picks $f_2$ in the\\ final round};
    \node[anchor=west,font=\footnotesize] at (-0.2,-3.0) {all comparisons hold};
  \end{scope}
\end{tikzpicture}
\caption{Example~\ref{ex:pmms}. Squares are matched goods and circles are goods of the pool. (a) After the first pass, agent~1 holds $\{g_1,e\}$. If the final round followed, agent~3 would pick $h$, and agent~1 could divide her goods and those of agent~3 into $\{g_3\}$ and $\{g_1,e,h\}$, both worth more to her than $\frac54$ times her bundle. Since $h$ is still available after round~5 and condition~(i) holds, agent~1 retains $h$ (shaded) instead, and a new pass starts, in which $e$ is available again. (b) In the second pass, agent~1 skips her turn, and agent~2 picks $e$; all comparisons hold. In the proofs of Lemmata~\ref{lem:pmms-one}(b), \ref{lem:pmms-two}(a) and~\ref{lem:pmms-first}, the only partition that could make a comparison fail is of the kind shown in (a), with the matched good of the other agent as a part on its own.}
\label{fig:retention}
\end{figure}

\begin{example}\label{ex:pmms}
Consider three agents and seven goods $g_1,g_2,g_3,e,f_1,f_2,h$, where, after the first phase, agent $k$ holds the matched good $g_k$ for $k=1,2,3$, with prices $23/20$, $1$ and $2$, respectively, there are no pair holders, and the goods of $\mathcal{P}(\mathcal{D})$ other than the dummy goods are $e,f_1,f_2,h$. The rescaled values are as follows.
\begin{center}
\begin{tabular}{lccccccc}
\toprule
& $g_1$ & $g_2$ & $g_3$ & $e$ & $f_1$ & $f_2$ & $h$\\
\midrule
Agent 1 & $23/20$ & \grayzero & $2$ & $11/25$ & $1/10$ & $1/10$ & $21/50$\\
Agent 2 & $23/20$ & $1$ & \grayzero & $99/100$ & $1/4$ & $1/4$ & $1/4$\\
Agent 3 & \grayzero & \grayzero & $2$ & $3/10$ & \grayzero & \grayzero & $1/2$\\
\bottomrule
\end{tabular}
\end{center}
Properties (1)--(4) of Theorem~\ref{thm:framework} hold with $c=9/5$; in fact, these are the prices and the rescaled values that Algorithm~\ref{alg:market} computes on the instance obtained by multiplying all values by $100$. Agent~1 is an agent of round 1, agent~2 an agent of round 2, and agent~3 an agent of the final round. We assume that the fixed order of the goods lists $f_1$, $f_2$ and $h$ in this order, and the dummy goods after all other goods.

In the first pass, agent~1 picks $e$, and agent~2, who values $f_1$, $f_2$ and $h$ at $1/4$ each, picks $f_1$ in round 2 and $f_2$ in round 4. The good $h$ is still available, and if we were to proceed to the final round, agent~3 would pick $h$, and the comparison of agent~1 with agent~3 would fail: agent~1 values $\{g_1,e\}$ at $159/100$, whereas the parts $\{g_3\}$ and $\{g_1,e,h\}$ are worth $2$ and $201/100$ to her, both more than $\frac54\cdot\frac{159}{100}=\frac{159}{80}$. Condition (i) applies, since $21/50>159/400$, so agent~1 retains $h$, with record $11/25$. In the second pass, her favorite available good $e$ is worth exactly her record to her, so she skips her turn;
agent~2 picks $e$ in round 2 and $f_1$ in round 4. The only available good of positive value to agent~1 is $f_2$, worth $1/10$ to her; since $1/10<\frac14(23/20+21/50)$, condition (ii) does not apply, and in the final round agent~3 picks $f_2$, which, like every available good, is worth $0$ to her but precedes the dummy goods in the fixed order.
All comparisons for the bundles $\{g_1,h\}$, $\{g_2,e,f_1\}$ and $\{g_3,f_2\}$ hold, and no good of $\mathcal{P}(\mathcal{D})$ other than the dummy goods remains for the completion. Figure~\ref{fig:retention} shows the bundles after both passes.

The second pass is needed here. Exchanging $e$ and $h$ between agents~1 and~3 does not change the union of their bundles and only lowers the value of agent~1 for her bundle, so her comparison with agent~3 still fails.
If agent~1 held both $e$ and $h$, then the comparison of agent~2 with agent~1 would fail: agent~2 values her bundle $\{g_2,f_1,f_2\}$ at $3/2$, and the parts $\{g_2,e\}$ and $\{g_1,f_1,f_2,h\}$ are worth $199/100$ and $19/10$ to her, both more than $\frac54\cdot\frac32=\frac{15}8$. If $e$ were left for the completion, agent~2 would value a remaining good at $99/100$, more than half of her bundle, which the completion bounds of Section~\ref{sec:pmms-proof} do not allow. Thus $e$ must be offered again to agent~2, who picks after agent~1.
\end{example}

The order of the picks gives the following bounds, as in Lemma~\ref{lem:pick}.

\begin{lemma}\label{lem:pmms-order}
Consider the last pass of Algorithm~\ref{alg:pmms} and the final round.
\begin{enumerate}[label=(\alph*)]
\item If an agent picks a good at some turn, then every good picked at a later turn of the pass or of the final round, and every good that remains after the final round, is worth to her at most as much as the good she picked at that turn.
\item If an agent skips her turn, then every good that is available at her turn, every good picked at a later turn of the pass or of the final round, and every good that remains after the final round, is worth to her at most her record.
\end{enumerate}
\end{lemma}

\begin{proof}
During the pass and the final round, a good stops being available when it is picked, and no good becomes available, since the pass releases no goods; moreover, no good is retained after the last pass.
Hence every good picked at a later turn, and every good that remains after the final round, is available at every earlier turn. For (a), the agent picked a good that she values most among the goods available at her turn. For (b), her favorite available good at her turn is worth at most her record to her, since she skipped her turn, and therefore so is every good available at her turn.
\end{proof}

\subsection{Values across passes}\label{sec:pmms-passes}

Lemma~\ref{lem:pmms-order} bounds the values of an agent only for goods that are still available after her turn in the last pass, and not for the goods that other agents retain. A good retained after an earlier pass, however, was available at every turn of that pass, so every agent of rounds 1--5 valued it at most as much as the good she picked then, or at most her record if she skipped her turn. We carry this bound over to the last pass by showing that these values never decrease from one pass to the next: apart from the good retained after a pass, every good available at a turn of the pass is also available at this turn in the next pass, since an agent picks a different good, or resumes her turn, only for a good that was not available at her turn in the previous pass.

\begin{lemma}\label{lem:pmms-passes}
At every turn of rounds 1--5, the value of the agent for the good she picks, or her record if she skips her turn, never decreases from one pass to the next, and it increases strictly whenever she resumes her turn.
\end{lemma}

\begin{proof}
Consider two consecutive passes, the old one and the new one. If a good $h$ was retained after the old pass, delete it from the sets of available goods at all turns of the old pass; this changes no decision, since $h$ was still available after round 5, so nobody picked it, and deleting it cannot make an agent who skipped her turn resume it.

With this convention, we show by induction over the turns that every good available right before a turn in the old pass is also available right before this turn in the new pass. This is true at the first turn, since the only other change is that goods released in the old pass become available. Suppose that it holds at a turn of agent $i$.

If agent $i$ picks in both passes, her old pick is available in the new pass, so she picks a good worth at least as much to her. Moreover, since we break ties in the same way, she either picks the same good or a good that was unavailable at this turn in the old pass; in either case, the inclusion is preserved.

If agent $i$ skips her turn in the new pass, she takes no good, so again the inclusion is preserved. If she skipped in the old pass as well, her record is unchanged, even if she retained a second good. Otherwise, she picked in the old pass and held no retained goods then: if she had held some, she would have released them when resuming her turn, no good would have been retained after the old pass, and she would hold no retained goods in the new pass, so she could not skip her turn.
Hence she retained her first good after the old pass, so her record equals her value for her old pick. The same argument shows that if she picks in both passes and resumes her turn in the new pass, then her record equals her value for her old pick, so her value increases strictly.

Finally, if agent $i$ skipped in the old pass and picks in the new one, she still holds her retained goods at the start of the new pass, so she resumes her turn and picks a good worth strictly more than her record to her. No such good was available at this turn in the old pass, so the inclusion is preserved also in this case.
\end{proof}

\begin{lemma}\label{lem:pmms-retained}
Consider a pass of Algorithm~\ref{alg:pmms}, and let $h$ be a retained good that an agent $i$ holds at the start of this pass.
Then every agent $k\neq i$ of rounds 1--5 values $h$ at most as much as the good she picks at each turn at which she picks in this pass, and at most her record if she skips her turn in this pass.
\end{lemma}

\begin{proof}
Consider the pass after which $h$ was last retained by agent $i$. Since $h$ was still available after round 5, it was available at every turn of that pass, so at each turn of agent $k$ it was worth to her at most as much as the good she picked or, if she skipped her turn, at most her record. The claim follows from Lemma~\ref{lem:pmms-passes}.
\end{proof}

\begin{lemma}\label{lem:pmms-termination}
Algorithm~\ref{alg:pmms} executes at most $3n(m+1)+1$ passes before it calls Algorithm~\ref{alg:ece}.
\end{lemma}

\begin{proof}
An agent who retains a good while holding none sets her record to her value for her pick, and until she releases her retained goods, she may retain at most one more, with the same record. When she releases them, she picks a good worth strictly more than her record to her, so, by Lemma~\ref{lem:pmms-passes}, the next time she sets a record, it is strictly larger. Since a record is her value for one of the $m$ goods or $0$, she sets at most $m+1$ records, each of which accounts for at most two retentions and one release. 
Hence the agents together make at most $2n(m+1)$ retentions and at most $n(m+1)$ releases, and since every pass except the last either releases goods or is followed by a retention, there are at most $3n(m+1)+1$ passes.
\end{proof}

\subsection{Partition tests}\label{sec:pmms-tests}

When averaging does not apply, we verify a comparison by an explicit look at the partitions of the union of two bundles. The following two lemmata collect the cases that we need. They concern an agent whose bundle consists of a good worth $p\ge1$ to her and one or two further goods worth at most $p$; in the applications, $p$ is the price of the agent and the further goods are the goods she picked or, in Lemma~\ref{lem:pmms-retaining}, her first retained good.

\begin{lemma}\label{lem:pmms-one}
Let $i$ be an agent, let $B$ be a set of two goods, worth $p$ and $x$ to agent $i$, where $p\ge1$ and $x\le1$, and let $S$ be a set of goods disjoint from $B$. The comparison of agent $i$ between $B$ and $S$ holds in each of the following cases.
\begin{enumerate}[label=(\alph*)]
\item $S$ consists of two goods, each worth at most $5p/4$ to agent $i$.
\item $S$ consists of two goods, one worth at most $5p/3$ and the other worth at most $x$ to agent $i$.
\item $S$ consists of three goods; two of them are worth at most $p$ each and at most $5p/3$ together to agent $i$, and the third is worth at most $x$ to her.
\item $S$ consists of one good worth at most $8p/7$ and one or two further goods worth at most $x$ each to agent $i$.
\end{enumerate}
\end{lemma}

\begin{proof}
Let $g$ be the good of $B$ worth $p$ to agent $i$, and $g'$ the other one. Note that $x\le1\le p$.

For (a), it suffices, by Lemma~\ref{lem:partition}(c) (see the beginning of Section~\ref{sec:pmms}), to show that the comparison of agent $i$ between $\{g\}$ and $S$ holds, i.e., that $\mu_i(2,\{g\}\cup S)\le\frac54p$. In every partition of the three goods of $\{g\}\cup S$ into two parts, one part contains at most one good, and each of these goods is worth at most $5p/4$ to agent $i$.

For (b), let $s$ and $t$ be the goods of $S$ worth at most $5p/3$ and at most $x$ to agent $i$, respectively. Suppose, for a contradiction, that $B\cup S$ can be partitioned into two parts, each worth more than $\frac54(p+x)$ to agent $i$. The goods $s$ and $t$ lie in different parts, since otherwise one part would consist of goods of $B$ and be worth at most $p+x<\frac54(p+x)$. If the part of $s$ contained a good of $B$, then the other part would consist of $t$ and at most one good of $B$, and it would be worth at most $x+p$, again a contradiction. Hence $\{s\}$ is one of the parts, and the other part, $B\cup\{t\}$, is worth at most $p+2x$. Then $p+2x>\frac54(p+x)$, i.e., $x>p/3$, and therefore $v_i(s)>\frac54(p+x)>\frac54\cdot\frac43p=\frac53p$, a contradiction.

For (c), let $s$ and $s'$ be the two goods of $S$ worth at most $p$ each and at most $5p/3$ together, and let $t$ be the third one. Suppose first that $x\le p/3$. In every partition of $B\cup S$ into two parts, one part contains at most one of the three goods $g$, $s$ and $s'$, each worth at most $p$, and possibly $g'$ and $t$; this part is worth at most $p+2x\le\frac54(p+x)$, where the last inequality is equivalent to $x\le p/3$. Hence $\mu_i(2,B\cup S)\le\frac54v_i(B)$. Suppose now that $x>p/3$. Then $v_i(S)\le\frac53p+x<\frac32(p+x)$, where the last inequality is equivalent to $x>p/3$, and the comparison holds by averaging.

For (d), let $s$ be the good of $S$ worth at most $8p/7$ to agent $i$; we show that every partition of $B\cup S$ into two parts has a part worth at most $\frac54(p+x)$ to her.
If $g$ and $s$ lie in different parts, one of these parts contains at most one further good, so it is worth at most $8p/7+x\le\frac54(p+x)$. If they lie in the same part together with at least one further good, the other part is worth at most $2x\le p+x$. It remains to consider the partition with $\{g,s\}$ as one part. The other part is worth at most $3x$, and $3x>\frac54(p+x)$ implies $x>5p/7$, but then $\frac54(p+x)>15p/7\ge v_i(\{g,s\})$.
\end{proof}

\begin{lemma}\label{lem:pmms-two}
Let $i$ be an agent, let $B$ be a set of three goods, worth $p$, $x$ and $z$ to agent $i$, where $p\ge1$ and $p\ge x\ge z$, and let $S$ be a set of goods disjoint from $B$. The comparison of agent $i$ between $B$ and $S$ holds in each of the following cases.
\begin{enumerate}[label=(\alph*)]
\item $S$ consists of two goods, one worth at most $2$ and the other worth at most $z$ to agent $i$.
\item $S$ consists of three goods; two of them are worth at most $p$ each to agent $i$, and the third is worth at most $z$ to her.
\end{enumerate}
\end{lemma}

\begin{proof}
For (a), let $s$ and $t$ be the goods of $S$ worth at most $2$ and at most $z$ to agent $i$, respectively. Suppose, for a contradiction, that $B\cup S$ can be partitioned into two parts, each worth more than $\frac54(p+x+z)$ to agent $i$. As in the proof of Lemma~\ref{lem:pmms-one}(b), the goods $s$ and $t$ lie in different parts, since otherwise one part would consist of goods of $B$ and be worth at most $p+x+z<\frac54(p+x+z)$. If the part of $s$ contained a good of $B$, then the other part would consist of $t$ and at most two goods of $B$, and it would be worth at most $z+p+x$, again a contradiction. Hence $\{s\}$ is one of the parts, and the other part is $B\cup\{t\}$; thus $p+x+z+v_i(t)>\frac54(p+x+z)$, and so $z\ge v_i(t)>\frac14(p+x+z)$. This gives $3z>p+x\ge p+z$, so $z>p/2$, and also $x\ge z>p/2$. Therefore $p+x+z>2p$, and $v_i(s)>\frac54(p+x+z)>\frac52p\ge\frac52>2$, a contradiction.

For (b), let $s$ and $s'$ be the two goods of $S$ worth at most $p$ each, and let $t$ be the third one. In every partition of $B\cup S$ into two parts, one part contains at most one of the three goods $s$, $s'$ and the good of $B$ worth $p$; this part is worth at most $p+x+z+v_i(t)$. If $v_i(t)\le\frac14(p+x+z)$, every partition thus has a part worth at most $\frac54(p+x+z)$, and the comparison holds. Otherwise,
\[
v_i(S)\le2p+v_i(t)\le2(p+x+z)-3v_i(t)<\tfrac54(p+x+z)<\tfrac32(p+x+z)\,,
\]
where the second inequality is equivalent to $2v_i(t)\le x+z$ and follows from $v_i(t)\le z\le x$, and the third inequality follows from $v_i(t)>\frac14(p+x+z)$. The comparison holds by averaging.
\end{proof}

\subsection{Comparisons between agents of rounds 1--5}\label{sec:pmms-rounds}

We now show that the order of the picks settles the comparisons of every agent of rounds 1--5 who picks at all her turns with all other agents of rounds 1--5.
We consider the last pass, before deleting the dummy goods, and fix such an agent $i$ of price $p$. The matched good of every other agent is worth at most its price to her, every picked good is worth at most $1$, and every good picked after one of her turns is worth at most as much as the good she picked at that turn. Moreover, by Lemma~\ref{lem:pmms-retained}, the same bound applies to each good retained by any other agent, so we can also settle her comparisons with the agents who skip their turn.

\begin{lemma}\label{lem:pmms-rounds}
Let $i$ be an agent of rounds 1--5 who picks at all her turns in the last pass. Then her comparison with every other agent of rounds 1--5 holds.
\end{lemma}

\begin{proof}
Let $p$ be the price of agent $i$ and $x$ her value for the first good she picks. Throughout the proof all values are those of agent $i$.

\emph{Agent $i$ picks in round 1, 3 or 5.} Consider first another agent who picks in one of these rounds. If she picks before agent $i$, both of her goods are worth at most $p$, and Lemma~\ref{lem:pmms-one}(a) applies. If she picks after agent $i$, her matched good is worth at most $9/5<5p/3$ and her picked good at most $x$, so part (b) of the same lemma applies.

Consider now an agent of round 2. If agent $i$ picks in round 1, both picks of the other agent are worth at most $x$, and her matched good is worth at most $27/25<p$, so Lemma~\ref{lem:pmms-one}(d) applies. If agent $i$ picks in round 3, only the second pick is guaranteed to be worth at most $x$. However, the matched good and the first pick are each worth at most $p$ and together at most $27/25+1<\frac53\cdot\frac54<5p/3$, so part (c) applies. Finally, if agent $i$ picks in round 5, we may ignore her pick. In any partition of her matched good and the three goods of the other agent, either the former is alone or the other part contains at most two goods, together worth at most $27/25+1<\frac54\cdot\frac53<5p/4$.

An agent who skips her turn has price at most $6/5$ by condition (i), and each of her retained goods is worth at most $x$, by Lemma~\ref{lem:pmms-retained}.
Since $6/5<\frac87\cdot\frac{27}{25}<8p/7$, Lemma~\ref{lem:pmms-one}(d) applies.

\emph{Agent $i$ picks in rounds 2 and 4.} Let $z$ be her value for her second pick, so $z\le x$. For an agent who picks in round 1 or 3, ignore the second pick of agent $i$ and apply Lemma~\ref{lem:pmms-one}(a) or (b), respectively. Indeed, the price of the former is at most $5/4\le5p/4$, and that of the latter is at most $5/3\le5p/3$. An agent of round 5 has price at most $9/5$ and picks after round 4, so Lemma~\ref{lem:pmms-two}(a) applies.

Of two agents of round 2, the one who picks first in round 2 picks last in round 4. Thus, if the other agent precedes agent $i$ in round 2, her matched good and her first pick are each worth at most $p$ and her second pick at most $z$, and we apply Lemma~\ref{lem:pmms-two}(b). If she follows agent $i$ in round 2, both of her picks are worth at most $x$ and her price is at most $27/25<8p/7$, so we can ignore the second pick of agent $i$ and apply Lemma~\ref{lem:pmms-one}(d).

Finally, an agent who skips her turn has price at most $6/5$, and her retained goods are worth at most $z$ to agent $i$, by Lemma~\ref{lem:pmms-retained}; so her bundle is worth at most $6/5+2z\le\frac32(p+x+z)$ to agent $i$, and the comparison holds by averaging.
\end{proof}

\subsection{The final round and the agents who retain goods}\label{sec:pmms-corrections}

It remains to consider the agents of the final round and the agents who skip their turn. Let an agent of price $p$ pick in round 1, 3 or 5 a good worth $x$ to her. Her comparison with an agent of the final round who holds a matched good and picks a good $h$ can fail only if this matched good, worth at most $2$, forms a part worth more than $\frac54(p+x)$, and the other part, which consists of her two goods and $h$, is worth more than $\frac54(p+x)$ as well; since $h$ is worth at most $x$ to her, this gives $p<6/5$ and $x<3/5$. The same holds for a pair holder, so such a failure needs an agent of round 1 who satisfies condition (i) together with $h$, which is excluded once the final round starts (Lemma~\ref{lem:pmms-first}). An agent who skips her turn retained her first good, worth $y$ to her, under condition (i), so $p\le6/5$ and $y>p/3$. Then $\frac54$ times the value of her bundle is more than $\frac53p>\frac95$, which no matched good of an agent of rounds 1--5 exceeds. Moreover, since condition (ii) did not apply after the last pass, every good picked in the final round is worth at most a quarter of her bundle to her, unless she holds two retained goods, in which case averaging applies (Lemma~\ref{lem:pmms-retaining}).
The remaining comparisons need neither condition (Lemma~\ref{lem:pmms-others}).

\begin{lemma}\label{lem:pmms-first}
Let $i$ be an agent who picks in round 1, 3 or 5 in the last pass. Then her comparison with every agent of the final round holds.
\end{lemma}

\begin{proof}
Let $p$ be the price of agent $i$, $x$ her value for her pick, and $h$ the good picked by an agent $j$ of the final round. Note that $v_i(h)\le x$, by Lemma~\ref{lem:pmms-order}(a). Suppose that there is a partition of the goods of the two agents into two parts, each worth more than $\frac54(p+x)$ to agent $i$.

If agent $j$ holds a matched good $g_j$, it must form a part on its own, since otherwise the other part would be worth at most $p+x$, as $v_i(h)\le x\le p$. Hence
\[
  2\ \ge\ p_{g_j}\ \ge\ v_i(g_j)>\tfrac54(p+x)
  \qquad\text{and}\qquad
  p+x+v_i(h)>\tfrac54(p+x)\,.
\]

If agent $j$ is a pair holder, one part contains at most one of the matched good of agent $i$ and the two goods of the pair, so again $p+x+v_i(h)>\frac54(p+x)$. Moreover, averaging must fail, so $2+x\ge v_i(C_j)>\frac32(p+x)$. Finally, one part contains at most two goods, whence $p+1>\frac54(p+x)$.

In both cases $x\ge v_i(h)>\frac14(p+x)$, so $x>p/3$. In the first case this gives $2>\frac54(p+x)>5p/3$, and in the second $2>\frac32p+\frac12x>5p/3$. Thus $p<6/5$, so agent $i$ picked in round 1, and
\[
 x<\max\left\{\frac85-p,\frac{4-p}{5}\right\}<\frac35\,,
\]
where we used $p>27/25$. But $h$ was available after round 5, so agent $i$ and $h$ satisfy condition (i), contradicting the fact that we proceeded to the final round.
\end{proof}

As in Section~\ref{sec:pmms-algorithm}, the lower endpoint $27/25$ of the price interval of round 1 enters the following lemma through $\frac53\cdot\frac{27}{25}=\frac95$.

\begin{lemma}\label{lem:pmms-retaining}
Let $i$ be an agent of price $p$ who skips her turn in the last pass, let $x$ be her record and $y$ her value for the first of her retained goods. Then
\begin{equation}\label{eq:pmms-skip}
 \frac{27}{25}<p\le\frac65,\qquad
 \frac{p+x}{4}<y\le x\le\frac35,\qquad
 \frac54(p+y)>\frac53p>\frac95\,.
\end{equation}
If she holds two retained goods, her bundle is worth more than $9/5$ to her. Her comparison with every other agent holds.
\end{lemma}

\begin{proof}
Only agents of round 1 retain goods, so $p>27/25$. When agent $i$ retained the first of these goods, condition (i) held and this good was available at her turn.
This gives the remaining parts of the first two inequalities in~\eqref{eq:pmms-skip}, and $4y>p+x\ge p+y$ implies $y>p/3$, from which the third inequality follows. By condition (ii), a second retained good is worth more than $(p+y)/4$ to her, which proves the claim about the value of her bundle.

Consider first the comparisons with agents of rounds 1--5. We may ignore a possible second retained good of agent $i$. If the other agent picked in round 1 before her turn, both goods of this agent are worth at most $p$ to agent $i$, so Lemma~\ref{lem:pmms-one}(a) applies. If the other agent picked in round 1, 3 or 5 after her turn, the matched good of this agent is worth at most $9/5$, and her pick at most $x$. If the matched good forms a part on its own, this part is worth at most $9/5<\frac54(p+y)$, by~\eqref{eq:pmms-skip}. Otherwise the other part contains at most two of the goods of agent $i$ and the pick, and it is worth at most $p+x\le6/5+3/5=9/5<\frac54(p+y)$, since $y\le x\le p$.

An agent of round 2 or another agent who skips her turn has price at most $6/5$, and her other goods are each worth at most $x$ to agent $i$, by Lemmata~\ref{lem:pmms-order} and~\ref{lem:pmms-retained}. If the two matched goods are in different parts, one part contains at most one further good, so it is worth at most $6/5+x\le9/5$. If they are together, the other part is worth at most $3x\le9/5$. In both cases, this part is worth less than $\frac54(p+y)$, by~\eqref{eq:pmms-skip}.

Consider now an agent of the final round. If agent $i$ holds only one retained good, then every good available after round 5 is worth at most $(p+y)/4$ to her, since condition (ii) did not apply. If the other agent holds a matched good, the part without this good is worth at most $p+y+(p+y)/4$${}=\frac54(p+y)$, so the comparison holds.
If she is a pair holder, the same bound holds for a part containing at most one of the matched good of agent $i$ and the two goods of the pair. If agent $i$ holds two retained goods, the other bundle is worth at most $2+x\le13/5<\frac32\cdot\frac95$, so averaging suffices. This leaves only the agents of price more than $2$, who do not pick and hold a single good; comparisons with them hold by Corollary~\ref{cor:remove-small}.
\end{proof}

\begin{lemma}\label{lem:pmms-others}
All comparisons hold at the end of the picking phase.
\end{lemma}

\begin{proof}
By Corollary~\ref{cor:remove-small}, comparisons with agents holding a single good always hold.
Thus, by Lemmata~\ref{lem:pmms-rounds}--\ref{lem:pmms-retaining}, for the agents of rounds 1--5 it remains to consider the comparison of an agent of round 2 with an agent of the final round. The good picked in the final round is worth to the agent of round 2 at most her second pick, by Lemma~\ref{lem:pmms-order}(a), so Lemma~\ref{lem:pmms-two}(a) applies if the other agent has a matched good, which has price at most $2$, and Lemma~\ref{lem:pmms-two}(b) if she is a pair holder, whose goods are worth at most $1$ each, at most the price of the agent of round~2.

Let $i$ now be an agent of the final round or an agent of price more than $2$. 
By Lemma~\ref{lem:partition}(c) (see the beginning of Section~\ref{sec:pmms}), we may ignore her pick, if any, and show that every partition of $D_i\cup C_j$, for $j\ne i$, has a part worth at most $\frac54v_i(D_i)$ to her; since $v_i(D_i)\ge9/5$ (her price is more than $9/5$, or her pair is worth $9/5$ to her by property (3)), a part worth at most $\frac94=\frac54\cdot\frac95$ suffices.
We may assume that $C_j$ contains two or three goods. Every good in it is worth at most $2$ and, if there are three goods, any two are worth at most $6/5+1=11/5$, since a matched good in a bundle of three goods has price at most $6/5$; both bounds are smaller than $\frac54\cdot\frac95=9/4$.

If $D_i$ consists of a single good, either this good stands alone or the other part contains at most one good of a bundle of two goods or at most two goods of a bundle of three goods. Suppose now that $D_i$ is a pair. If $C_j$ contains three goods, one part contains at most two of the five goods, together worth at most $11/5$. If $C_j$ contains two goods, either one part contains at most one good or the two parts contain two goods each, in which case at least one of them contains no matched good and is worth at most $2$. This proves all comparisons, which continue to hold after we delete the dummy goods.
\end{proof}

\subsection{Completion and the proof of Theorem~\ref{thm:pmms}}\label{sec:pmms-proof}

When the picking phase ends, all comparisons hold for the allocation $\mathcal{C}$, and Algorithm~\ref{alg:ece} allocates the remaining goods with the receiving thresholds $\tau_i=\frac32v_i(C_i)-q_i$. The following argument is that of \citet[proofs of Lemmata~6.6.6 and~6.6.7]{Kurokawa17}, with our thresholds in place of his. Consider an agent $i$, and suppose that $q_i\le\frac12v_i(C_i)$. By Lemma~\ref{lem:ece}(d), a bundle that receives goods in the completion is worth to her at most $\max\{v_i(A_i),\tau_i\}+q_i$ at the end, where $\mathcal{A}$ is the final allocation. Since her value for her own bundle never decreases, both $v_i(A_i)+q_i$ and $\tau_i+q_i=\frac32v_i(C_i)$ are at most $\frac32v_i(A_i)$, and averaging settles her comparison with this bundle; $\tau_i$ is the largest threshold for which this argument works. A bundle that receives no goods is a bundle of $\mathcal{C}$. If agent $i$ has not taken part in a cycle elimination, she still holds all goods of her bundle in $\mathcal{C}$, and her comparison with such a bundle holds, since it held in $\mathcal{C}$. If she has taken part in a cycle elimination, she may have given away her bundle of $\mathcal{C}$, but then, by Lemma~\ref{lem:ece}(b), her new bundle is worth more than $\tau_i$ to her, and averaging settles her comparison with every bundle of $\mathcal{C}$ that is worth at most $\frac32\tau_i=\frac94v_i(C_i)-\frac32q_i$ to her. Thus the picking phase must provide two bounds: $q_i\le\frac12v_i(C_i)$, and $v_i(C_j)\le\frac94v_i(C_i)-\frac32q_i$ for every bundle $C_j$ with at least two goods.

\begin{lemma}\label{lem:pmms-completion}
Let $\mathcal{C}$ be a partial allocation and let $q_i=\max(\{0\}\cup\{v_i(g):g\in\mathcal{P}(\mathcal{C})\})$ for every agent $i$. Suppose that $\mu_i(2,C_i\cup C_j)\le\frac54v_i(C_i)$ for all distinct agents $i$ and $j$, and that every agent $i$ satisfies
\[
q_i\le\tfrac12v_i(C_i)\qquad\text{and}\qquad v_i(C_j)\le\tfrac94v_i(C_i)-\tfrac32q_i\quad\text{for every agent } j\neq i \text{ with } |C_j|\ge2\,.
\]
Then the thresholds $\tau_i=\frac32v_i(C_i)-q_i$ are nonnegative, and Algorithm~\ref{alg:ece} with input $\mathcal{C}$ and these thresholds returns a complete $4/5$-\textup{PMMS} allocation.
\end{lemma}

\begin{proof}
Since $q_i\le\frac12v_i(C_i)$, we have $\tau_i\ge v_i(C_i)\ge0$ for every agent $i$. Hence Lemma~\ref{lem:ece} applies, and Algorithm~\ref{alg:ece} returns a complete allocation $\mathcal{A}$. By Lemma~\ref{lem:ece}(a), $v_i(A_i)\ge v_i(C_i)$ for every agent $i$. Let $i$ and $j$ be distinct agents; we show that the comparison of agent $i$ with agent $j$ holds. By Corollary~\ref{cor:remove-small}, we may assume that $A_j$ contains at least two goods.

Suppose first that $A_j$ received at least one good during the execution, and let $g$ be the last good it received. Then $g\in\mathcal{P}(\mathcal{C})$, so $v_i(g)\le q_i$, and Lemma~\ref{lem:ece}(d) gives $v_i(A_j)\le\max\{v_i(A_i),\tau_i\}+q_i$. Since $q_i\le\frac12v_i(C_i)\le\frac12v_i(A_i)$, we have $v_i(A_i)+q_i\le\frac32v_i(A_i)$, and $\tau_i+q_i=\frac32v_i(C_i)\le\frac32v_i(A_i)$. Hence $v_i(A_j)\le\frac32v_i(A_i)$, and the comparison holds by averaging.

Suppose now that $A_j$ received no good during the execution. By Lemma~\ref{lem:ece}(c), $A_j$ is a bundle of $\mathcal{C}$, say $A_j=C_k$; since $A_j$ is nonempty, $k$ is unique. If agent $i$ never received a bundle in a cycle elimination, then her bundle changed only by insertions, so $A_i=C_i\cup Z$ for some set $Z\subseteq\mathcal{P}(\mathcal{C})$. In particular, $C_i\subseteq A_i$ is disjoint from $A_j$, so $k\neq i$. The comparison of agent $i$ between $C_i$ and $C_k$ holds by assumption, and, by Lemma~\ref{lem:partition}(c) (see the beginning of Section~\ref{sec:pmms}), so does her comparison between $A_i$ and $A_j$. If agent $i$ received a bundle in some cycle elimination, then $v_i(A_i)>\tau_i$, by Lemma~\ref{lem:ece}(b). If $k=i$, then $v_i(A_j)=v_i(C_i)\le\tau_i<v_i(A_i)$. If $k\neq i$, then $|C_k|\ge2$, and our assumption gives $v_i(A_j)\le\frac94v_i(C_i)-\frac32q_i=\frac32\tau_i<\frac32v_i(A_i)$. In both cases, the comparison holds by averaging.
\end{proof}

We now show that the allocation at the end of the picking phase satisfies the assumptions of Lemma~\ref{lem:pmms-completion}. The comparisons hold by Lemma~\ref{lem:pmms-others}. For the second bound, the critical case is an agent of price just above $2$, who does not pick and for whom the right-hand side of the second bound can be just above $3$; the proof shows that every bundle of $\mathcal{C}$ with at least two goods is worth at most $3$ to every agent.

\begin{lemma}\label{lem:pmms-bounds}
Consider the allocation $\mathcal{C}$ at the moment when Algorithm~\ref{alg:pmms} calls Algorithm~\ref{alg:ece}, and let $q_i=\max(\{0\}\cup\{v_i(g):g\in\mathcal{P}(\mathcal{C})\})$ for every agent $i$. Then every agent $i$ satisfies $q_i\le\frac12v_i(C_i)$, and $v_i(C_j)\le\frac94v_i(C_i)-\frac32q_i$ for every agent $j\neq i$ whose bundle in $\mathcal{C}$ contains at least two goods.
\end{lemma}

\begin{proof}
Fix an agent $i$. We may keep the dummy goods in the bundles for the proof, as they do not affect any value. We show that
\begin{equation}\label{eq:pmms-bounds}
 q_i\le\frac{v_i(C_i)}2
 \qquad\text{and}\qquad
 v_i(C_j)\le\frac94v_i(C_i)-\frac32q_i
\end{equation}
for every other agent $j$ holding at least two goods. We repeatedly use Lemmata~\ref{lem:pmms-order} and~\ref{lem:pmms-retained} to bound the values of the picked and retained goods.

First note that $v_i(C_j)\le3$. If agent $j$ holds two goods, her matched good, if any, has price at most $2$, and any other good is worth at most $1$ to agent $i$. If she holds three goods, either she is a pair holder, or her price is at most $6/5$ and the other two goods belong to $\mathcal{P}(\mathcal{D})$ and are together worth at most $9/5$ to agent $i$, by property (4) of Theorem~\ref{thm:framework}.

\emph{Agent $i$ has price more than $2$ or picks in the final round.} In the first case, $v_i(C_i)>2$ and $q_i\le1$, so $q_i<\frac12v_i(C_i)$ and $\frac94v_i(C_i)-\frac32q_i>3$.
In the second, $v_i(C_i)\ge9/5+q_i$, since her pick is worth at least $q_i$ to her. Thus $q_i\le1<v_i(C_i)-q_i$ and $\frac94v_i(C_i)-\frac32q_i\ge\frac94\cdot\frac95>3$.

\emph{Agent $i$ skips her turn.} Her record is at most $3/5$, by Lemma~\ref{lem:pmms-retaining}, and every remaining good is worth at most her record to her, by Lemma~\ref{lem:pmms-order}(b), so $q_i\le3/5$.
If she holds two retained goods, $v_i(C_i)>9/5$ by Lemma~\ref{lem:pmms-retaining}, and both bounds follow, since
\[
  \frac94v_i(C_i)-\frac32q_i>\frac94\cdot\frac95-\frac32\cdot\frac35
  =\frac{63}{20}>3\,.
\]
If she holds one retained good, condition (ii) gives $q_i\le v_i(C_i)/4$. Moreover, $v_i(C_j)\le2+3/5$. Indeed, an agent who picks in round~1 before the turn of agent $i$ holds a bundle worth at most $5/4+1$, an agent of round 2 or an agent who skips her turn holds a bundle worth at most $6/5+2\cdot3/5$, and every other agent $j$ adds a good worth at most $3/5$ to a bundle worth at most $2$.
By~\eqref{eq:pmms-skip},
\[
  \frac94v_i(C_i)-\frac32q_i\ge\frac{15}{8}v_i(C_i)
   =\frac32\cdot\frac54v_i(C_i)>\frac32\cdot\frac95>\frac{13}{5}\,.
\]

\emph{Agent $i$ picks in rounds 2 and 4.} Let $p$ be her price, and $x$ and $z$ her values for her two picks, respectively. Then $q_i\le z\le x\le1\le p$, so $q_i\le v_i(C_i)/3$ and
\[
               \frac94v_i(C_i)-\frac32q_i\ge\frac94(p+x)\,.
\]
An agent who picks in round 1 holds a bundle worth at most $5/4+1=9/4$ to agent $i$. For a pick in round 3, 5 or the final round, the bound is $2+x$. For an agent who skips her turn or follows agent $i$ in round 2, the bound is $6/5+2x$. Finally, an agent who precedes agent $i$ in round 2 has price at most $p$ and picks after her in round 4, so the bound is $p+1+z\le2p+x$. All four bounds are at most $\frac94(p+x)$.

\emph{Agent $i$ picks in round 1, 3 or 5.} Let $p$ be her price and $x$ her value for her pick. Since $q_i\le x\le1\le p$, we have $q_i\le v_i(C_i)/2$ and
\[
             \frac94v_i(C_i)-\frac32q_i\ge\frac94p+\frac34x\,.
\]
An agent who picks earlier in one of these three rounds holds a bundle worth at most $p+1\le 2p$ to agent $i$. For a later pick in one of these rounds or the final round, the bound is $2+x\le\frac94p+\frac34x$.

If agent $j$ skips her turn, or if agent $i$ picks in round 1 and agent $j$ picks in round 2, both the price of agent $j$ and the total value of her other goods are bounded. More precisely,
\[
 v_i(C_j)\le\frac65+\min\left\{2x,\frac95\right\}
 \le\frac65+\frac98+\frac34x<\frac94p+\frac34x\,.
\]
For the second inequality, $\min\{2x,9/5\}-3x/4$ is maximized at $x=9/10$, and for the last we used $p>27/25$.

It remains to consider an agent $j$ of round 2 when agent $i$ picks in round 3 or 5. In round 3, $p>5/4$ and the second pick of agent $j$ is worth at most $x$ to agent $i$, so
\[
 v_i(C_j)\le\frac{27}{25}+1+x
 \le\frac{27}{25}+1+\frac14+\frac34x
 <\frac94p+\frac34x\,.
\]
In round 5, $p>5/3$, so the bound $v_i(C_j)\le3$ suffices. This proves~\eqref{eq:pmms-bounds} in all cases.
\end{proof}

We can now prove our second main result.

\begin{proof}[Proof of Theorem~\ref{thm:pmms}]
By Lemma~\ref{lem:reduction}, it suffices to show that every instance that admits a positive matching has a complete $4/5$-PMMS allocation, and that such an allocation can be computed in strongly polynomial time when all values are rational. Consider an instance that admits a positive matching, and run Algorithm~\ref{alg:pmms}. Theorem~\ref{thm:framework} applies with $c=9/5$; from the first phase, Algorithm~\ref{alg:pmms} and our analysis use only its properties (1)--(4) and the fact that every price is at least $1$. By Lemma~\ref{lem:pmms-termination}, after at most $3n(m+1)+1$ passes, Algorithm~\ref{alg:pmms} reaches a pass that releases no goods and after which neither condition (i) nor condition (ii) applies, executes the final round and deletes the dummy goods; all comparisons hold for the resulting allocation $\mathcal{C}$, by Lemma~\ref{lem:pmms-others}. By Lemma~\ref{lem:pmms-bounds}, $\mathcal{C}$ satisfies the assumptions of Lemma~\ref{lem:pmms-completion}, so Algorithm~\ref{alg:ece} returns a complete allocation $\mathcal{A}$ with $\mu_i(2,A_i\cup A_j)\le\frac54v_i(A_i)$ for all distinct agents $i$ and $j$, with respect to the rescaled valuation functions. Since rescaling does not affect the fairness notions, $\mathcal{A}$ is $4/5$-PMMS.

It remains to bound the running time when all values are rational. By Theorem~\ref{thm:framework} and Section~\ref{sec:market-time}, the first line of Algorithm~\ref{alg:pmms} takes strongly polynomial time, and it produces prices whose bit lengths are polynomial in the input size.
We use the rescaled values throughout, in particular when we compare the value of a pick with $3/5$ in condition (i). Sorting the agents by price takes $O(n\log n)$ comparisons. By Lemma~\ref{lem:pmms-termination}, there are at most $3n(m+1)+1$ passes. A pass and the final round have at most $2n$ turns, and at each turn a favorite good among at most $m+4n$ goods is found with $O(m+n)$ comparisons. At the end of a pass, checking (i) and (ii) takes $O(n(m+n))$ operations, since we consider at most $n$ agents and $m+4n$ goods and each test takes a constant number of operations. The deletion of the dummy goods and the computation of the numbers $q_i$ and $\tau_i$ take $O(n(m+n))$ operations. By Lemma~\ref{lem:ece}, Algorithm~\ref{alg:ece} performs at most $m$ insertions and at most $m\,n(n-1)/2$ cycle eliminations, and, as in the proof of Theorem~\ref{thm:gmms}, each iteration takes $O(n^2m)$ additions and comparisons of values and $O(n^2)$ further time. Thus the number of arithmetic operations is polynomial in $n$ and $m$. All numbers have bit lengths polynomial in the input size, since after the first phase we only need prices, sums of at most $m$ rescaled values and linear combinations of a constant number of such sums with fixed rational coefficients.
\end{proof}

\section{Matchings with auxiliary goods: proof of Theorem~\ref{thm:framework}}\label{sec:market}

We now prove Theorem~\ref{thm:framework}. Without pairs, properties (1) and (2) are provided by a matching that maximizes the product of the values of the agents for their matched goods, together with prices obtained from linear programming duality. Such a matching is an optimal solution of the linear program that maximizes the total weight, with weight $\log v_i(g)$ for agent $i$ and good $g$ whenever $v_i(g)>0$, over fractional matchings in which every agent is matched exactly once and every good at most once. This program is integral, and its dual has an optimal solution with variables $u_i$ for the agents and $\pi_g\ge0$ for the goods. By dual feasibility, the prices $p_g=e^{\pi_g}\ge1$ satisfy $v_i(g)\le e^{u_i}p_g$ for every agent $i$ and every good $g$, and by complementary slackness, equality holds for the good matched to $i$, and $p_g=1$ for every unmatched good. Hence, if we divide the values of every agent by the ratio of her value for her matched good to its price, then no good is worth more than its price to any agent, and every unmatched good is worth at most $1$ to every agent. Lemmata~\ref{lem:existence} and~\ref{lem:comparison} describe the least such prices directly, through products of value ratios along paths, and these are the prices that we use.
Property (4), however, may fail, since an agent may value two unmatched goods at more than $c$ in total. As explained after Example~\ref{ex:scale}, we then give her these two goods instead of her matched good. This creates two difficulties, which determine the design of the procedure in this section.

We use the language of markets. A \emph{market} is a set of goods, which may include goods that do not belong to $M$, together with the values of all agents for them; all agents are matched to goods of the market, and the prices of the goods relate the values of different agents. The term reflects the analogy with competitive equilibria of assignment markets \citep{ShapleyS71}, which we make precise in Section~\ref{sec:market-prices}, where we also give the formal definitions.

First, a pair holder holds no matched good, but property (1) has to hold for her as well: after rescaling, she must value every matched good at most its price. We therefore keep her in the market. The two goods of her pair leave the market, and an \emph{auxiliary good} enters it, which she values at $1/c$ times her value for the pair and every other agent values at $0$. Since all agents remain matched, the prices keep bounding her values. As long as she is matched to her auxiliary good, no other agent competes for it, its price is $1$, and she values her pair at exactly $c$ times the number by which we divide her values. If a matching that maximizes the product of the values assigns another good to her, she returns her pair, and its goods go back to the market.

Second, property (2) for a good of a pair refers to the final rescaling, whereas we only know that the good was worth at most $1$ to every agent when it entered the pair, as an unmatched good of price $1$. To carry this bound to the end, we show that the number by which we divide the values of an agent, which we call her \textit{unit}, never decreases. This is where the choice of prices matters and why we use the \textit{least prices} in a specific sense. Our prices are coordinatewise upper bounded by every price vector with all prices at least $1$ under which some positive matching gives every agent a good that maximizes the ratio of her value to its price, even if some unmatched goods have prices above $1$. We compare two consecutive markets by exhibiting prices that support a matching of the new market without decreasing the unit of any agent.
The same monotonicity shows that the procedure terminates, since the values of the successive pairs of any agent strictly increase.

Throughout this section, $v_i$ denotes the original valuation function of agent $i$; the rescaling of Theorem~\ref{thm:framework} is applied only at the end. As in Section~\ref{sec:framework}, we assume that the instance admits a positive matching.

\subsection{Matchings with supporting prices}\label{sec:market-prices}

A \emph{market} consists of a finite set $K$ of \emph{market goods}, which may contain goods that do not belong to $M$, together with a value $v_i(g)\ge0$ of every agent $i\in N$ for every $g\in K$; for $g\in M$, this is the value of the instance. All agents take part in every market. A \emph{positive matching} into $K$ assigns to every agent $i\in N$ a good $\sigma_i\in K$ with $v_i(\sigma_i)>0$, so that different agents receive different goods; a good of $K$ that is assigned to no agent is \emph{unmatched}. The prices below are not payments; they only serve to relate the values of different agents.

\begin{definition}\label{def:supporting}
A \emph{matching with supporting prices} for a market consists of a positive matching $\sigma$ into $K$ and a price $p_g\ge1$ for every $g\in K$, such that
\begin{enumerate}[label=(\alph*)]
\item every agent $i$ receives a good that maximizes the ratio of her value to the price, i.e., $v_i(\sigma_i)/p_{\sigma_i}\ge v_i(g)/p_g$ for every $g\in K$, and
\item every unmatched good has price $1$.
\end{enumerate}
The \emph{unit} of agent $i$ is $t_i=v_i(\sigma_i)/p_{\sigma_i}$.
\end{definition}

The unit of agent $i$ is positive, and condition (a) states exactly that
\begin{equation}\label{eq:units}
v_i(g)\le t_i\,p_g\quad\text{for every } g\in K,\qquad\text{with equality for } g=\sigma_i\,.
\end{equation}
Hence, if we rescale $v_i$ by dividing it by $t_i$, every market good is worth at most its price to agent $i$, and her own good is worth exactly its price. Since this holds for all agents simultaneously, the prices provide a common scale. By condition (b), unmatched goods have price $1$ and are worth at most $1$ to every agent in this scale.

Condition (a) has a familiar form after taking logarithms: for $v_i(g)>0$, it says that $\log v_i(\sigma_i)-\log p_{\sigma_i}\ge\log v_i(g)-\log p_g$. Thus a matching with supporting prices resembles a competitive equilibrium of the assignment market in which agent $i$ has value $\log v_i(g)$ for good $g$, the price of good $g$ is $\log p_g$, and every good has reservation price $0$, at which it is priced if it is not sold. \citet{ShapleyS71} showed that the competitive price vectors of an assignment market correspond to the core outcomes of the assignment game, which are the optimal solutions of the dual of its linear program, and that among them there is a coordinatewise least one, the minimum competitive prices. The least prices that we define below play this role. Our setting differs from the classical one, since every agent must be matched, even if she values every market good at less than $1$, so that every good gives her a negative logarithmic value and she would remain unmatched in the assignment market; moreover, a good that an agent values at $0$ cannot be assigned to her at all. We therefore prove the facts that we need directly.

Given a positive matching $\sigma$ into $K$, the \emph{graph of $\sigma$} is the directed graph on $K$ with an arc from $\sigma_i$ to $g$ of weight $v_i(g)/v_i(\sigma_i)$ for every $i\in N$ and every $g\in K\setminus\{\sigma_i\}$ with $v_i(g)>0$. Since different agents receive different goods, the tail of an arc determines the agent that the arc comes from; in particular, every tail is a matched good. The \emph{weight} of a walk is the product of the weights of its arcs, and a walk without arcs has weight $1$; a \emph{path} is a walk without repeated goods. For positive prices, condition (a) for agent $i$ and a good $g$ is equivalent to $p_g\ge p_{\sigma_i}\cdot v_i(g)/v_i(\sigma_i)$. Hence, if prices $p_g\ge1$ satisfy condition (a) for the matching $\sigma$, then along every arc the price of the head is at least the price of the tail times the weight of the arc, and following a walk that ends at $g$ gives $p_g\ge w$, where $w$ is the weight of the walk. The next lemma shows that, for a matching maximizing the product of the values, these lower bounds can be attained simultaneously. The existence of supporting prices for such a matching is the normalization of \citet[Lemma~4.2]{HV26}, which is implicit in \citet{FarhadiHLSY21}; we include a proof, since we need the description of the prices through walks.

\begin{lemma}\label{lem:existence}
Consider a market that admits a positive matching into $K$, and let $\sigma$ be such a matching that maximizes $\prod_{i\in N}v_i(\sigma_i)$. For every $g\in K$, let $p_g$ be the supremum of the weights of the walks of the graph of $\sigma$ that end at $g$. Then every $p_g$ is attained by a path, and $\sigma$ together with the prices $p_g$ is a matching with supporting prices.
\end{lemma}

\begin{proof}
We first show that every directed cycle of the graph of $\sigma$ has weight at most $1$. Let $g_0\to g_1\to\dots\to g_k=g_0$ be a cycle with distinct goods $g_0,\dots,g_{k-1}$, and let $i_{\ell}$ be the agent with $\sigma_{i_{\ell}}=g_{\ell}$ for $0\le \ell<k$. Assigning $g_{\ell+1}$ to agent $i_{\ell}$ for every $\ell$ gives another positive matching into $K$, since arcs correspond to positive values, and its product equals the product of $\sigma$ multiplied by the weight of the cycle. By the choice of $\sigma$, this weight is at most $1$. The arcs of every closed walk can be split into such cycles, so every closed walk has weight at most $1$, and removing a closed subwalk from a walk does not decrease its weight. Repeating this, every walk becomes a path with the same endpoints and at least the same weight. Since there are finitely many paths, each $p_g$ is attained by a path, and $p_g\ge1$ because of the walk without arcs.

For condition (a), let $i\in N$ and $g\in K\setminus\{\sigma_i\}$ with $v_i(g)>0$. Appending the arc from $\sigma_i$ to $g$ to a path that attains $p_{\sigma_i}$ gives a walk that ends at $g$ and has weight $p_{\sigma_i}\cdot v_i(g)/v_i(\sigma_i)$. Hence $p_g\ge p_{\sigma_i}\cdot v_i(g)/v_i(\sigma_i)$, i.e., $v_i(g)/p_g\le v_i(\sigma_i)/p_{\sigma_i}$. For $v_i(g)=0$ this inequality is trivial.

For condition (b), suppose that some unmatched good $g$ has $p_g>1$, and let $g_0\to g_1\to\dots\to g_k=g$ be a path attaining $p_g$; thus $k\ge1$ and the weight $w$ of the path is larger than $1$. The goods $g_0,\dots,g_{k-1}$ are tails of arcs, hence matched, say $g_{\ell}=\sigma_{i_{\ell}}$. Assigning $g_{\ell+1}$ to agent $i_{\ell}$ for $0\le \ell<k$ gives a positive matching into $K$, in which $g_0$ is unmatched and $g$ is matched. Its product equals the product of $\sigma$ multiplied by $w>1$, contradicting the choice of $\sigma$.
\end{proof}

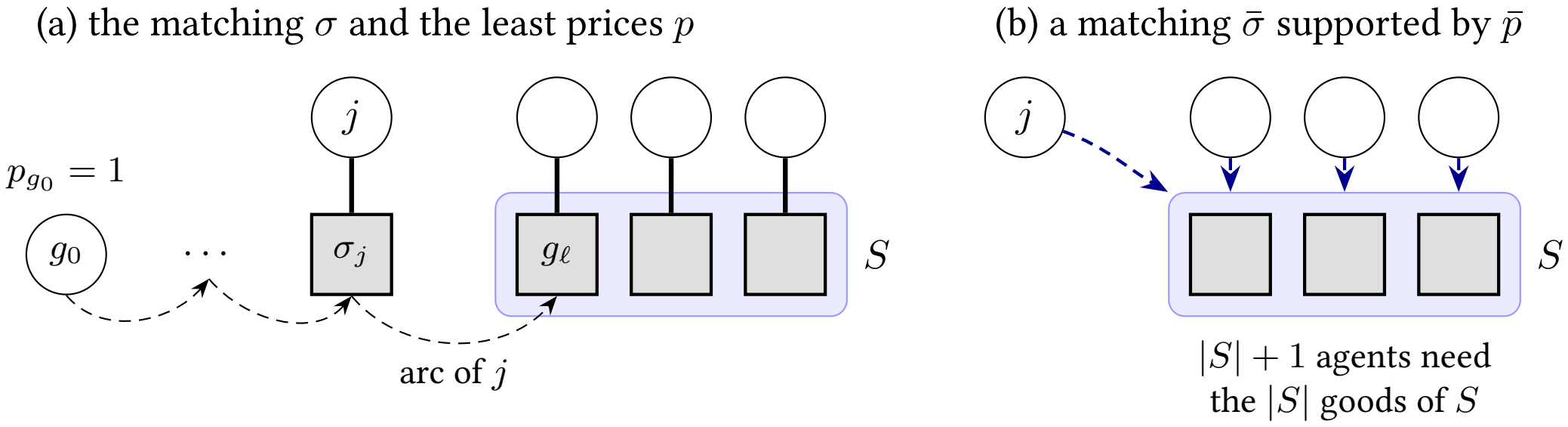
\begin{figure}[t]
\centering
\begin{tikzpicture}[font=\small,
  ag/.style={draw,circle,minimum size=7mm,inner sep=0pt},
  abar/.style={-{Stealth},thick,densely dashed,blue!55!black}]
  \node[anchor=west] at (-0.4,2.0) {(a) the matching $\sigma$ and the least prices $p$};
  \node[good,font=\footnotesize] (g0) at (0,0) {$g_0$};
  \node (dots) at (1.25,0) {$\cdots$};
  \node[matched,font=\footnotesize] (gl1) at (2.5,0) {$\sigma_j$};
  \node[matched,font=\footnotesize] (s1) at (4.3,0) {$g_{\ell}$};
  \node[matched] (s2) at (5.3,0) {};
  \node[matched] (s3) at (6.3,0) {};
  \begin{scope}[on background layer]
    \node[draw=blue!40,fill=setfill,rounded corners=4pt,inner sep=5pt,fit=(s1)(s3)] (S) {};
  \end{scope}
  \node[anchor=west] at (S.east) {$S$};
  \node[ag] (j) at (2.5,1.2) {$j$};
  \node[ag] (i1) at (4.3,1.2) {}; \node[ag] (i2) at (5.3,1.2) {}; \node[ag] (i3) at (6.3,1.2) {};
  \draw[match] (j) -- (gl1); \draw[match] (i1) -- (s1); \draw[match] (i2) -- (s2); \draw[match] (i3) -- (s3);
  \draw[arc] (g0.south) to[out=-50,in=-130] (dots.south);
  \draw[arc] (dots.south) to[out=-50,in=-130] (gl1.south);
  \draw[arc] (gl1.south) to[out=-50,in=-130] node[below,font=\footnotesize] {arc of $j$} (s1.south);
  \node[above=2pt of g0.north,font=\footnotesize] {$p_{g_0}=1$};
  \begin{scope}[xshift=8.4cm]
  \node[anchor=west] at (-0.4,2.0) {(b) a matching $\bar \sigma$ supported by $\bar p$};
  \node[matched] (t1) at (1.8,0) {}; \node[matched] (t2) at (2.8,0) {}; \node[matched] (t3) at (3.8,0) {};
  \begin{scope}[on background layer]
    \node[draw=blue!40,fill=setfill,rounded corners=4pt,inner sep=5pt,fit=(t1)(t3)] (T) {};
  \end{scope}
  \node[anchor=west] at (T.east) {$S$};
  \node[ag] (j) at (0.0,1.2) {$j$};
  \node[ag] (i1) at (1.8,1.2) {}; \node[ag] (i2) at (2.8,1.2) {}; \node[ag] (i3) at (3.8,1.2) {};
  \draw[abar] (j) to[out=-20,in=150] (T.north west);
  \foreach \k in {1,2,3} \draw[abar] (i\k) -- (i\k |- T.north);
  \node[below=2pt of T.south,font=\footnotesize,align=center] {$|S|+1$ agents need\\ the $|S|$ goods of $S$};
  \end{scope}
\end{tikzpicture}
\caption{The proof of Lemma~\ref{lem:comparison}. (a) The goods of $S$, whose least prices are larger than their prices under $\bar p$, are matched by $\sigma$ to $|S|$ agents (thick lines). A path that attains the least price of a good of $S$ (dashed arrows) starts at a good of price $1$, which lies outside $S$, and its first arc into $S$ comes from an agent $j$ whose good $\sigma_j$ lies outside $S$. (b) At the prices $\bar p$, every good outside $S$ gives each of these $|S|+1$ agents a ratio of value to price of at most her unit, whereas some good of $S$ gives her a larger ratio. Hence $\bar \sigma$ assigns goods of $S$ to all of them, which is impossible.}
\label{fig:comparison}
\end{figure}

The following comparison is what makes these prices useful. Note that the price vector $\bar p$ in its statement need not price unmatched goods at $1$. Figure~\ref{fig:comparison} illustrates its proof.

\begin{lemma}\label{lem:comparison}
Let $\sigma$ and $p$ be as in Lemma~\ref{lem:existence}. Let $\bar p_g\ge1$, $g\in K$, be prices for which there is a positive matching $\bar \sigma$ into $K$ such that $v_i(\bar \sigma_i)/\bar p_{\bar \sigma_i}\ge v_i(g)/\bar p_g$ for every $i\in N$ and every $g\in K$. Then $p_g\le\bar p_g$ for every $g\in K$.
\end{lemma}

\begin{proof}
Let $S$ be the set of goods $g\in K$ with $p_g>\bar p_g$, and suppose, for a contradiction, that $S\neq\emptyset$. By Lemma~\ref{lem:existence}, an unmatched good $g$ has $p_g=1\le\bar p_g$, so every good of $S$ is matched by $\sigma$. We show that $\bar \sigma$ assigns goods of $S$ to at least $|S|+1$ agents, which is impossible. Throughout the proof, $t_i$ denotes the unit of agent $i$ with respect to $\sigma$ and $p$. For every agent $i$ and every good $g\notin S$, we have $\bar p_g\ge p_g$ and therefore, by~\eqref{eq:units},
\[
\frac{v_i(g)}{\bar p_g}\le\frac{v_i(g)}{p_g}\le t_i\,.
\]
Hence, if some good of $S$ gives agent $i$ a ratio larger than $t_i$ at the prices $\bar p$, then every good maximizing her ratio at these prices lies in $S$, and so does $\bar \sigma_i$.

First, let $i\in N$ with $\sigma_i\in S$. Since $\bar p_{\sigma_i}<p_{\sigma_i}$ and $v_i(\sigma_i)>0$, we get $v_i(\sigma_i)/\bar p_{\sigma_i}>v_i(\sigma_i)/p_{\sigma_i}=t_i$, and thus $\bar \sigma_i\in S$. Since the goods of $S$ are matched by $\sigma$ to $|S|$ distinct agents, this gives $|S|$ agents.

Second, fix a good $g\in S$ and a path $g_0\to g_1\to\dots\to g_k=g$ of the graph of $\sigma$ with $w_1\cdots w_k=p_g$, where $w_{\ell}$ is the weight of the arc from $g_{\ell-1}$ to $g_{\ell}$; such a path exists by Lemma~\ref{lem:existence}. Along every arc, the price of the head is at least the price of the tail times the weight, and $p_{g_0}\ge1$; hence
\[
p_{g_k}\ge p_{g_{k-1}}w_k\ge p_{g_{k-2}}w_{k-1}w_k\ge\dots\ge p_{g_0}w_1\cdots w_k\ge w_1\cdots w_k=p_{g_k}\,.
\]
Since all weights are positive, all these inequalities hold with equality. In particular, $p_{g_0}=1\le\bar p_{g_0}$, so $g_0\notin S$ and $k\ge1$. Let $\ell$ be the smallest index with $g_{\ell}\in S$, and let $j$ be the agent with $\sigma_j=g_{\ell-1}$, i.e., the agent that the arc from $g_{\ell-1}$ to $g_{\ell}$ comes from; then $v_j(g_{\ell})>0$. Since $\sigma_j\notin S$, agent $j$ is not one of the $|S|$ agents found above. The equality $p_{g_{\ell}}=p_{\sigma_j}\cdot v_j(g_{\ell})/v_j(\sigma_j)$ says that $v_j(g_{\ell})/p_{g_{\ell}}=t_j$, and since $\bar p_{g_{\ell}}<p_{g_{\ell}}$, we get $v_j(g_{\ell})/\bar p_{g_{\ell}}>t_j$. Thus $\bar \sigma_j\in S$ as well, a contradiction.
\end{proof}

In particular, if $\sigma$ and $\sigma'$ are two positive matchings into $K$ that maximize $\prod_{i\in N}v_i(\sigma_i)$, Lemma~\ref{lem:existence} applies to both, and Lemma~\ref{lem:comparison} applied in both directions shows that the two price vectors coincide. We call them the \emph{least prices} of the market: by Lemma~\ref{lem:comparison}, they are coordinatewise at most every price vector $\bar p\ge1$ under which some positive matching into $K$ satisfies condition (a). By~\eqref{eq:units}, the unit of agent $i$ is $t_i=\max_{g\in K}v_i(g)/p_g$; hence, under the least prices, it does not depend on the choice of the matching either. We will use Lemma~\ref{lem:comparison} in the following form.

\begin{corollary}\label{cor:comparison}
Consider a market and suppose that there are a positive matching $\bar \sigma$ into $K$ and prices $\bar p_g\ge1$, $g\in K$, such that $v_i(\bar \sigma_i)/\bar p_{\bar \sigma_i}\ge v_i(g)/\bar p_g$ for every $i\in N$ and every $g\in K$. Then the market has least prices, these are at most $\bar p_g$ for every $g\in K$, and the unit of every agent $i$ under the least prices is at least $v_i(\bar \sigma_i)/\bar p_{\bar \sigma_i}$.
\end{corollary}

\begin{proof}
Since $\bar \sigma$ is a positive matching into $K$ and there are finitely many such matchings, one of them maximizes $\prod_{i\in N}v_i(\sigma_i)$. Thus the least prices $p$ exist, and $p_g\le\bar p_g$ for every $g\in K$ by Lemma~\ref{lem:comparison}. For every agent $i$, her unit is $\max_{g\in K}v_i(g)/p_g\ge v_i(\bar \sigma_i)/p_{\bar \sigma_i}\ge v_i(\bar \sigma_i)/\bar p_{\bar \sigma_i}$.
\end{proof}

\subsection{Pairs and auxiliary goods}\label{sec:market-procedure}

Algorithm~\ref{alg:market} maintains a set $H$ of pair holders. Every pair holder $j$ holds a set $Q_j$ of two goods of $M$, her \emph{pair}, and the pairs of different pair holders are disjoint. For every pair holder $j$, there is an \emph{auxiliary good} $d_j$, a new good that does not belong to $M$, which agent $j$ values at $v_j(Q_j)/c$ and every other agent values at $0$. The market goods are the goods of $M$ that belong to no pair, together with the auxiliary goods of the pair holders. Since only agent $j$ values $d_j$ positively, a positive matching can assign $d_j$ only to agent $j$; in particular, it assigns a good of $M$ to every agent who is not a pair holder. Given a positive matching $\sigma$ into $K$, let $\mathcal{D}$ be the partial allocation with $D_i=\{\sigma_i\}$ for every agent $i\notin H$ and $D_j=Q_j$ for every pair holder $j$; if $\sigma$ assigns to every pair holder her auxiliary good, the pool $\mathcal{P}(\mathcal{D})$ consists of the unmatched goods of $M$. If, in addition, $\sigma$ maximizes $\prod_{i\in N}v_i(\sigma_i)$, every good of the pool has least price $1$, by Lemma~\ref{lem:existence}.

A pair holder $j$ who is matched to her auxiliary good keeps constraining the prices: the arc from $d_j$ to a market good $g$ with $v_j(g)>0$ gives $g$ a price of at least $p_{d_j}\cdot v_j(g)/v_j(d_j)$, that is, at least $v_j(g)/t_j$, which is what condition (a) would require if she were matched to a good of $M$ with unit $t_j$. Moreover, no arc enters $d_j$, since an arc that enters $d_j$ comes from an agent who values $d_j$ positively and is not matched to it, and agent $j$, the only agent who values $d_j$ positively, is matched to it. Hence $p_{d_j}=1$ under the least prices, by Lemma~\ref{lem:existence}, and $t_j=v_j(d_j)=v_j(Q_j)/c$.

Initially, there are no pair holders, so the market goods are the goods of $M$. In every iteration, Algorithm~\ref{alg:market} computes the market goods, a positive matching $\sigma$ into $K$ that maximizes $\prod_{i\in N}v_i(\sigma_i)$, the least prices and the units of all agents. Then it performs the first of the following updates that applies.
\begin{itemize}
\item
\emph{Return.} Some pair holder $j$ is not matched to her auxiliary good. Then agent $j$ returns her pair and stops being a pair holder: $d_j$ leaves the market, and the goods of $Q_j$ return to it.
\item
\emph{New pair.} Some agent $j$ and two distinct goods $e,f$ of the pool satisfy $v_j(e)+v_j(f)>c\,t_j$. Then agent $j$ receives the pair $\{e,f\}$, i.e., she becomes a pair holder with $Q_j=\{e,f\}$: the goods $e$ and $f$ leave the market, and her auxiliary good, which she values at $(v_j(e)+v_j(f))/c$, enters it. If $j$ was a pair holder before, her previous auxiliary good leaves the market and the goods of her previous pair return to it.
\end{itemize}
If neither update applies, the algorithm stops.
Our arguments use that a new pair is formed only in an iteration in which no return applies.
When several matchings, agents, goods or pairs qualify, the choice is arbitrary; our arguments hold for every choice. In every iteration in which no return applies, every good of the pool is unmatched and therefore has least price $1$, by Lemma~\ref{lem:existence}. Since every agent, including every pair holder, takes part in the matching, \eqref{eq:units} then shows that the two goods of a new pair are worth at most $t_i$ each to every agent $i$ when they enter the pair.

\begin{algorithm}[t]
\caption{Matching with pairs and auxiliary goods}\label{alg:market}
\begin{algorithmic}[1]
\Require an instance that admits a positive matching; a parameter $c\ge1$
\State $H\gets\emptyset$ \Comment{there are no pair holders}
\State $\mathit{done}\gets\textbf{false}$
\While{\textbf{not} $\mathit{done}$}
  \State $K\gets\bigl(M\setminus\bigcup_{j\in H}Q_j\bigr)\cup\{d_j:j\in H\}$ \Comment{market goods; $d_j$ is worth $v_j(Q_j)/c$ to $j$ and $0$ to others}
  \State Let $\sigma$ be a positive matching into $K$ maximizing $\prod_{i\in N}v_i(\sigma_i)$, and $p$ the least prices
  \State $t_i\gets v_i(\sigma_i)/p_{\sigma_i}$ for every $i\in N$
  \State Let $\mathcal{D}$ be given by $D_i=\{\sigma_i\}$ for $i\notin H$ and $D_j=Q_j$ for $j\in H$
  \If{some $j\in H$ has $\sigma_j\neq d_j$} \Comment{return}
    \State $H\gets H\setminus\{j\}$ \Comment{the goods of $Q_j$ return to the market}
  \ElsIf{some $j\in N$ and distinct $e,f\in \mathcal{P}(\mathcal{D})$ satisfy $v_j(e)+v_j(f)>c\,t_j$} \Comment{new pair}
    \State $H\gets H\cup\{j\}$ and $Q_j\gets\{e,f\}$ \Comment{a previous pair of $j$ returns to the market}
  \Else
    \State $\mathit{done}\gets\textbf{true}$
  \EndIf
\EndWhile
\State \Return $\mathcal{D}$, the prices $p$ and the units $t$
\end{algorithmic}
\end{algorithm}

\subsection{Units never decrease}\label{sec:market-units}

For an agent $i$ and an iteration of Algorithm~\ref{alg:market}, the \emph{unit of $i$ in this iteration} is the value of $t_i$ after line~6.

\begin{lemma}\label{lem:units}
In every iteration of Algorithm~\ref{alg:market}, the market admits a positive matching into $K$, so that lines~5 and~6 are well defined, and every agent values every good of every pair $Q_j$, $j\in H$, at most her unit in this iteration. Moreover, the unit of every agent in an iteration is at least her unit in the previous iteration, and the unit of an agent $j$ who received a pair $\{e,f\}$ in the previous iteration is at least $(v_j(e)+v_j(f))/c$, which is larger than her unit in the previous iteration.
\end{lemma}

\begin{proof}
We use induction on the iterations. In the first iteration, there are no pair holders, $K=M$, and a positive matching exists by our assumption on the instance. Consider now an iteration that does not stop and satisfies the claims, with pair holders $H$, market goods $K$, matching $\sigma$, least prices $p$ and units $t_i$, $i\in N$. We write $K'$ for the market goods of the next iteration. We exhibit a positive matching $\bar \sigma$ into $K'$ and prices $\bar p_g\ge1$, $g\in K'$, such that $v_i(\bar \sigma_i)/\bar p_{\bar \sigma_i}\ge v_i(g)/\bar p_g$ for every $i\in N$ and every $g\in K'$, and $v_i(\bar \sigma_i)/\bar p_{\bar \sigma_i}\ge t_i$ for every $i\in N$. Since $\bar \sigma$ is a positive matching into $K'$, the next market admits one, and Corollary~\ref{cor:comparison} shows that the unit $t'_i$ of every agent $i$ in the next iteration satisfies $t'_i\ge v_i(\bar \sigma_i)/\bar p_{\bar \sigma_i}\ge t_i$. For both updates, every good of $K'$ that belongs to $K$ keeps its price, $\bar p_g=p_g$, and every other good of $K'$ gets price $\bar p_g=1$. At the prices $p$, every good of $K$ gives every agent $i$ a ratio of at most $t_i$, by~\eqref{eq:units}.

\emph{Return.} Let $j$ be the pair holder who returns her pair. Since $\sigma_j\neq d_j$ and no other agent can be matched to $d_j$, the good $d_j$ is unmatched. We have $K'=(K\setminus\{d_j\})\cup Q_j$, so $\bar \sigma=\sigma$ is a positive matching into $K'$. Every agent $i$ attains the ratio $t_i$ at $\sigma_i$, every good of $K\setminus\{d_j\}$ gives her at most $t_i$, and every good $g\in Q_j$ gives her the ratio $v_i(g)/1\le t_i$, by the second claim of the lemma for the current iteration.

\emph{New pair.} Let $j$ be the agent who receives the pair $\{e,f\}\subseteq \mathcal{P}(\mathcal{D})$, and let $d'_j$ be her new auxiliary good, which she values at $(v_j(e)+v_j(f))/c>t_j>0$. The set $K'$ is obtained from $K$ by removing $e$ and $f$, adding $d'_j$ and, if $j$ was a pair holder, removing her previous auxiliary good $d_j$ and adding the goods of her previous pair $Q_j$. Let $\bar \sigma_i=\sigma_i$ for every $i\neq j$, and $\bar \sigma_j=d'_j$. This is a positive matching into $K'$: since no return applies in this iteration, the goods $e$ and $f$ of the pool are unmatched by $\sigma$, and $d_j$, if it exists, can be matched by $\sigma$ only to agent $j$.
Every agent $i\neq j$ attains the ratio $t_i$ at $\sigma_i$ and values $d'_j$ at $0$; agent $j$ attains the ratio $(v_j(e)+v_j(f))/c>t_j$ at $d'_j$. Every good of $K'$ that belongs to $K$ gives every agent $i$ a ratio of at most $t_i$, and every good $g\in Q_j$ of the previous pair of $j$ gives every agent $i$ the ratio $v_i(g)\le t_i$, by the second claim of the lemma for the current iteration. Hence $\bar \sigma$ and $\bar p$ have the required properties, and moreover $t'_j\ge v_j(\bar \sigma_j)/\bar p_{\bar \sigma_j}=(v_j(e)+v_j(f))/c$.

It remains to prove the second claim for the next iteration. Every pair of the next iteration other than a pair received in the current iteration is a pair of the current iteration, whose goods every agent $i$ values at most $t_i\le t'_i$. If a pair $\{e,f\}$ is received in the current iteration, then $e$ and $f$ belong to the pool, so their least price is $1$, and~\eqref{eq:units} gives $v_i(e)\le t_i\le t'_i$ and $v_i(f)\le t_i\le t'_i$ for every agent $i$.
\end{proof}

\begin{lemma}\label{lem:termination}
Algorithm~\ref{alg:market} terminates after at most $n\binom m2$ new pairs and at most as many returns.
\end{lemma}

\begin{proof}
Fix an agent $i$. By Lemma~\ref{lem:units}, whenever agent $i$ receives a pair $\{e,f\}$, her unit in the next iteration is at least $(v_i(e)+v_i(f))/c$, and her unit does not decrease afterwards. Hence, when she receives a later pair, the condition of this update shows that she values it more than $c$ times her unit at that time, and thus more than $v_i(e)+v_i(f)$. Thus the pairs that agent $i$ receives have strictly increasing values, so they are distinct sets of two goods, and agent $i$ receives at most $\binom m2$ pairs. Moreover, only pair holders return a pair, and only new pairs create pair holders. Hence every return of agent $i$ is preceded by a new pair of $i$, and between two returns of $i$ there is a new pair of $i$. Mapping every return to the last new pair of the same agent before it is therefore injective. Since every iteration that does not stop performs a return or a new pair, the algorithm terminates.
\end{proof}

\subsection{Proof of Theorem~\ref{thm:framework}}\label{sec:market-proof}

We run Algorithm~\ref{alg:market} with the given parameter $c$. By Lemmata~\ref{lem:units} and~\ref{lem:termination}, every iteration is well defined and the algorithm stops.
Consider its last iteration, with pair holders $H$, market goods $K$, matching $\sigma$, least prices $p$, units $t_i$, $i\in N$, and allocation $\mathcal{D}$. Since no return applies, $\sigma_j=d_j$ for every $j\in H$, and every agent $i\notin H$ is matched to a good $\sigma_i$ of $M$, as observed in Section~\ref{sec:market-procedure}. The returned allocation $\mathcal{D}$ gives $\{\sigma_i\}$ to every agent $i\notin H$ and the pair $Q_j$ to every pair holder $j$, so every bundle consists of one or two goods. The bundles are pairwise disjoint, since the pairs $Q_j$ are disjoint, and the goods $\sigma_i$, $i\notin H$, are distinct market goods, which belong to no pair. Every good of $M$ belongs to a pair, is matched to an agent outside $H$, or is unmatched; thus the goods that form a bundle of $\mathcal{D}$ on their own are the matched goods of $M$, i.e., the goods $\sigma_i$, $i\notin H$, and the pool $\mathcal{P}(\mathcal{D})$ is the set of unmatched goods of $M$. Every matched good $g$ of $M$ has price $p_g\ge1$, and the scaling factor of every agent $i$ is $1/t_i$, i.e., we divide $v_i$ by her final unit. We verify properties (1)--(4) for the rescaled values $v_i(g)/t_i$.

\emph{Property (1).} By~\eqref{eq:units}, $v_i(g)/t_i\le p_g$ for every agent $i$ and every matched good $g$ of $M$, and $v_i(\sigma_i)/t_i=p_{\sigma_i}$ for every agent $i\notin H$.

\emph{Property (2).} Every good $g\in \mathcal{P}(\mathcal{D})$ is unmatched, so $p_g=1$, and~\eqref{eq:units} gives $v_i(g)/t_i\le1$ for every agent $i$. For the goods of pairs, this is the second claim of Lemma~\ref{lem:units} for the last iteration.

\emph{Property (3).} Let $j\in H$. Since $\sigma_j=d_j$, no arc of the graph of $\sigma$ enters $d_j$, as observed in Section~\ref{sec:market-procedure}, so the only walk that ends at $d_j$ is the walk without arcs, and $p_{d_j}=1$ by Lemma~\ref{lem:existence}. Hence $t_j=v_j(d_j)=v_j(Q_j)/c$, i.e., $v_j(Q_j)/t_j=c$.

\emph{Property (4).} Since no new pair applies, $v_i(e)+v_i(f)\le c\,t_i$ for every agent $i$ and every two distinct goods $e,f\in \mathcal{P}(\mathcal{D})$.

This proves the existence part of Theorem~\ref{thm:framework}. We show in Section~\ref{sec:market-time} that, for rational $c$ and values, Algorithm~\ref{alg:market} runs in strongly polynomial time.

\subsection{An example}\label{sec:market-example}

\begin{figure}[tbp]
\centering
\begin{tikzpicture}[font=\small,
  pr/.style={font=\footnotesize,inner sep=1pt},
  wlab/.style={font=\footnotesize,fill=white,inner sep=1pt}]
  \node[anchor=west] at (-0.4,1.85) {Iteration 1: units $10$, $20$, $10$. Alice receives $\{g_4,g_5\}$, since $8+8>\frac32\cdot10$.};
  \node[agent] (A) at (0.8,1.05) {Alice}; \node[agent] (B) at (2.6,1.05) {Bob}; \node[agent] (C) at (4.4,1.05) {Carol};
  \node[matched] (x1) at (0.8,0) {$g_1$}; \node[pr,anchor=west] at (x1.east) {$\frac85$};
  \node[matched] (x2) at (2.6,0) {$g_2$}; \node[pr,anchor=west] at (x2.east) {$\frac{19}{10}$};
  \node[matched] (x3) at (4.4,0) {$g_3$}; \node[pr,anchor=west] at (x3.east) {$1$};
  \draw[match] (A) -- (x1); \draw[match] (B) -- (x2); \draw[match] (C) -- (x3);
  \draw[arc] (x3.south) to[out=-120,in=-60,looseness=0.65] node[wlab,pos=0.5] {$\frac85$} (x1.south);
  \draw[arc] (x1.south east) to[out=-50,in=-130] node[wlab,pos=0.5] {$\frac{19}{16}$} (x2.south west);
  \foreach \k/\x in {4/6.9,5/7.75,6/8.6,7/9.45} \node[good] (p\k) at (\x,0) {$g_\k$};
  \node[poolbox,fit=(p4)(p7)] (P) {}; \node[above=1pt of P.north,font=\footnotesize] {pool};
  \begin{scope}[yshift=-3.6cm]
  \node[anchor=west] at (-0.4,1.85) {Iteration 2: units $\frac{32}3$, $\frac{64}3$, $\frac{32}3$. Bob receives $\{g_6,g_7\}$, since $19+19>\frac32\cdot\frac{64}3$.};
  \node[agent] (A) at (0.8,1.05) {Alice}; \node[agent] (B) at (2.6,1.05) {Bob}; \node[agent] (C) at (4.4,1.05) {Carol};
  \node[aux] (x1) at (0.8,0) {$d_A$}; \node[pr,anchor=west] at (x1.east) {$1$};
  \node[matched] (x2) at (2.6,0) {$g_2$}; \node[pr,anchor=west] at (x2.east) {$\frac{57}{32}$};
  \node[matched] (x3) at (4.4,0) {$g_1$}; \node[pr,anchor=west] at (x3.east) {$\frac32$};
  \draw[match] (A) -- (x1); \draw[match] (B) -- (x2); \draw[match] (C) -- (x3);
  \draw[arc] (x1.south) to[out=-60,in=-120,looseness=0.65] node[wlab,pos=0.5] {$\frac32$} (x3.south);
  \draw[arc] (x1.south east) to[out=-50,in=-130] node[wlab,pos=0.5] {$\frac{57}{32}$} (x2.south west);
  \foreach \k/\x in {3/6.9,6/7.75,7/8.6} \node[good] (p\k) at (\x,0) {$g_\k$};
  \node[poolbox,fit=(p3)(p7)] (P) {}; \node[above=1pt of P.north,font=\footnotesize] {pool};
  \node[good] (q4) at (10.9,0) {$g_4$}; \node[good] (q5) at (11.75,0) {$g_5$};
  \node[bundle,fit=(q4)(q5)] (QA) {}; \node[above=1pt of QA.north,font=\footnotesize] {pair of Alice};
  \end{scope}
  \begin{scope}[yshift=-7.2cm]
  \node[anchor=west] at (-0.4,1.85) {Iteration 3: units $\frac{38}3$, $\frac{76}3$, $\frac{38}3$. Alice is not matched to $d_A$, so she returns $\{g_4,g_5\}$.};
  \node[agent] (A) at (0.8,1.05) {Alice}; \node[agent] (B) at (2.6,1.05) {Bob}; \node[agent] (C) at (4.4,1.05) {Carol};
  \node[matched] (x1) at (0.8,0) {$g_2$}; \node[pr,anchor=west] at (x1.east) {$\frac32$};
  \node[aux] (x2) at (2.6,0) {$d_B$}; \node[pr,anchor=west] at (x2.east) {$1$};
  \node[matched] (x3) at (4.4,0) {$g_1$}; \node[pr,anchor=west] at (x3.east) {$\frac{24}{19}$};
  \node[aux] (xa) at (5.75,0) {$d_A$}; \node[pr,anchor=west] at (xa.east) {$1$};
  \draw[match] (A) -- (x1); \draw[match] (B) -- (x2); \draw[match] (C) -- (x3);
  \draw[arc] (x2.south west) to[out=-130,in=-50] node[wlab,pos=0.5] {$\frac32$} (x1.south east);
  \draw[arc] (x1.south) to[out=-60,in=-120,looseness=0.65] node[wlab,pos=0.5] {$\frac{16}{19}$} (x3.south);
  \node[good] (p3) at (7.75,0) {$g_3$};
  \node[poolbox,fit=(p3)] (P) {}; \node[above=1pt of P.north,font=\footnotesize] {unmatched};
  \node[good] (q4) at (10.9,0) {$g_4$}; \node[good] (q5) at (11.75,0) {$g_5$};
  \node[bundle,fit=(q4)(q5)] (QA) {}; \node[above=1pt of QA.north,font=\footnotesize] {pair of Alice};
  \node[good] (q6) at (13.0,0) {$g_6$}; \node[good] (q7) at (13.85,0) {$g_7$};
  \node[bundle,fit=(q6)(q7)] (QB) {}; \node[above=1pt of QB.north,font=\footnotesize] {pair of Bob};
  \draw[-{Stealth},thick,gray!70!black] (QA.south) to[out=-150,in=-30] node[below,font=\footnotesize] {returns} (P.south east);
  \end{scope}
\end{tikzpicture}
\caption{The first three iterations of Algorithm~\ref{alg:market} in Example~\ref{ex:market}. Thick lines show the matching, squares are matched goods of $M$, diamonds are auxiliary goods, and circles are goods of the pool or of pairs; the goods of pairs are not market goods. The number next to a square or a diamond is its least price, and every unmatched good of $M$ has price~$1$. The dashed arrows are the arcs of the graph of the matching on which the prices above $1$ are attained, labeled with their weights. In iteration~3, Alice is matched to $g_2$ instead of her auxiliary good, so she returns her pair; iteration~4 has the same matching and prices, and the algorithm stops. The unit of every agent increases from each of these iterations to the next, although the goods of Alice and Carol change.}
\label{fig:market}
\end{figure}
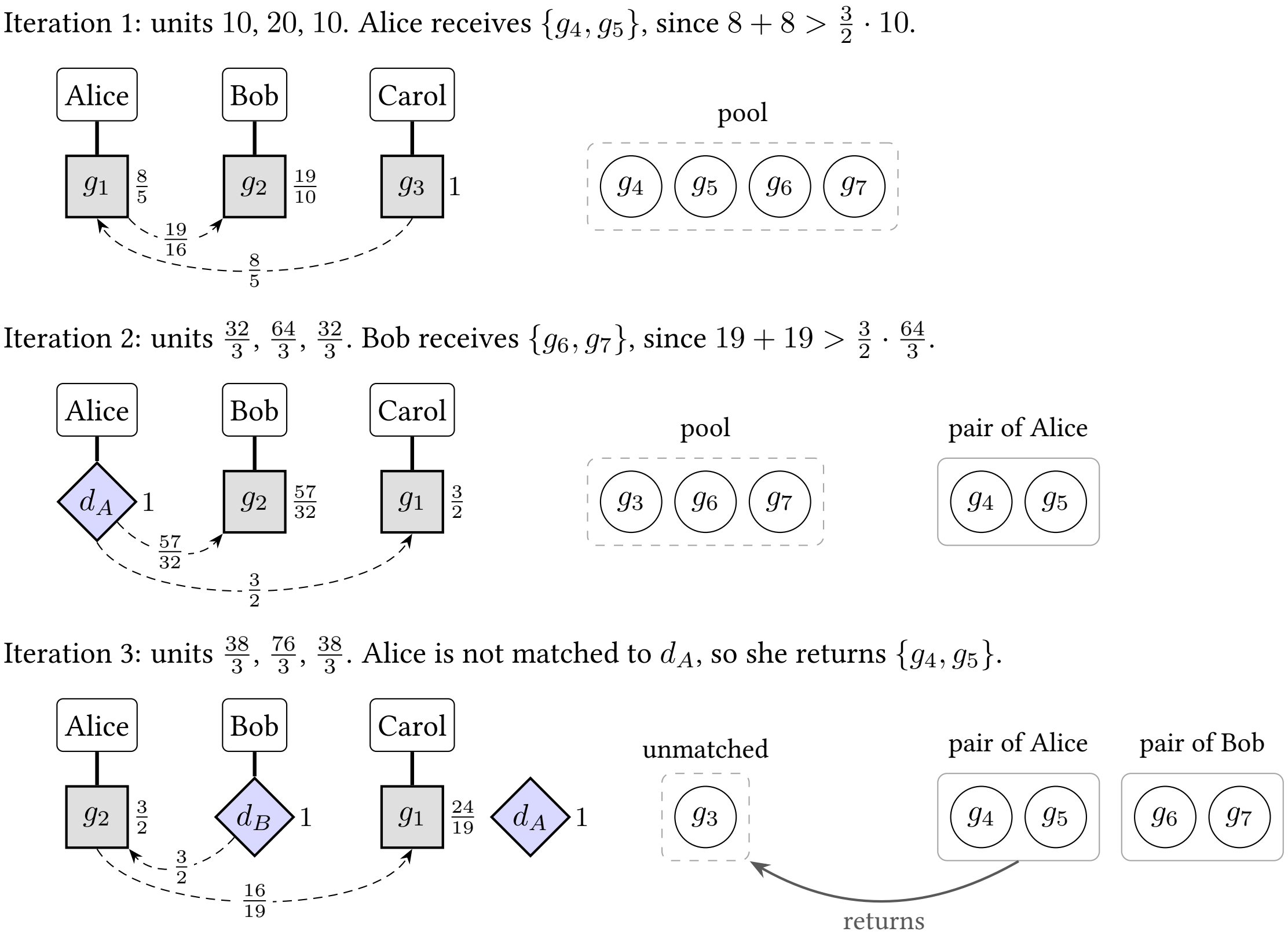

\begin{example}\label{ex:market}
Let $c=3/2$ and consider three agents, Alice, Bob and Carol, and seven goods with the following values.
\begin{center}
\begin{tabular}{lccccccc}
\toprule
& $g_1$ & $g_2$ & $g_3$ & $g_4$ & $g_5$ & $g_6$ & $g_7$\\
\midrule
Alice & $16$ & $19$ & \grayzero & $8$ & $8$ & \grayzero & \grayzero\\
Bob & \grayzero & $38$ & \grayzero & \grayzero & \grayzero & $19$ & $19$\\
Carol & $16$ & \grayzero & $10$ & \grayzero & \grayzero & \grayzero & \grayzero\\
\bottomrule
\end{tabular}
\end{center}
The following table summarizes the execution of Algorithm~\ref{alg:market}. For every agent who is not a pair holder, it shows her matched good with its price in parentheses; for a pair holder, it shows her pair and, in a second line, her matched good if this is not her auxiliary good. The units are those of Alice, Bob and Carol, in this order, and the unmatched goods of $M$, which form the pool unless a return applies, have price $1$. In every iteration, the maximizing matching of line~5 is unique. Figure~\ref{fig:market} shows its first three iterations.
\begin{center}
\small
\begin{tabular}{@{}cllllll@{}}
\toprule
Iteration & Alice & Bob & Carol & Units & Unmatched & Update\\
\midrule
1 & $g_1$ ($8/5$) & $g_2$ ($19/10$) & $g_3$ ($1$) & $10,\ 20,\ 10$ & $g_4,g_5,g_6,g_7$ & Alice receives $\{g_4,g_5\}$\\
2 & $\{g_4,g_5\}$ & $g_2$ ($57/32$) & $g_1$ ($3/2$) & $32/3,\ 64/3,\ 32/3$ & $g_3,g_6,g_7$ & Bob receives $\{g_6,g_7\}$\\
3 & $\{g_4,g_5\}$ & $\{g_6,g_7\}$ & $g_1$ ($24/19$) & $38/3,\ 76/3,\ 38/3$ & $g_3$ & Alice returns $\{g_4,g_5\}$\\
  & $g_2$ ($3/2$) & & & & &\\
4 & $g_2$ ($3/2$) & $\{g_6,g_7\}$ & $g_1$ ($24/19$) & $38/3,\ 76/3,\ 38/3$ & $g_3,g_4,g_5$ & stop\\
\bottomrule
\end{tabular}
\end{center}

In the first iteration, there are no pair holders, and the matching assigns $g_1$ to Alice, $g_2$ to Bob and $g_3$ to Carol. Indeed, if Carol receives $g_3$, Alice and Bob maximize their product by taking $g_1$ and $g_2$, respectively, since $16\cdot38>19\cdot19$; if Carol receives $g_1$, their product is at most $\max\{8\cdot38,19\cdot19\}$, and $16\cdot19^2<10\cdot16\cdot38$. Carol values $g_1$ at $8/5$ times her value for $g_3$, so the price of $g_1$ is $8/5$; Alice values $g_2$ at $19/16$ times her value for $g_1$, so the price of $g_2$ is $8/5\cdot19/16=19/10$; all other goods have price $1$. The units are $10$, $20$ and $10$. Alice values the goods $g_4,g_5$ of the pool at $16>\frac32\cdot10$ together, and Bob values $g_6,g_7$ at $38>\frac32\cdot20$. Both may receive a pair; we let Alice go first.

In the second iteration, Alice holds $\{g_4,g_5\}$, and the market contains her auxiliary good, which she values at $16/(3/2)=32/3$. The matching assigns it to her, $g_2$ to Bob and $g_1$ to Carol, with product $\frac{32}3\cdot38\cdot16$; the next best matching assigns $g_1$ to Alice, $g_2$ to Bob and $g_3$ to Carol, with the smaller product $16\cdot38\cdot10$. The arcs from Alice's auxiliary good to $g_1$ and $g_2$ have weights $16/(32/3)=3/2$ and $19/(32/3)=57/32$, and these are the prices of $g_1$ and $g_2$; Alice's unit is $32/3$. Bob's unit becomes $38/(57/32)=64/3$, and he still values $\{g_6,g_7\}$ at $38>\frac32\cdot\frac{64}3$. He receives this pair, and his auxiliary good is worth $38/(3/2)=76/3$ to him.

In the third iteration, the market consists of $g_1$, $g_2$, $g_3$ and the auxiliary goods of Alice and Bob. The matching assigns $g_2$ to Alice, $g_1$ to Carol and his auxiliary good to Bob, with product $19\cdot\frac{76}3\cdot16$; the best matching that assigns to Alice her auxiliary good assigns $g_2$ to Bob and $g_1$ to Carol and has the smaller product $\frac{32}3\cdot38\cdot16$, and every matching that assigns $g_1$ to Alice has product at most $16\cdot38\cdot10$. Hence Alice returns her pair, and $g_4$ and $g_5$ return to the market. The arc from Bob's auxiliary good to $g_2$ has weight $38/(76/3)=3/2$, and Alice's arc from $g_2$ to $g_1$ has weight $16/19$, so $g_2$ and $g_1$ have prices $3/2$ and $24/19$, and Alice and Carol have unit $38/3$. Since a return applies, Algorithm~\ref{alg:market} does not look for a new pair in this iteration.

In the fourth iteration, Bob is the only pair holder, and the matching, the prices and the units are those of the third iteration. Alice values $\{g_4,g_5\}$ at $16\le\frac32\cdot\frac{38}3=19$, Carol values every two goods of the pool at most $10\le19$, and Bob values them at $0$, so the algorithm stops.

After rescaling, Alice values $g_1,\dots,g_5$ at $24/19$, $3/2$, $0$, $12/19$ and $12/19$; Bob values $g_2$ at $3/2$ and each of $g_6,g_7$ at $3/4$; Carol values $g_1$ at $24/19$ and $g_3$ at $15/19$. Properties (1)--(4) can be checked directly. Note that Bob values $g_2$ at exactly its price: although he holds a pair, his auxiliary good keeps this bound in force. Note also that the unit of every agent never decreased, although Alice's matched good changed from $g_1$ to $g_2$ and Carol's from $g_3$ to $g_1$.
\end{example}

\subsection{Running time}\label{sec:market-time}

We complete the proof of Theorem~\ref{thm:framework} by showing that, for rational $c$ and values, Algorithm~\ref{alg:market} runs in strongly polynomial time. By Lemma~\ref{lem:termination}, it performs at most $2n\binom m2+1$ iterations. In each iteration, the market has at most $m$ goods, since every pair holder removes two goods of $M$ from the market and adds one auxiliary good, and every value in it is an input value or the value $v_j(Q_j)/c$ of an auxiliary good. The tests of the two updates take polynomially many operations. A positive matching maximizing $\prod_{i\in N}v_i(\sigma_i)$ is a maximum-weight matching covering $N$ with weight $\log v_i(g)$ on every edge with $v_i(g)>0$, and, by Lemma~\ref{lem:existence}, the least prices are given by longest paths with arc lengths $\log(v_i(g)/v_i(\sigma_i))$ from the initial value $0$. 
Standard algorithms for these problems \citep[see, e.g.,][]{Schrijver03} only add, subtract and compare arc weights, so they can be run on the values themselves, with multiplication, division and comparison instead, and without computing logarithms. Thus the number of operations is polynomial in $n$ and $m$, and, since the matching and the prices are recomputed from the values of the market in every iteration, all numbers involved are products of polynomially many such values and their inverses. This completes the proof of Theorem~\ref{thm:framework}.

\section{Discussion}\label{sec:discussion}

The main technical idea of this work is a first phase that removes most of the interaction between the agents. The share of an agent within a group or a pair depends on bundles formed according to the valuation functions of the other agents, who may disagree on which goods are valuable. After the first phase, a single set of prices bounds the values of the matched goods for all agents at once, and the remaining goods are small for everyone, not just as singletons but also in pairs. Hence, our analyses only compare prices with a few values of the agent under consideration. The rest of the work lies in the order of the picks, which we analyze through weights on the goods for GMMS and through the retention step for PMMS.

The obvious next steps are to improve the factors $2/3$ for GMMS and $4/5$ for PMMS; by Propositions~\ref{prop:tight} and~\ref{prop:pmms-tight}, this requires changes to the algorithms and not only to their analyses.  Beyond the factors themselves, we find the following three questions particularly interesting.\smallskip

\noindent\textbf{GMMS and EFX.}
Every previous improvement for GMMS came from an algorithm for approximate EFX: the $4/7$-GMMS allocations of \citet{ChaudhuryKMS21} are obtained by a variant of their algorithm for EFX with charity, those of \citet{AmanatidisMN20} by a variant of their $(\varphi-1)$-EFX algorithm, and the $(\varphi-1)$-GMMS allocations of \citet{AmanatidisKMS26} are also $(\varphi-1)$-EFX. The connection is not one between the notions: for large $n$, an EFX allocation need not be $\alpha$-MMS for any $\alpha>0.5914$ \citep{AmanatidisBM18}, which is below both $\varphi-1$ and $2/3$. Algorithm~\ref{alg:gmms} does not use this connection, and the recent $\sqrt2/2$-EFX algorithm of \citet{AfshinmehrAAHST26} does not seem to give a better GMMS guarantee either. Was the connection a coincidence of the techniques that were available, or is there a deeper reason why good algorithms for approximate EFX also give good GMMS guarantees? \smallskip

\noindent\textbf{Simpler algorithms.}
Although our analyses are tight, the approach is not exhausted. With other picking sequences and correction steps, the PMMS factor can be pushed slightly beyond $4/5$: in exploratory work, carried out largely with the help of large language models, we obtained algorithms of the same form with factors above $0.801$. Their descriptions and analyses, however, become far more complicated, and Algorithm~\ref{alg:pmms} is already not easy to follow. Are there simpler algorithms with comparable, or even better, guarantees, for PMMS as well as for GMMS? For instance, can the repeated passes and the retention step of Algorithm~\ref{alg:pmms} be replaced by a single picking sequence, perhaps together with a different completion phase? \smallskip

\noindent\textbf{PMMS together with EF1.}
The allocations of Algorithm~\ref{alg:gmms}, like those of \citet{AmanatidisMN20}, are EF1 and $2/3$-PMMS. Algorithm~\ref{alg:pmms} and the algorithm of \citet{Kurokawa17} use positive receiving thresholds, under which envy-cycle elimination need not preserve EF1, although our analysis needs them only for agents who give away their bundles of the picking phase in a cycle elimination (Lemma~\ref{lem:pmms-completion}). What is the largest $\alpha$ such that complete allocations that are both EF1 and $\alpha$-PMMS always exist? It lies between $2/3$ and $(\sqrt{79}-5)/4\approx0.972$ \citep{FeldmanN26}; in particular, do complete allocations that are both EF1 and $4/5$-PMMS always exist?

\section*{Acknowledgments}
This work has been partially supported by project MIS 5154714 of the National Recovery and Resilience Plan Greece 2.0 funded by the European Union under the NextGenerationEU Program.

\paragraph{Use of Generative AI.} During the preparation of this paper, we used large language models (ChatGPT by OpenAI and Claude by Anthropic) to refine our mathematical arguments and improve the presentation. The authors take full responsibility for the correctness, originality, and integrity of the paper.

\bibliographystyle{plainnat}
\bibliography{active_bibliography}

@inproceedings{LiptonMMS04,
  author    = {Richard J. Lipton and Evangelos Markakis and Elchanan Mossel and Amin Saberi},
  title     = {On approximately fair allocations of indivisible goods},
  booktitle = {Proceedings of the 5th ACM Conference on Electronic Commerce (EC)},
  pages     = {125--131},
  year      = {2004}
}

@article{Steinhaus49,
	Author = {Hugo Steinhaus},
	Journal = {Econometrica},
	Pages = {315-319},
	Title = {Sur la division pragmatique},
	Volume = {17 (Supplement)},
	Year = {1949}
}

@article{Foley67,
	Author = {Duncan K. Foley},
	Journal = {Yale Economic Essays},
	Number = {1},
	Pages = {45-98},
	Title = {Resource Allocation and the Public Sector},
	Volume = {7},
	Year = {1967}}

@article{Varian74,
	Author = {Hal R. Varian},
	Journal = {Journal of Economic Theory},
	Number = {1},
	Pages = {63-91},
	Title = {Equity, Envy, and Efficiency},
	Volume = {9},
	Year = {1974}}

@article{Budish11,
  author  = {Eric Budish},
  title   = {The combinatorial assignment problem: Approximate competitive equilibrium from equal incomes},
  journal = {Journal of Political Economy},
  volume  = {119},
  number  = {6},
  pages   = {1061--1103},
  year    = {2011}
}

@inproceedings{BarmanBKN18,
  author    = {Siddharth Barman and Arpita Biswas and Sanath Kumar Krishnamurthy and Y. Narahari},
  title     = {Groupwise maximin fair allocation of indivisible goods},
  booktitle = {Proceedings of the 32nd AAAI Conference on Artificial Intelligence (AAAI)},
  pages     = {917--924},
  year      = {2018}
}

@article{CaragiannisKMPSW19,
  author  = {Ioannis Caragiannis and David Kurokawa and Herv{\'e} Moulin and Ariel D. Procaccia and Nisarg Shah and Junxing Wang},
  title   = {The unreasonable fairness of maximum {N}ash welfare},
  journal = {ACM Transactions on Economics and Computation},
  volume  = {7},
  number  = {3},
  pages   = {12:1--12:32},
  year    = {2019}
}

@phdthesis{Kurokawa17,
  author = {David Kurokawa},
  title  = {Algorithms for Fair Division},
  school = {Carnegie Mellon University},
  year   = {2017},
  note   = {Technical Report CMU-CS-17-122}
}

@inproceedings{FarhadiHLSY21,
  author    = {Alireza Farhadi and MohammadTaghi Hajiaghayi and Mohamad Latifian and Masoud Seddighin and Hadi Yami},
  title     = {Almost envy-freeness, envy-rank, and {N}ash social welfare matchings},
  booktitle = {Proceedings of the 35th AAAI Conference on Artificial Intelligence (AAAI)},
  pages     = {5355--5362},
  year      = {2021},
  note      = {Full version: arXiv:2007.07027}
}

@misc{HV26,
  author       = {Vishwa Prakash HV},
  title        = {Complete $0.6477$-{EFX} allocations in strongly polynomial time},
  howpublished = {arXiv:2611.41829v1},
  year         = {2026}
}

@inproceedings{AmanatidisKMS26,
  author    = {Georgios Amanatidis and Anna Korfiati and Evangelos Markakis and Christodoulos Santorinaios},
  title     = {Improved approximation guarantees for groupwise maximin share fairness},
  booktitle = {Proceedings of the 19th International Symposium on Algorithmic Game Theory (SAGT)},
  series    = {Lecture Notes in Computer Science},
  volume    = {16911},
  pages     = {39--56},
  publisher = {Springer},
  year      = {2026},
  note      = {Full version: arXiv:2606.04731}
}

@article{AmanatidisMN20,
  author  = {Georgios Amanatidis and Evangelos Markakis and Apostolos Ntokos},
  title   = {Multiple birds with one stone: Beating 1/2 for {EFX} and {GMMS} via envy cycle elimination},
  journal = {Theoretical Computer Science},
  volume  = {841},
  pages   = {94--109},
  year    = {2020}
}

@article{AmanatidisABFLMVW23,
  author  = {Georgios Amanatidis and Haris Aziz and Georgios Birmpas and Aris Filos-Ratsikas and Bo Li and Herv{\'e} Moulin and Alexandros A. Voudouris and Xiaowei Wu},
  title   = {Fair division of indivisible goods: Recent progress and open questions},
  journal = {Artificial Intelligence},
  volume  = {322},
  pages   = {103965},
  year    = {2023}
}

@article{ShapleyS71,
  author  = {Lloyd S. Shapley and Martin Shubik},
  title   = {The assignment game {I}: The core},
  journal = {International Journal of Game Theory},
  volume  = {1},
  number  = {1},
  pages   = {111--130},
  year    = {1971}
}

@book{Schrijver03,
  author    = {Alexander Schrijver},
  title     = {Combinatorial Optimization: Polyhedra and Efficiency},
  publisher = {Springer},
  address   = {Berlin},
  series    = {Algorithms and Combinatorics},
  volume    = {24},
  year      = {2003}
}

@inproceedings{AmanatidisBM18,
  author    = {Georgios Amanatidis and Georgios Birmpas and Evangelos Markakis},
  title     = {Comparing approximate relaxations of envy-freeness},
  booktitle = {Proceedings of the 27th International Joint Conference on Artificial Intelligence (IJCAI)},
  pages     = {42--48},
  year      = {2018}
}

@article{ChaudhuryKMS21,
  author  = {Bhaskar Ray Chaudhury and Telikepalli Kavitha and Kurt Mehlhorn and Alkmini Sgouritsa},
  title   = {A little charity guarantees almost envy-freeness},
  journal = {SIAM Journal on Computing},
  volume  = {50},
  number  = {4},
  pages   = {1336--1358},
  year    = {2021}
}

@article{KurokawaPW18,
  author  = {David Kurokawa and Ariel D. Procaccia and Junxing Wang},
  title   = {Fair enough: Guaranteeing approximate maximin shares},
  journal = {Journal of the ACM},
  volume  = {65},
  number  = {2},
  pages   = {8:1--8:27},
  year    = {2018}
}

@inproceedings{FeigeST22,
  author    = {Uriel Feige and Ariel Sapir and Laliv Tauber},
  title     = {A tight negative example for {MMS} fair allocations},
  booktitle = {Proceedings of the 17th Conference on Web and Internet Economics (WINE)},
  series    = {Lecture Notes in Computer Science},
  volume    = {13112},
  pages     = {355--372},
  publisher = {Springer},
  year      = {2022}
}

@misc{EzraG26,
  author       = {Tomer Ezra and Tamar Garbuz},
  title        = {Improved impossibility bounds for maximin share allocations},
  howpublished = {arXiv:2609.15085},
  year         = {2026}
}

@inproceedings{HeidariKSS26,
  author    = {Ehsan Heidari and Alireza Kaviani and Masoud Seddighin and AmirMohammad Shahrezaei},
  title     = {Improved maximin share guarantee for additive valuations},
  booktitle = {Proceedings of the 37th Annual ACM-SIAM Symposium on Discrete Algorithms (SODA)},
  pages     = {2239--2290},
  year      = {2026}
}

@misc{HuangZ26,
  author       = {Xin Huang and Shengwei Zhou},
  title        = {A strongly polynomial-time $7/9$-approximation algorithm for maximin share allocations},
  howpublished = {arXiv:2511.13056v3},
  year         = {2026}
}

@misc{Aziz26,
  author       = {Haris Aziz},
  title        = {Pairwise maximin share allocations need not exist},
  howpublished = {arXiv:2609.06282},
  year         = {2026}
}

@misc{Golz26,
  author       = {Paul G{\"o}lz},
  title        = {{PMMS} allocations need not exist for 3 agents with additive valuations},
  howpublished = {arXiv:2609.08954},
  year         = {2026}
}

@misc{BeiLLLT26,
  author       = {Xiaohui Bei and Zehan Lin and Shengxin Liu and Rong Luan and Biaoshuai Tao},
  title        = {Non-existence of {PMMS} allocations and a $4/3$-{PMMS} guarantee for additive chores},
  howpublished = {arXiv:2609.10493},
  year         = {2026}
}

@inproceedings{FeldmanFNP26,
  author    = {Michal Feldman and Amos Fiat and Yael Nissan and Tomasz Ponitka},
  title     = {Epistemic pairwise maximin share},
  booktitle = {Advances in Neural Information Processing Systems (NeurIPS)},
  year      = {2026},
  note      = {Full version: arXiv:2606.18921}
}

@misc{FeldmanN26,
  author       = {Michal Feldman and Yael Nissan},
  title        = {Pairwise maximin share and its epistemic relaxation: Improved approximations and impossibilities},
  howpublished = {arXiv:2612.06515},
  year         = {2026}
}

@inproceedings{AmanatidisFS24,
  author    = {Georgios Amanatidis and Aris Filos-Ratsikas and Alkmini Sgouritsa},
  title     = {Pushing the frontier on approximate {EFX} allocations},
  booktitle = {Proceedings of the 25th ACM Conference on Economics and Computation (EC)},
  pages     = {1268--1286},
  year      = {2024}
}

@inproceedings{FilosRatsikasKW26,
  author    = {Aris Filos-Ratsikas and Georgios Kalantzis and Fangxiao Wang},
  title     = {Approximate envy-free allocations up to any $k$ goods},
  booktitle = {Advances in Neural Information Processing Systems (NeurIPS)},
  year      = {2026},
  note      = {Full version: arXiv:2605.10371}
}

@misc{AmanatidisKMV26,
  author       = {Georgios Amanatidis and Anna Korfiati and Spyridon Matiatos and Alexandros A. Voudouris},
  title        = {The more you get, the less it counts: Improved {EFkX} with {EF1} via penalized {N}ash welfare},
  howpublished = {arXiv:2612.02868},
  year         = {2026}
}

@misc{AfshinmehrAAHST26,
  author       = {Mahyar Afshinmehr and Georgios Amanatidis and Arash Ashuri and
                  Vishwa Prakash {HV} and Christodoulos Santorinaios and Nicholas Teh},
  title        = {$1/\sqrt{2}$-{EFX} Allocations Exist},
  howpublished = {arXiv:2611.41829v2},
  year         = {2026}
}

@article{BouveretL16,
  author  = {Sylvain Bouveret and Michel Lema{\^\i}tre},
  title   = {Characterizing conflicts in fair division of indivisible goods using a scale of criteria},
  journal = {Autonomous Agents and Multi-Agent Systems},
  volume  = {30},
  number  = {2},
  pages   = {259--290},
  year    = {2016}
}

@inproceedings{MarkakisS23,
	author       = {Evangelos Markakis and
	Christodoulos Santorinaios},
	title        = {Improved {EFX} Approximation Guarantees under Ordinal-based Assumptions},
	booktitle    = {Proceedings of the 22nd International Conference on Autonomous Agents and Multiagent Systems (AAMAS)},
	pages        = {591--599},
	year         = {2023},
}

\appendix

\section{Proof of Lemma~\ref{lem:reduction}}\label{app:reduction}

First observe that adding to a bundle goods that every agent values at $0$ preserves each of the three properties. By Lemma~\ref{lem:partition}(c), such goods increase no maximin share, and they do not change the value of any agent for her own bundle. For EF1, we may remove from an enlarged bundle the good that the EF1 condition removes from the original bundle, or any good if the original bundle was empty; the remaining goods are worth the same as the original bundle without that good, or $0$ if the original bundle was empty.

\begin{figure}[ht]
\centering
\begin{tikzpicture}[font=\small,x=1.4cm,match/.style={line width=1.6pt}]
  \begin{scope}[on background layer]
    \fill[setfill,rounded corners=6pt] (-0.45,-2.5) rectangle (3.45,0.45);
  \end{scope}
  \foreach \k/\x in {1/0,4/3} \node[agent,densely dashed] (a\k) at (\x,0) {$\k$};
  \foreach \k/\x in {2/1,3/2,5/4.5,6/5.5} \node[agent] (a\k) at (\x,0) {$\k$};
  \foreach \k/\x in {1/1,2/2,3/4.5,4/5.5,5/6.5} \node[good] (g\k) at (\x,-2) {$g_\k$};
  \draw (a1) -- (g1);
  \draw (a2) -- (g2);
  \draw (a4) -- (g2);
  \draw (a5) -- (g2);
  \draw (a6) -- (g5);
  \draw[match] (a2) -- (g1);
  \draw[match] (a3) -- (g2);
  \draw[match] (a5) -- (g3);
  \draw[match] (a6) -- (g4);
  \node[anchor=east] at (-0.6,0) {agents};
  \node[anchor=east] at (-0.6,-2) {goods};
  \node[font=\footnotesize] at (1.5,0.75) {$N_0=\{1,2,3,4\}$};
  \node[font=\footnotesize] at (1.5,-2.8) {$M_0=\{g_1,g_2\}$};
  \node[font=\footnotesize] at (5,0.75) {$N\setminus N_0$};
  \node[font=\footnotesize] at (5.5,-2.8) {$M\setminus M_0$};
\end{tikzpicture}
\caption{The construction in the proof of Lemma~\ref{lem:reduction}. Agents are drawn at the top and goods at the bottom; a line joins an agent and a good that she values positively, i.e., it is an edge of $\Gamma$, and thick lines are the edges of the maximum matching $F$. Agents~$1$ and~$4$ (dashed) are unmatched, and the alternating paths from them, such as $1,g_1,2,g_2,3$ and $4,g_2,3$, reach the agents $N_0$ and the goods $M_0$ (shaded). No agent of $N_0$ values a good outside $M_0$ positively, $F$ matches the goods of $M_0$ to the matched agents of $N_0$, and $F$ restricted to $N\setminus N_0$ is a positive matching of the instance with agents $N\setminus N_0$ and goods $M\setminus M_0$. Agents of $N\setminus N_0$ may value goods of $M_0$ positively, as agent~$5$ values $g_2$.}
\label{fig:reduction}
\end{figure}
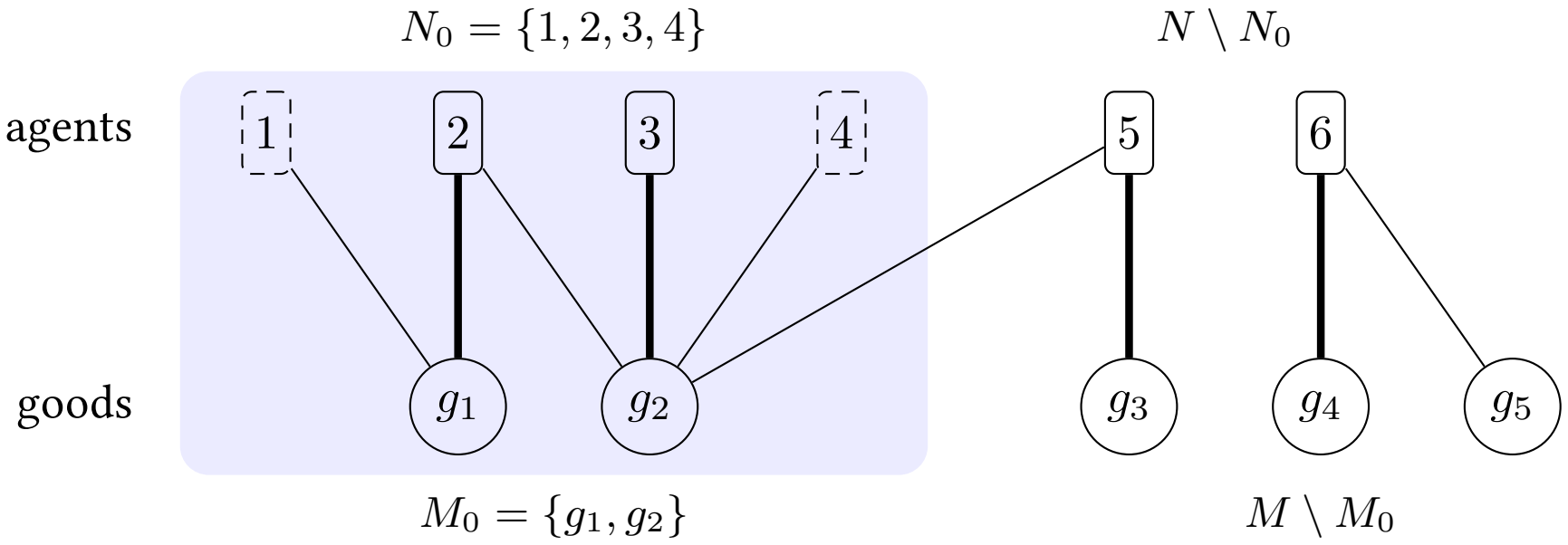

Let $\Gamma$ be the bipartite graph on $N\cup M$ with an edge $\{i,g\}$ whenever $v_i(g)>0$, and let $F$ be a maximum matching of $\Gamma$.
An agent or a good is \emph{matched in $F$} if it is an endpoint of an edge of $F$, and \emph{unmatched} otherwise; for an edge $\{i,g\}\in F$, we call $g$ the \emph{matched good} of agent $i$, and $i$ the \emph{matched agent} of good $g$. If every agent is matched in $F$, the instance admits a positive matching and there is nothing to show. Otherwise, we call a path of $\Gamma$ an \emph{alternating path} if it starts at an unmatched agent and goes from agents to goods along edges not in $F$ and from goods to agents along edges in $F$, i.e., if it is of the form $i_0,g_1,i_1,g_2,\dots$, where $i_0$ is unmatched, $\{i_{t-1},g_t\}\notin F$ and $\{g_t,i_t\}\in F$ for every $t$; a single unmatched agent is an alternating path. Let
\[
N_0=\{i\in N:\ i \text{ lies on an alternating path}\}\quad\text{and}\quad M_0=\{g\in M:\ g \text{ lies on an alternating path}\}\,.
\]
Figure~\ref{fig:reduction} shows an example. These sets have the following properties.
\begin{itemize}
\item Every good of $M_0$ is matched in $F$, and its matched agent belongs to $N_0$. Indeed, an alternating path ending at an unmatched good would be an augmenting path, contradicting the maximality of $F$; and an alternating path ending at a matched good can be extended along its edge in $F$, since the matched agent of this good does not lie on the path: $i_0$ is unmatched, and every other agent of the path is the matched agent of the good that precedes her.
\item Every matched agent of $N_0$ has her matched good in $M_0$, since an alternating path reaches her from her matched good along an edge of $F$.
\item Every good that some agent of $N_0$ values positively belongs to $M_0$. Indeed, consider an alternating path that ends at this agent. If the corresponding edge of $\Gamma$ is in $F$, the good is her matched good, which belongs to $M_0$ by the second property. Otherwise, the good either lies on this path already or the path can be extended along this edge.
\end{itemize}
By the first two properties, $F$ matches the goods of $M_0$ to the matched agents of $N_0$. Since every unmatched agent belongs to $N_0$, every agent of $N\setminus N_0$ is matched in $F$, and her matched good lies outside $M_0$. Hence the instance with agents $N\setminus N_0$ and goods $M\setminus M_0$ admits a positive matching whenever $N\setminus N_0\neq\emptyset$.

We now construct the allocation $\mathcal{A}$. Every matched agent of $N_0$ receives her matched good, and every unmatched agent receives the empty bundle. If $N\setminus N_0\neq\emptyset$, the agents of $N\setminus N_0$ receive the bundles of a complete allocation of the goods $M\setminus M_0$ with the required property (i.e., $\alpha$-GMMS, $\alpha$-GMMS and EF1, or $\alpha$-PMMS), which exists by assumption. Otherwise, $N_0=N$ and, by the third property, every agent values every good of $M\setminus M_0$ at $0$. In this case, the arguments below show that the required property holds for $\mathcal{A}$, which leaves these goods unallocated; then we may give all the goods of $M\setminus M_0$ to an arbitrary agent, which is harmless by our first observation.

Consider an agent $i\in N\setminus N_0$ and a set $J\ni i$. Every agent of $N_0$ holds at most one good. By Corollary~\ref{cor:remove-small}, $\mu_i(|J|,A_J)\le\mu_i(|J\setminus N_0|,A_{J\setminus N_0})$. The latter share equals $v_i(A_i)$ if $J\setminus N_0=\{i\}$, and is at most $v_i(A_i)/\alpha$ otherwise, by the property of the allocation of $M\setminus M_0$ (for PMMS, $J\setminus N_0$ then consists of two agents). If the required property includes EF1, her EF1 condition toward the other agents of $N\setminus N_0$ holds by the property of the allocation of $M\setminus M_0$, and toward the agents of $N_0$ it is trivially satisfied, since their bundles contain at most one good.

Consider now an agent $i\in N_0$ and a set $J\ni i$. Let $J'=\{i\}\cup(J\setminus N_0)$; by Corollary~\ref{cor:remove-small}, $\mu_i(|J|,A_J)\le\mu_i(|J'|,A_{J'})$. By the third property, every good that agent $i$ values positively belongs to $M_0$, so all goods of $A_{J'}\setminus A_i$ are worth $0$ to her. Thus $v_i(A_{J'})=v_i(A_i)$, and Lemma~\ref{lem:partition}(a) gives $\mu_i(|J'|,A_{J'})\le v_i(A_i)$. Hence agent $i$ satisfies even the exact GMMS condition. She also satisfies EF1, since every other bundle either contains at most one good or is worth $0$ to her. The PMMS conditions are the special case $|J|=2$.

Finally, a maximum matching of $\Gamma$ and the sets $N_0$ and $M_0$ can be computed in strongly polynomial time, which proves the second part of the statement.

\section{Tightness of the analyses of our algorithms}\label{app:tight}

We show that the analyses of both algorithms are tight: for Algorithm~\ref{alg:gmms} under the natural assumption that all ties are broken lexicographically (Proposition~\ref{prop:tight}), and for Algorithm~\ref{alg:pmms} even with two agents and for every choice that it leaves open (Proposition~\ref{prop:pmms-tight}).

The proof of Theorem~\ref{thm:gmms} applies to every choice that Algorithm~\ref{alg:gmms} leaves open, including the choices of Algorithm~\ref{alg:market} in its first line and of Algorithm~\ref{alg:ece} in its last line, so every execution of Algorithm~\ref{alg:gmms} returns a complete allocation that is $2/3$-GMMS and EF1.
We show that the factor $2/3$ cannot be improved under the natural assumption that all these choices are made lexicographically, i.e., according to a fixed order of the agents and a fixed order of the goods. The example concerns a picking agent $i$ of price $1$ who picks a good of small value. The other agents hold many pairs, whose goods she values at $1$ each, and many bundles that grow in the completion and that she values at $1$ each. In the group of all agents, she can put one good of value $1$ into each part and spread the small goods evenly, so that every part is worth almost $3/2$ to her, whereas her own bundle is worth only slightly more than $1$.
The example uses, in particular, two choices that Algorithm~\ref{alg:gmms} leaves open.
In Algorithm~\ref{alg:market}, other agents receive pairs before agent $i$, although she could also receive a pair; and Algorithm~\ref{alg:ece} gives the small goods to agents other than her. Both happen when agent $i$ comes last in the order of the agents. This is a limitation of the algorithm with these choices, not of the instance, which admits a complete allocation that is GMMS and envy-free (see the remark after the proof).

Given an order of the agents and an order of the goods, we say that Algorithm~\ref{alg:gmms} \emph{breaks ties lexicographically} if it makes every choice that it leaves open as follows. In line~5 of Algorithm~\ref{alg:market}, among the matchings that maximize the product, it takes the one whose list of the goods assigned to the agents, taken in the order of the agents, comes first in the lexicographic order induced by the order of the goods, where the auxiliary goods come after the goods of $M$, in the order of their holders. If a return applies, the first pair holder in the order of the agents who is not matched to her auxiliary good returns her pair. Otherwise, a new pair goes to the first agent for whom one exists, and she receives the first such pair, where pairs are compared by their earlier goods and then by their later goods. In the picking phase, agents of equal price pick in the order of the agents, and every agent picks the first available good of maximum value to her. In Algorithm~\ref{alg:ece}, the good is added to the first source in the order of the agents, and it is the first good of the pool; if the graph has several directed cycles, any rule may choose among them, since no cycle arises in our example.

\begin{proposition}\label{prop:tight}
For every integer $k\ge2$, there exist an instance with $2k+1$ agents that admits a positive matching, an order of its agents and an order of its goods such that, if Algorithm~\ref{alg:gmms} breaks ties lexicographically with respect to these orders, its output $\mathcal{A}$ satisfies $v_i(A_i)\le\frac{2k+2}{3k+1}\,\mu_i(2k+1,M)$ for some agent $i$. In particular, since $\frac{2k+2}{3k+1}=\frac23+\frac4{9k+3}$, for every $\varepsilon\in(0,1/3]$ there are an instance and orders of its agents and goods for which Algorithm~\ref{alg:gmms}, breaking ties lexicographically, returns an allocation that is not $(2/3+\varepsilon)$-\textup{GMMS}.
\end{proposition}

\begin{proof}
There are $2k+1$ agents, namely $i$, $j_1,\dots,j_k$ and $\ell_1,\dots,\ell_k$, and the goods are $a$, the goods $b_t$, $c_t$, $d_t$ and $e_t$ for $t=1,\dots,k$, and a set $S$ of $k(2k+1)+1$ further goods, which we call \emph{small}. The values are as follows; all values not stated are $0$.
\begin{itemize}
\item Agent $i$ values $a$ and the goods $c_t$, $d_t$, $t=1,\dots,k$, at $1$ each, and every small good at $\frac1{2k+1}$.
\item For $t=1,\dots,k$, agent $j_t$ values $b_t$, $c_t$ and $d_t$ at $1$ each, and agent $\ell_t$ values $e_t$ at $1$.
\end{itemize}
Assigning $a$ to agent $i$, $b_t$ to agent $j_t$ and $e_t$ to agent $\ell_t$, for every $t$, is a positive matching, so Algorithm~\ref{alg:gmms} applies. We order the agents as $j_1,\dots,j_k,\ell_1,\dots,\ell_k,i$ and the goods as $b_1,\dots,b_k,\allowbreak e_1,\dots,e_k,\allowbreak a,\allowbreak c_1,d_1,\dots,c_k,d_k$, followed by the small goods in any order, and we let Algorithm~\ref{alg:gmms} break ties lexicographically with respect to these orders.

\emph{The first phase.} As in Section~\ref{sec:market}, we use the original values in this part. We run Algorithm~\ref{alg:market} with $c=3/2$ and show by induction that agents $j_1,\dots,j_k$ receive the pairs $\{c_1,d_1\},\dots,\{c_k,d_k\}$ in this order, each with unit $4/3$, and that the algorithm then stops. Consider an iteration in which, for some $r\in\{1,\dots,k+1\}$, the pair holders are exactly $j_1,\dots,j_{r-1}$, and $j_t$ holds $\{c_t,d_t\}$ for every $t<r$; this holds for $r=1$ in the first iteration.
The auxiliary good of a pair holder $j_t$ is worth $2/\frac32=\frac43$ to her and $0$ to every other agent. Every agent values every market good at most $1$, except that every pair holder values her auxiliary good at $4/3$, so the product in line~5 of Algorithm~\ref{alg:market} is at most $(4/3)^{r-1}$. It equals $(4/3)^{r-1}$ exactly for the matchings that assign to every pair holder her auxiliary good and to every other agent a good worth $1$ to her. The first of them in the lexicographic order is the matching that assigns $a$ to agent $i$, her auxiliary good to agent $j_t$ for $t<r$, $b_t$ to agent $j_t$ for $t\ge r$, and $e_t$ to agent $\ell_t$ for every $t$, since $b_t$ precedes $c_t$ and $d_t$, and $a$ precedes all goods $c_t$ and $d_t$; Algorithm~\ref{alg:market} takes this matching. In its graph, every arc has weight at most $1$, since every agent values her matched good at least as much as every other market good; for instance, the arc from the auxiliary good of $j_t$ to $b_t$ has weight $3/4$. Thus every walk has weight at most $1$, and Lemma~\ref{lem:existence} shows that all least prices are equal to $1$. Therefore agents $i$ and $\ell_t$, for every $t$, and $j_t$, for $t\ge r$, have unit $1$, and every pair holder $j_t$ has unit $4/3$. The pool consists of the goods $c_t,d_t$ for $t\ge r$, the goods $b_t$ for $t<r$, and the small goods. No return applies, since every pair holder is matched to her auxiliary good.
\begin{itemize}
\item If $r\le k$, a new pair applies to agent $j_r$ and the goods $c_r,d_r$, since $v_{j_r}(c_r)+v_{j_r}(d_r)=2>\frac32$. A new pair also applies to agent $j_t$ with $\{c_t,d_t\}$ for every $t>r$, and to agent $i$, for instance with $\{c_r,d_r\}$, but not to the agents $j_t$, $t<r$, who value only $b_t$ among the goods of the pool, nor to the agents $\ell_t$.
Agent $j_r$ is the first of these agents in the order, and $\{c_r,d_r\}$ is the only pair of goods of the pool that she values more than $\frac32$, so she receives $\{c_r,d_r\}$. Her auxiliary good is worth $2/\frac32=\frac43$ to her, and her matched good $b_r$ stays in the market. Hence the next iteration has the pair holders $j_1,\dots,j_r$, as claimed.
\item If $r=k+1$, the pool consists of $b_1,\dots,b_k$ and the small goods. Agent $i$ values every two of these goods at most $\frac2{2k+1}<\frac32$, agent $j_t$ values them at most $v_{j_t}(b_t)=1<\frac32\cdot\frac43$, and agent $\ell_t$ values them at $0$. Hence no new pair applies, and the algorithm stops.
\end{itemize}

Thus the first line of Algorithm~\ref{alg:gmms} produces the partial allocation $\mathcal{D}$ with $D_i=\{a\}$, $D_{j_t}=\{c_t,d_t\}$ and $D_{\ell_t}=\{e_t\}$, the prices $p_a=p_{e_t}=1$, and the pool $\mathcal{P}(\mathcal{D})=S\cup\{b_1,\dots,b_k\}$. The rescaling divides the values of agents $i$ and $\ell_t$ by their units, which are $1$, and the values of agent $j_t$ by $4/3$. In particular, the values of agent $i$ do not change, and agent $j_t$ values her pair at $3/2$ and $b_t$ at $3/4$. From now on, as in Section~\ref{sec:gmms}, $v$ denotes the rescaled values.

\emph{The picking phase.} The picking agents are $i$ and $\ell_1,\dots,\ell_k$, all of price $1$, so agents $\ell_1,\dots,\ell_k$ pick first, in this order, and agent $i$ picks last. Every agent $\ell_t$ values every good of $\mathcal{P}(\mathcal{D})$ at $0$, so she picks the first available good, which is $b_t$. Agent $i$ then picks a small good, since she values every small good at $\frac1{2k+1}$ and every other good of $\mathcal{P}(\mathcal{D})$ at $0$. After the picking phase, agent $i$ holds $a$ and a small good, worth $1+\frac1{2k+1}$ to her in total, every agent $\ell_t$ holds $e_t$ and $b_t$, and the goods that remain for Algorithm~\ref{alg:ece} are $2k^2+k$ small goods.

\emph{The completion.} We show that, before every insertion, the graph of Algorithm~\ref{alg:ece} has no directed cycle and its first source in the order of the agents is an agent $\ell_t$, so that no cycle elimination takes place and agent $i$ receives no good. Assume that no cycle elimination has taken place so far. Then agent $i$ holds her bundle of the picking phase, worth $1+\frac1{2k+1}$ to her, every agent $j_t$ holds her pair, and every agent $\ell_t$ holds $e_t$, $b_t$ and the small goods inserted into her bundle so far.
Agent $\ell_t$ values every good other than $e_t$ at $0$, so she has no outgoing edges. Agent $j_t$ values her pair at $3/2$ and every bundle of another agent at most $v_{j_t}(b_t)=3/4$, so she has no outgoing edges either. Hence every edge starts at agent $i$, and there is no directed cycle. Agent $i$ values the pair of every agent $j_t$ at $2>1+\frac1{2k+1}$, so no agent $j_t$ is a source. She values the bundle of agent $\ell_t$ at $s/(2k+1)$, where $s$ is the number of small goods in it, so agent $\ell_t$ is a source if and only if $s\le2k+2$. Fewer than $2k^2+k<k(2k+3)$ small goods have been inserted so far, so some agent $\ell_t$ holds at most $2k+2$ small goods and is a source. Since the agents $\ell_t$ precede agent $i$ in the order, Algorithm~\ref{alg:ece} adds the next good, which is a small good, to the bundle of an agent $\ell_t$. By induction, no cycle elimination takes place, agent $i$ receives no good, and Algorithm~\ref{alg:ece} returns the allocation $\mathcal{A}$ in which agent $i$ still holds her bundle of the picking phase. Hence $v_i(A_i)=1+\frac1{2k+1}=\frac{2k+2}{2k+1}$.

\emph{The maximin share of agent $i$.} Agent $i$ values the $2k+1$ goods $a$, $c_1,d_1,\dots,c_k,d_k$ at $1$ each, and the $k(2k+1)+1$ small goods at $\frac1{2k+1}$ each. Partition $M$ into $2k+1$ parts, each of which receives one of the goods of value $1$ and $k$ small goods; the last small good and all goods of value $0$ to agent $i$ are added to arbitrary parts. Every part is worth at least $1+\frac k{2k+1}=\frac{3k+1}{2k+1}$ to agent $i$, so $\mu_i(2k+1,M)\ge\frac{3k+1}{2k+1}$. Since $\mathcal{A}$ is complete, $A_N=M$, and therefore
\[
v_i(A_i)=\frac{2k+2}{2k+1}\le\frac{2k+2}{3k+1}\,\mu_i(2k+1,M)=\frac{2k+2}{3k+1}\,\mu_i(|N|,A_N)\,.
\]
For the last statement, given $\varepsilon\in(0,1/3]$, choose an integer $k$${}\ge2$ with $\frac4{9k+3}<\varepsilon$; since $\mu_i(|N|,A_N)\ge\frac{3k+1}{2k+1}>0$, we get $v_i(A_i)<(\frac23+\varepsilon)\,\mu_i(|N|,A_N)$, so $\mathcal{A}$ is not $(2/3+\varepsilon)$-GMMS.
\end{proof}

The instance in the proof of Proposition~\ref{prop:tight} admits a complete allocation that is GMMS and envy-free: agent $i$ receives $a$ and all small goods, and, for every $t$, agent $j_t$ receives $b_t$, $c_t$ and $d_t$, and agent $\ell_t$ receives $e_t$. Agents $j_t$ and $\ell_t$ receive all goods that they value positively, and agent $i$ values her bundle at $k+1+\frac1{2k+1}\ge2$ and every other bundle at most $2$; hence Lemma~\ref{lem:partition}(a) gives the GMMS condition for every agent.

For Algorithm~\ref{alg:pmms}, the factor $4/5$ is tight already for two agents, and the choices that the algorithm leaves open play no role.

\begin{proposition}\label{prop:pmms-tight}
There is an instance with two agents that admits a positive matching and on which every execution of Algorithm~\ref{alg:pmms} returns an allocation that is not $\alpha$-\textup{PMMS} for any $\alpha>4/5$.
\end{proposition}

\begin{proof}
Consider three goods $g_1,g_2,h$ with values $(1,5/4,1/2)$ and $(0,5/4,1/2)$ for the first and the second agent, respectively. The unique matching that maximizes the product of the values gives $g_1$ to the first agent and $g_2$ to the second, with product $5/4$; every other matching has product at most $5/8$. In the first iteration, Algorithm~\ref{alg:market} uses this matching. In its graph (Section~\ref{sec:market-prices}), no arc enters $g_1$, since the second agent values $g_1$ at $0$, the arcs from $g_1$ to $g_2$ and to $h$ have weights $5/4$ and $1/2$, and the arc from $g_2$ to $h$ has weight $2/5$. Hence, by Lemma~\ref{lem:existence}, the least prices of $g_1$, $g_2$ and $h$ are $1$, $5/4$ and $1$, and both units are $1$. The pool consists of $h$ alone, so no agent receives a pair, and the algorithm stops: it does not rescale the values, the prices are $1$ and $5/4$, and the only good of the pool is $h$. Hence the first agent picks in rounds 2 and 4, the second agent picks in round 1, and there are no pair holders.

The second agent picks $h$ in round 1, so only dummy goods are available to the first agent at her two turns. After round 5, neither condition applies, since the price $5/4$ of the second agent is more than $6/5$ and no agent holds a retained good; so there is a single pass, the final round has no agents, and no good remains for the completion. The only choices left open are which dummy goods the first agent picks, so every execution returns the allocation in which the first agent holds $\{g_1\}$, worth $1$ to her. Her $2$-maximin share with respect to $\{g_1,g_2,h\}$ is $5/4$: the partition $\{g_2\},\{g_1,h\}$ gives $5/4$, and every partition of these three goods into two parts has a part with at most one good, worth at most $5/4$ to her. Hence the allocation is not $\alpha$-PMMS for any $\alpha>4/5$.
\end{proof}

The instance attains the bound $5p/4$ of Lemma~\ref{lem:pmms-one}(a) with $p=1$, through an agent of price exactly $5/4$, the upper endpoint of the price interval of round 1; with a smaller endpoint, this agent would pick in round 3, after the first turn of the first agent.

\end{document}